\documentclass[11pt]{article}
\usepackage[T1]{fontenc}
\usepackage[utf8]{inputenc}
\usepackage{lmodern}
\usepackage[a4paper,margin=27mm]{geometry}

\usepackage{placeins}

\usepackage{amsmath,amssymb,amsthm,mathtools}
\usepackage{graphicx,booktabs,array}
\usepackage{xcolor}
\usepackage[colorlinks=true,linkcolor=blue!50!black,citecolor=blue!50!black,urlcolor=blue!50!black]{hyperref}
\usepackage{pgfplots}
\pgfplotsset{compat=1.17}
\numberwithin{equation}{section}
\newtheorem{theorem}{Theorem}[section]
\newtheorem{proposition}[theorem]{Proposition}
\newtheorem{lemma}[theorem]{Lemma}
\newtheorem{corollary}[theorem]{Corollary}
\theoremstyle{definition}
\newtheorem{definition}[theorem]{Definition}
\theoremstyle{remark}
\newtheorem{remark}[theorem]{Remark}
\newtheorem*{remark*}{Remark}
\newtheorem{example}[theorem]{Example}
\newcommand{\R}{\mathbb R}
\newcommand{\sgn}{\operatorname{sgn}}

\title{Weak Miura Reconstruction and Singular Waves in the Modified Camassa--Holm and Modified Hunter--Saxton Systems}
\author{Luis Arce-Gonz\'alez$^{1}$ \and Yonghong Chen$^{2}$ \and Zhijun Qiao$^{2}$ \and Enrique G. Reyes$^{1}$}
\begin{document}
\maketitle
\begin{center}\small
$^{1}$Department of Mathematics and Computer Science, Universidad de Santiago de Chile (USACH),\par
Casilla 307 Correo 2, Santiago, Chile\par\medskip
$^{2}$School of Mathematical \& Statistical Sciences, University of Texas Rio Grande Valley,\par
1201 West University Drive, Edinburg, TX 78539, USA
\end{center}
\begin{abstract}
We study weak traveling-wave solutions and inverse Miura reconstruction for the G\'orka--Reyes modified Camassa--Holm (MoCH) system and its modified 
Hunter--Saxton (MoHS) analogue. Using Hamiltonian desingularization, we derive a traveling-wave
quadrature involving a quartic polynomial and distinguish saddle--center
bifurcations from collisions of equilibria with the singular line.
For MoCH, we construct smooth coupled homoclinic waves on a nonzero
background. Under suitable regularity assumptions, every global profile
with one genuine finite jump and two distinct regular end states
coincides up to translation with a shock--peakon traveling at speed
$\lambda/2$. For MoHS, profiles approaching the singular line on nonzero
Hamiltonian levels develop a local cusp of order $2/3$. Every global weak
MoHS traveling profile with finite limits at both spatial infinities is
constant.

For smooth solutions, the Miura transformation followed by a jet
prolongation reduces MoCH to the scalar Camassa--Holm (CH) equation.
Nontrivial peakon superpositions require the constant background
$-\lambda/2$. Subtracting this background and changing to a moving frame
gives the dispersionless CH equation. For positive peak amplitudes and $\lambda>0$, we classify the real,
pole-free Miura lifts of any CH multipeakon. If $\kappa$ is the largest
eigenvalue of the peakon matrix, there are no lifts for $\lambda<\kappa$
and exactly one for $\lambda=\kappa$. For $\lambda>\kappa$ the lifts are
parametrized by a closed interval on which we determine the evolution
explicitly. Each spatial lift extends uniquely for all time. For a single
peak the critical lift is the shock--peakon, and above the threshold
two traveling lifts are connected by a family of nontraveling lifts.

\end{abstract}


\clearpage
\setcounter{tocdepth}{2}
\tableofcontents
\clearpage

\section{Introduction}\label{sec:introduction}
We study the following coupled second order system:
\begin{equation}
\begin{aligned}
 \gamma_t&=\frac{\gamma^2}{2}+\lambda\varepsilon v-(\gamma v)_x,\\
 v_{xx}-\varepsilon v&=\gamma_x+\frac{\gamma^2}{2\lambda},
 \qquad \lambda\in\R\setminus\{0\},\quad\varepsilon\in\{0,1\}.
\end{aligned}\label{eq:coupled-system}
\end{equation}
In the case $\varepsilon=1$, system \eqref{eq:coupled-system} coincides with the modified Camassa--Holm system (MoCH) introduced by G\'orka and Reyes 
\cite{GorkaReyes2011}, whereas the choice $\varepsilon=0$ yields the modified Hunter--Saxton system (MoHS) of \cite{GorkaReyes2012}. Throughout the 
present work, the acronym MoCH is used exclusively to denote the G\'orka--Reyes model. This system should be distinguished from the cubic Fokas--Olver--
Rosenau--Qiao equation, which is also frequently referred to as a modified Camassa--Holm equation; see \cite{QiaoZhouZhu2026}. The geometric 
framework underlying \eqref{eq:coupled-system} is developed in \cite{Reyes2002,Reyes2002b}, and analytical results concerning, inter alia, the Cauchy 
problem, conservative solution concepts, periodic blow-up phenomena, and analytic regularity can be found in 
\cite{GorkaReyes2011,LuoQiaoYin2020,LuoQiaoYin2021,LuoQiaoYin2022,HeYin2024,ZhouPanZhou2022}.

The second equation of \eqref{eq:coupled-system} is the \emph{Miura
transformation}. Its origin lies in the parameter-dependent Riccati
system for a Camassa--Holm pseudo-potential $\gamma$, which generates
an infinite sequence of local conservation laws
\cite{Reyes2002,Reyes2002b}. In analogy with the derivation of modified
KdV from a quadratic KdV pseudo-potential, G\'orka and Reyes used this
system to derive a nonlocal evolution equation for $\gamma$
\cite[Eqs.~(5.1)--(5.6)]{GorkaReyes2011}. Its local formulation is
\eqref{eq:coupled-system} with $\varepsilon=1$
\cite[Eqs.~(5.11)--(5.12)]{GorkaReyes2011}. The analogous construction
for Hunter--Saxton gives MoHS \cite{GorkaReyes2012}.  
For smooth solutions of either system, passage to the scalar equation
requires the Miura transformation followed by a jet prolongation.

Two difficulties arise for singular solutions. First, in the traveling
coordinate $\zeta=x-ct$ the profile equations become singular at $v=c$.
The regular phase portrait alone cannot determine how a profile
continues through a peak, a jump or a cusp. Second, even when a scalar
weak traveling wave is known, as in the CH classification of
Lenells~\cite{Lenells2005}, a real, pole-free inverse Miura reconstruction
compatible with the time equation need not exist. We treat both questions
in a distributional framework.

\paragraph{Traveling waves and weak interfaces.}
We employ phase-portrait methods for singular traveling-wave ordinary differential equations \cite{LiLiu2000,LiChen2007}. The traveling-wave reduction 
$\zeta=x-ct$ yields a planar dynamical system, see \eqref{tw:profiles} and \eqref{tw:physical-ode} below. A reparametrization of the independent variable 
eliminates the singular denominator appearing in \eqref{tw:physical-ode}, resulting in the Hamiltonian system \eqref{tw:ham-ode} whose associated 
quadrature involves a quartic polynomial. We classify the regular equilibria and distinguish saddle--center bifurcations from the loss of regularity induced by 
collision with the line $v=c$.  
In addition, we construct small-amplitude smooth periodic waves and a family of smooth MoCH solitary waves supported on a nonzero constant background.

Zhou, Chen and Li~\cite{ZhouChenLi2022} obtained explicit MoCH traveling
waves for $c,\lambda>0$ with zero integration constant. Our Hamiltonian
formulation in the coupled variables $(\gamma,v)$ allows a nonzero
integration constant. We derive distributional matching conditions at
singular interfaces and prove a rigidity theorem for profiles with a
single jump. 

We find that at a finite interface, our traveling-wave weak formulation enforces continuity of $v$, equality of the jumps in $v'$ and $\gamma$, 
and continuity of $\gamma (v-c)$. In particular, a nontrivial finite jump in $\gamma$ is possible only at points where $v=c$. For MoCH, Theorem~\ref{thm:shock-peakon-classification} shows that a
global profile with one genuine jump, finite one-sided traces and two
distinct regular end states is unique up to translation under the stated
regularity assumptions. It has speed $c=\lambda/2$ and the exponential
profile of Theorem~\ref{tw:shock}. We refer to this solution as a coupled MoCH shock--peakon, reflecting that $\gamma$ jumps while $v$ remains continuous and has a peak for $\lambda>0$ or a trough for $\lambda<0$.  
We note that the term ``shockpeakon'' was introduced by Lundmark \cite{Lundmark2007} for discontinuous traveling-wave profiles of the Degasperis--Procesi equation within the entropy-solution framework of Coclite and Karlsen \cite{CocliteKarlsen2006}. Here the discontinuity occurs in the field $\gamma$, and no Degasperis--Procesi entropy condition is imposed on the modified component. The governing equations \eqref{eq:coupled-system} also admit a smooth kink solution, which lies outside the class of genuine-jump profiles.

For MoHS, local traveling profiles can develop a cusp of order $2/3$
when they reach $v=c$ on a nonzero Hamiltonian level. Globally,
Theorem~\ref{thm:mhs-no-global-jump} shows that every weak traveling
profile with finite asymptotic states at both spatial infinities is
constant.

We note that cusped waves first appeared in integrable systems in the work of Wadati, Ichikawa, and Shimizu, see \cite{WadatiIchikawaShimizu1980}.

\paragraph{Scalar peakons and inverse Miura reconstruction.}
In the MoCH setting, the scalar equation arising from \eqref{eq:coupled-system} with $\varepsilon=1$ 
reduces to the dispersionless Camassa--Holm equation upon subtraction of a constant background and transformation to a comoving coordinate frame. 
We call this equation ``the scalar image'' or ``the Miura image'' of MoCH. The associated peakon dynamics and their spectral integration are well established in the literature \cite{CamassaHolm1993,FuchssteinerFokas1981,BealsSattingerSzmigielski2000,RagniscoBruschi1996,Qiao2003}. Related quadratic Camassa--Holm-type reductions are analyzed in \cite{ChenQiaoZhu2026}. We use the classical CH multipeakon equations in a frame in which the scalar MoCH field has background $-\lambda/2$.
Our question is which of these scalar solutions admit a real, pole-free modified field $\gamma$ satisfying both equations of \eqref{eq:coupled-system}.

The spatial Miura relation is a Riccati equation with point interactions.
The correspondence with positive Schr\"odinger solutions gives a general
point-or-interval description of nonempty Miura fibers
\cite{KappelerPerryShubinTopalov2005}.

For positive peak amplitudes and $\lambda>0$, we show that a real,
pole-free Miura lift exists if and only if $\lambda\geq\kappa$, where
$\kappa$ is the largest eigenvalue of the CH peakon matrix. The lift is
unique at the threshold, and above it the lifts form a one-parameter
family. Each spatial lift extends uniquely for all time, and we determine
its evolution explicitly. For a single peak, the unique lift at
$\lambda=\kappa$ coincides with the shock--peakon characterized by our
traveling-wave rigidity theorem. 

We organize this paper as follows.
Section~\ref{tw:section} develops the Hamiltonian reduction and the weak formulation for traveling waves.
Section~\ref{tw:CH-profiles-section} constructs smooth solitary waves and the MoCH shock--peakon and proves rigidity for profiles with one interface. 
Section~\ref{sec:inverse-moch} studies the inverse Miura problem for MoCH.
It classifies the lifts of positive multipeakons, determines their time evolution, and relates the single-peak case to the traveling-wave rigidity theorem.
Section~\ref{tw:HS-profiles-section} treats MoHS cusps and proves global rigidity for traveling waves with finite limits at both ends.

\subsection{Weak equations and common notation}\label{sec:weak-notation}

Let $\Omega\subset\mathbb R_x\times\mathbb R_t$ be open. In
Section~\ref{sec:inverse-moch} we assume that $\gamma$, $v$, $\gamma^2$,
$v\gamma$ and the weak derivative $v_x$ belong to $L^1_{\mathrm{loc}}(\Omega)$. We call $(\gamma,v)$ a weak
solution if the spatial equation in \eqref{eq:coupled-system} and the
conservation law
\begin{equation}
 \gamma_t=\partial_x\bigl[\lambda v_x-(\lambda+v)\gamma\bigr]
 \label{eq:coupled-flux}
\end{equation}
hold in $\mathcal D'(\Omega)$. Indeed, the spatial equation gives
\[
 \lambda(v_{xx}-\gamma_x)=\lambda\varepsilon v+\tfrac12\gamma^2,
\]
so \eqref{eq:coupled-flux} is equivalent to the first equation of
\eqref{eq:coupled-system} whenever the spatial equation holds. The flux involves only products of
functions defined almost everywhere, even where $\gamma$ jumps. No
product of a discontinuous function with a point mass is required.

In Section~\ref{tw:weak-framework} we give the corresponding definition for
traveling profiles and show how they yield distributional solutions
of \eqref{eq:coupled-system}. At a MoCH peak, $v$ is continuous and
$\gamma$ may jump. At the MoHS cusp, both $\gamma$ and $v_x$ are
unbounded but locally square integrable.

\smallskip

\noindent The table summarizes the notation used below.
\begin{center}
\begin{tabular}{>{\raggedright\arraybackslash}p{27mm}p{116mm}}
\toprule
Symbol & Meaning\\\midrule
$\gamma,v$ & Modified field and second component of the coupled system.\\
$\zeta=x-ct,\ \tau$ & Traveling coordinate and desingularized time.\\
$\mathcal H,h,g$ & Hamiltonian, its level and the integration constant in \eqref{tw:integrated}.\\
$y=x+\lambda t/2,\ w$ & Moving coordinate and CH field $w(y,t)=v(y-\lambda t/2,t)+\lambda/2$.\\
$q_i,p_i$ & Peak positions in the laboratory frame and peak amplitudes.\\
$L,\kappa$ & Peakon matrix for $p_i>0$ and its largest eigenvalue.\\
$\theta$ & Parameter of the Miura fiber for $\lambda>\kappa$ in \eqref{pk:fiber-parameter}.\\
$r=v-c$ & Shifted field in the MoHS reduction of Section~\ref{tw:HS-profiles-section}.\\
\bottomrule
\end{tabular}
\end{center}
\noindent A prime denotes differentiation with respect to $\zeta$.
An overdot denotes differentiation with respect to $\tau$ in the
desingularized system and with respect to $t$ in Section~\ref{sec:inverse-moch}.

\section{Hamiltonian desingularization and weak formulations}
\label{tw:section}

We study traveling-wave solutions for the modified family \eqref{eq:coupled-system}, assuming $\lambda\neq 0$ and $\varepsilon\in\{0,1\}$. 
We set
\begin{equation}\label{tw:ansatz}
 \gamma(x,t)=\gamma(\zeta),\qquad v(x,t)=v(\zeta),
 \qquad \zeta=x-ct ,
\end{equation}
and we use a prime to denote differentiation with respect to $\zeta$. Substituting \eqref{tw:ansatz} into \eqref{eq:coupled-system} yields the profile system
\begin{equation}\label{tw:profiles}
 [\gamma(v-c)]'=\frac{\gamma^2}{2}+\lambda\varepsilon v,
 \qquad
 v''-\varepsilon v=\gamma'+\frac{\gamma^2}{2\lambda}.
\end{equation}
Combining these equations by subtracting the first from $\lambda$ times the second, and then integrating once in $\zeta$, gives
\begin{equation}\label{tw:integrated}
 \lambda v'=g+(\lambda-c+v)\gamma,
 \qquad g\in\mathbb R.
\end{equation}
For convenience we introduce
$$Q(\gamma,v)=g+(\lambda-c+v)\gamma.$$
In the distributional setting introduced later, we show that the same integration constant persists across the singularities permitted by the weak formulation.

We introduce the following subsets of phase space:
\begin{equation}\label{tw:domains}
 \Sigma_c=\{(\gamma,v):v=c\},\qquad
 \Omega_c=\mathbb R^2\setminus\Sigma_c,
 \qquad
 \Omega_c^\pm=\{(\gamma,v):\pm(v-c)>0\}.
\end{equation}
The open set $\Omega_c$ will be referred to as the {\em regular region}. Restricted to $\Omega_c$, the profile equations \eqref{tw:profiles} can be written equivalently as the first-order system
\begin{equation}\label{tw:physical-ode}
 \gamma'=\frac{1}{v-c}
 \left(\frac{\gamma^2}{2}+\lambda\varepsilon v
       -\frac{\gamma}{\lambda}Q(\gamma,v)\right),
 \qquad v'=\frac{1}{\lambda}Q(\gamma,v).
\end{equation}
On $\Omega_c$, we additionally apply a temporal rescaling by introducing a new independent variable $\tau$ through the relation $d\zeta/d\tau = v-c$. With respect to $\tau$, the associated {\em desingularized equations} are given by
\begin{equation}\label{tw:ham-ode}
 \dot\gamma=
       \frac{\gamma^2}{2}+\lambda\varepsilon v
       -\frac{\gamma}{\lambda}Q(\gamma,v),
 \qquad
 \dot v=\frac{v-c}{\lambda}Q(\gamma,v),
\end{equation}
where in this section overdot denotes differentiation with respect to $\tau$. The resulting desingularized vector field extends smoothly to all of 
$\mathbb{R}^2$, but on the singular line $\Sigma_c$, the extended system is no longer equivalent to the original physical system \eqref{tw:physical-ode}.

\begin{proposition}
\label{tw:desing}
Fix $\lambda\neq 0$, and let $c,g\in\mathbb R$ and $\varepsilon\in\{0,1\}$. Define the function
\begin{equation}\label{tw:H}
 \mathcal H_{\varepsilon,\lambda,c,g}(\gamma,v)
  =\frac{\lambda\varepsilon}{2}v^2
   -\frac{v-c}{\lambda}
       \left(g\gamma+\frac{\lambda-c+v}{2}\gamma^2\right).
\end{equation}
Then $\mathcal H_{\varepsilon,\lambda,c,g}$ is a first integral of \eqref{tw:ham-ode}. Furthermore, \eqref{tw:ham-ode} is equivalent to the Hamiltonian system
\begin{equation}\label{tw:hamilton}
 \dot\gamma=\mathcal H_v,\qquad \dot v=-\mathcal H_\gamma ,
\end{equation}
in which we write $\mathcal H$ instead of $\mathcal H_{\varepsilon,\lambda,c,g}$.

The half-planes $\Omega_c^\pm$ are invariant under the associated flow. 
Moreover, when restricted to either invariant region, the systems 
\eqref{tw:physical-ode} and \eqref{tw:ham-ode} are orbitally equivalent, in the sense that they induce the same geometric trajectories in phase space; 
the orientation along the orbits is preserved on $\Omega_c^+$ and reversed on $\Omega_c^-$. 
\end{proposition}
\begin{proof}
Direct differentiation gives
\[
 -\mathcal H_\gamma=
       \frac{v-c}{\lambda}\bigl[g+(\lambda-c+v)\gamma\bigr] ,
 \qquad
 \mathcal H_v=\frac{\gamma^2}{2}+\lambda\varepsilon v
       -\frac{\gamma}{\lambda}Q .
\]
Hence, along any solution trajectory,
\[
\frac{d\mathcal H}{d\tau}
=\mathcal H_\gamma\,\dot\gamma+\mathcal H_v\,\dot v
=\mathcal H_\gamma\,\mathcal H_v-\mathcal H_v\,\mathcal H_\gamma=0,
\]
and therefore $\mathcal H$ is a first integral of the system. Next, let $I_\tau$ denote the maximal interval of existence of a solution $(\gamma(\tau),v(\tau))$ 
of \eqref{tw:ham-ode}, and fix $\tau_0\in I_\tau$. Integrating the second equation in \eqref{tw:ham-ode} 
over $[\tau_0,\tau] \subset I_\tau$ yields the identity
\begin{equation}\label{tw:invariance}
 v(\tau)-c=(v(\tau_0)-c) \exp\left(\int_{\tau_0}^{\tau} \frac{Q(\gamma(s),v(s))}{\lambda}\,ds\right) , \qquad \tau\in I_\tau .
\end{equation} 
It follows that 
any solution satisfying $(\gamma(\tau_0),v(\tau_0)) \in \Omega_c$ cannot intersect or cross $\Sigma_c$ at any finite $\tau\in I_\tau$. 
Finally, since
\[
\frac{d\zeta}{d\tau}=v(\tau)-c\neq 0
\]
along every trajectory in $\Omega_c$, the change of parameter $\tau\mapsto\zeta(\tau)$ is smooth and strictly monotone. Consequently, 
\eqref{tw:physical-ode} and \eqref{tw:ham-ode} have the same unparameterized trajectories in $\Omega_c$, with orientation
preserved in $\Omega_c^+$ and reversed in $\Omega_c^-$.
\end{proof}

\subsection{Quartic quadrature and reconstruction}
\label{tw:quadrature-section}

We express the Hamiltonian \eqref{tw:H} (omitting parameter subscripts) as a quadratic polynomial in the variable $v$,
\begin{equation}\label{tw:ABC}
 \mathcal H(\gamma,v)=A(\gamma)v^2+B(\gamma)v+C(\gamma),
\end{equation}
where
\[
 A(\gamma)=\frac{\varepsilon\lambda}{2}
                      -\frac{\gamma^2}{2\lambda} ,\qquad
 B(\gamma)=\frac{c\gamma^2}{\lambda}
                      -\frac{\gamma^2}{2}-\frac{g\gamma}{\lambda} ,\qquad
 C(\gamma)=\frac{c\gamma^2}{2}
                      +\frac{cg\gamma}{\lambda}
                      -\frac{c^2\gamma^2}{2\lambda} .
\]
Restricting to an energy level $h$, we obtain the quadratic equation $\mathcal H - h =0$; we introduce the discriminant with respect to $v$,
\begin{equation}\label{tw:P4}
 \begin{aligned}
 P_{4,h}(\gamma)
 &=B(\gamma)^2-4A(\gamma)\bigl(C(\gamma)-h\bigr)\\
 &=\frac{\gamma^4}{4}+\frac{g}{\lambda}\gamma^3
   +\left(\frac{g^2}{\lambda^2}+c^2\varepsilon
                    -c\lambda\varepsilon-\frac{2h}{\lambda}\right)\gamma^2
   -2cg\varepsilon\gamma+2\varepsilon\lambda h.
 \end{aligned}
\end{equation}

Combining the first Hamilton equation $\dot\gamma=2A(\gamma)v+B(\gamma)$ (cf.~\eqref{tw:hamilton}) with the constraint $A(\gamma)v^2+B(\gamma)v+C(\gamma)=h$ yields the scalar relation
\begin{equation}\label{tw:quartic-ode}
 \dot\gamma^{\,2}=P_{4,h}(\gamma) .
\end{equation}

Let $J$ be a connected interval on which $\dot\gamma$ is nonzero; then $\dot\gamma$ has constant sign on $J$, which we denote by $\sigma\in\{+1,-1\}$. 
On $J$, \eqref{tw:quartic-ode} is equivalent to $\dot\gamma=\sigma\sqrt{P_{4,h}(\gamma)}$, and thus for any $\tau,\tau_0\in J$ we obtain the quadrature
\[
 \tau-\tau_0=\sigma \int_{\gamma(\tau_0)}^{\gamma(\tau)}
                      \frac{ds}{\sqrt{P_{4,h}(s)}} ,
\]
which determines $\gamma$ on $J$. 
We reconstruct the variable $v$ from $\gamma$ and $\dot\gamma$ along a prescribed energy level $\mathcal H=h$ as follows.

\begin{proposition}
\label{tw:quartic}
Let $(\gamma,v)$ be a solution of the desingularized equation \eqref{tw:ham-ode} lying on the level set $\mathcal H=h$. If $A(\gamma)\ne0$, then
\begin{equation}\label{tw:v-reconstruction}
 v=\frac{\dot\gamma-B(\gamma)}{2A(\gamma)} .
\end{equation}
Moreover, on any interval where $\dot\gamma\neq0$ this identity can be written equivalently as
\[
 v=\frac{-B(\gamma)+\sigma\sqrt{P_{4,h}(\gamma)}}{2A(\gamma)}\; ,\qquad \sigma=\operatorname{sgn}\dot\gamma\; .
\]
If the trajectory attains a value $\gamma=\gamma_0$ such that $A(\gamma_0)=0$ and $B(\gamma_0)\ne0$, then the level condition $\mathcal H=h$ implies, at that point,
\begin{equation}\label{tw:linear-reconstruction}
 v=\frac{h-C(\gamma_0)}{B(\gamma_0)},\qquad
 \dot\gamma=B(\gamma_0).
\end{equation}
Finally, if $A(\gamma_0)=B(\gamma_0)=0$, the point $(\gamma_0,v)$ lies on the level $\mathcal H=h$ if and only if $C(\gamma_0)=h$.
\end{proposition}
\begin{proof}
When $A(\gamma)\neq0$, solving the identity $\dot\gamma=2A(\gamma)v+B(\gamma)$ for $v$ immediately yields \eqref{tw:v-reconstruction}, and
on any interval where $\dot\gamma\neq0$, Equation \eqref{tw:quartic-ode} implies the alternative representation. 
On the other hand, if $A(\gamma_0)=0$, the equation $\mathcal H=h$ reduces to $B(\gamma_0)v+C(\gamma_0)=h$, and so if $B(\gamma_0)\neq0$ we obtain \eqref{tw:linear-reconstruction}.   
Finally, if $A(\gamma_0)=B(\gamma_0)=0$, the level condition reduces to $C(\gamma_0)=h$.
\end{proof}

Proposition~\ref{tw:quartic} cannot be stated only in terms of Equation \eqref{tw:quartic-ode}, since this equation may possess solutions that do not arise as 
projections of trajectories of the full Hamiltonian system \eqref{tw:ham-ode}.  To illustrate this point, let us consider the particular MoHS case specified by
\[
\varepsilon=0,\qquad \lambda=1,\qquad c=g=0 , 
\]
and fix an arbitrary energy level $h>0$. The Hamiltonian reduces to
\[
\mathcal H(\gamma,v)=-\frac{\gamma^2}{2}v(v+1),
\]
so that the Hamiltonian equations take the form
\[
\dot\gamma=-\gamma^2\left(v+\frac12\right),
\qquad
\dot v=\gamma v(v+1).
\]
Equation \eqref{tw:quartic-ode} becomes
\[
\dot\gamma^2=\frac{\gamma^2}{4}(\gamma^2-8h),
\]
which, in particular, admits the constant solutions $\gamma\equiv\pm\sqrt{8h}$. We assume that one of these constant solutions can be lifted to a Hamiltonian 
trajectory on the level $\mathcal H=h$. Since $\gamma$ is constant and nonzero, the first Hamilton equation forces $v\equiv-1/2$. This value is compatible 
with the energy constraint because
\[
\mathcal H\left(\gamma,-\frac12\right)=\frac{\gamma^2}{8}=h.
\]
However, the second Hamilton equation would then imply
\[
0=\dot v=\gamma v(v+1)=-\frac{\gamma}{4}\neq0 .
\]

\subsection{Regular equilibria of the MoCH system}
\label{tw:CH-equilibria}

Let $F$ and $G$ denote the first and second components, respectively, of the vector field defined by \eqref{tw:ham-ode}. Let $P_*=(\gamma_*,v_*)\in\Omega_c$ be an equilibrium of \eqref{tw:ham-ode}. Since $v_*-c\neq0$ on $\Omega_c$, the condition $G(P_*)=0$ is equivalent to
\[
Q(\gamma_*,v_*)=0.
\]
Substituting this relation into $F(P_*)=0$ yields the equilibrium conditions
\begin{equation}\label{tw:equilibrium-conditions}
 g+(\lambda-c+v_*)\gamma_*=0,
 \qquad \frac{\gamma_*^2}{2}+\lambda\varepsilon v_*=0.
\end{equation}

The Jacobian matrix of \eqref{tw:ham-ode} at $P_*$ is
\begin{equation}\label{tw:J}
 J_*=
 \begin{pmatrix}
 \gamma_*(c-v_*)/\lambda &\lambda\varepsilon-\gamma_*^2/\lambda\\
 (v_*-c)(\lambda-c+v_*)/\lambda &\gamma_*(v_*-c)/\lambda
 \end{pmatrix}.
\end{equation}
In particular, $\operatorname{tr} J_*=0$, and the characteristic polynomial is
\begin{equation} \label{cp}
\chi_{J_*}(z)=z^2+\det J_*\; .
\end{equation}
Setting $\mu^2=-\det J_*$, the eigenvalues satisfy $z^2=\mu^2$. If $\mu^2>0$, then the eigenvalues are real, nonzero, and of opposite signs, so $P_*$ is a 
hyperbolic saddle. On the other hand, if $\mu^2<0$, then $\det J_*>0$. Using the Hamiltonian structure
\[
J_*=\mathbb J D^2\mathcal H(P_*),
\qquad
\mathbb J=
\begin{pmatrix}
0&1\\
-1&0
\end{pmatrix},
\]
and the fact that $\det\mathbb J=1$, it follows that
\[
\det D^2\mathcal H(P_*)=\det J_*>0.
\]
Therefore the symmetric Hessian $D^2\mathcal H(P_*)$ is definite, and $P_*$ is a nondegenerate strict extremum of $\mathcal H$. By the Morse lemma, 
sufficiently small regular level sets surrounding $P_*$ are closed curves; consequently, $P_*$ is a nondegenerate center. Finally, 
if $\mu^2=0$, then $D^2\mathcal H(P_*)$ is singular and the equilibrium is degenerate; in this case the linearization alone does not determine the local phase 
portrait.

\smallskip

In the MoCH case, $\varepsilon=1$, the second equation in \eqref{tw:equilibrium-conditions} gives 
\begin{equation} \label{v-star}
v_*=-\gamma_*^2/(2\lambda) ,
\end{equation}
and substituting this expression into the first equation of \eqref{tw:equilibrium-conditions} yields the depressed cubic equation 
\begin{equation} \label{tw:depressed-cubic}
2 \lambda g - 2 \lambda (c - \lambda) \gamma_* - \gamma_*^3 = 0 .
\end{equation}
Accordingly, we introduce
\begin{equation}\label{tw:cubic}
 f(s)=s^3+2\lambda(c-\lambda)s-2\lambda g ,
 \qquad \rho(s)=s^2+2\lambda c ,
 \qquad P(s)=\left(s,-\frac{s^2}{2\lambda}\right) .
\end{equation}

\begin{theorem}
\label{tw:CH-classification}
The regular equilibria of the MoCH system are exactly the points $P(s)$, $s\in\mathbb R$, satisfying
\[
f(s)=0, \qquad \rho(s)\neq0.
\]
At such an equilibrium, the eigenvalues $z$ of the linearization satisfy
\begin{equation}\label{tw:classification-formula}
 z^2  = \frac{\rho(s)f'(s)}{4\lambda^2}.
\end{equation}
Consequently, $P(s)$ is a hyperbolic saddle if $\rho(s)f'(s)>0$, a nondegenerate center if $\rho(s)f'(s)<0$, and a degenerate equilibrium if and only if $f'(s)=0$.
\end{theorem}
\begin{proof}
Let $P_*=(\gamma_*,v_*)\in\Omega_c$ be a MoCH equilibrium.  The cubic equation \eqref{tw:depressed-cubic} 
gives exactly the condition $f(\gamma_*)=0$. Furthermore,
\[
v_*-c=-\frac{\gamma_*^2+2\lambda c}{2\lambda}=-\frac{\rho(\gamma_*)}{2\lambda}.
\]
Since $\lambda\neq0$, the regularity condition $P_*\in\Omega_c$ is therefore equivalent to $\rho(\gamma_*)\neq0$.
Conversely, if $s\in\mathbb R$ satisfies $f(s)=0$ and $\rho(s)\neq0$, then $P(s)\in\Omega_c$ and the two relations in \eqref{tw:equilibrium-conditions} 
hold with $\gamma_*=s$, so that $P(s)$ is an equilibrium. This proves the first statement.

For a fixed equilibrium $P(s)$, the Jacobian \eqref{tw:J} evaluates to
\[
J(P(s))=
\begin{pmatrix}
\dfrac{s \rho(s)}{2\lambda^2}
&
\dfrac{\lambda^2-s^2}{\lambda}
\\[3mm]
\dfrac{\rho(s) (\rho(s)-2\lambda^2)}{4\lambda^3}
&
-\dfrac{s\rho(s)}{2\lambda^2}
\end{pmatrix}.
\]
A direct computation then yields
\[
-\det J(P(s))
=
\frac{\rho(s)}{4\lambda^4}
\left[
s^2\rho(s)
+(\lambda^2-s^2)(\rho(s)-2\lambda^2)
\right]
=
\frac{\rho(s)}{4\lambda^2}
\left(3s^2+2\lambda(c-\lambda)\right)
=
\frac{\rho(s)f'(s)}{4\lambda^2}.
\]
By \eqref{cp}, the eigenvalues therefore satisfy
\[
z^2=-\det J(P(s))=\frac{\rho(s) f'(s)}{4\lambda^2},
\]
which proves \eqref{tw:classification-formula}. Since the sign of $z^2$ coincides with the sign of $\rho(s)f'(s)$, the classification follows from the general 
equilibrium analysis at the beginning of this subsection. Moreover, because $\rho(s)\neq0$ at a regular equilibrium, we have 
\[
\det J(P(s))=0 \quad\Longleftrightarrow\quad f'(s)=0 ,
\]
which establishes the degeneracy criterion.
\end{proof}

The discriminant of $f$ is
\begin{equation}\label{tw:discriminant}
 \mathfrak D  =-4\lambda^2  \bigl(8\lambda(c-\lambda)^3+27g^2\bigr).
\end{equation}
The function $f$ has three distinct real roots when $\mathfrak D>0$, one real root together with a non-real complex-conjugate pair when $\mathfrak D<0$, 
and a multiple real root when $\mathfrak D=0$. If $f$ has three distinct real roots $r_1<r_2<r_3$, then $f'(r_1)>0$, $f'(r_2)<0$, and $f'(r_3)>0$ and the above
result tell us that their types depend on the signs of $\rho(r_j)$. We also mention that the special root $s=0$, which occurs when $g=0$, yields the equilibrium $P_0=(0,0)$. This point is in $\Omega_c$ if and only if $c\ne0$, and if so, 
\begin{equation}\label{tw:origin}
 \mu^2=c(c-\lambda) .
\end{equation}
Consequently, $P_0$ is a saddle if $c(c-\lambda)>0$, a center if $c(c-\lambda)<0$, and (within $\Omega_c$) degenerate only in the case $c=\lambda$.

\begin{corollary}
\label{tw:periodic}
Let $P(s)\in\Omega_c$ be a nondegenerate center of the MoCH Hamiltonian system. Then $P(s)$ is surrounded by a one-parameter
family of smooth periodic traveling-wave profiles of the coupled MoCH system. 
\end{corollary}
\begin{proof}
Let $P_*=P(s)$ and set $h_*=\mathcal H(P_*)$. Since $P_*$ is a nondegenerate center, the Hessian $D^2\mathcal H(P_*)$ is definite. 
By the Morse lemma, a sufficiently small regular level curve $\{\mathcal H=h\}$ surrounding $P_*$ is a simple closed curve $\Gamma_h$
contained in $\Omega_c$; consequently, it is a periodic orbit of the desingularized system. We parametrize it as $(\gamma(\tau),v(\tau))$ with period 
$T_\tau>0$.

We return to the physical traveling coordinate $\zeta$. Along the orbit,
\[
\frac{d\zeta}{d\tau}=v(\tau)-c.
\]
Since $\Gamma_h\subset\Omega_c$, we have $v-c\neq0$ on $\Gamma_h$. Moreover, as $\Gamma_h$ is compact and connected, 
there exists $m>0$ such that $|v(\tau)-c|\ge m$ for all $\tau\in\mathbb R$. Hence
\[
\zeta(\tau)=\zeta_0+\int_{\tau_0}^{\tau}(v(\sigma)-c)\,d\sigma
\]
has nonvanishing derivative. The inverse function theorem therefore implies local invertibility, and since 
\[
|\zeta(\tau)-\zeta(\tau_0)|\ge m|\tau-\tau_0| ,
\]
we obtain $|\zeta(\tau)|\to\infty$ as $|\tau|\to\infty$. Thus $\zeta:\mathbb R\to\mathbb R$ is a diffeomorphism with inverse $\tau=\tau(\zeta)$.

Since $(\gamma(\tau),v(\tau))$ is $T_\tau$-periodic, the increment
\[
\zeta(\tau+T_\tau)-\zeta(\tau)=\int_{\tau}^{\tau+T_\tau}(v(\sigma)-c)\,d\sigma
\]
is a nonzero constant independent of $\tau$. Therefore, reparametrization by $\zeta$ preserves periodicity, and Proposition \ref{tw:desing} implies that 
$(\gamma(\tau(\zeta)),v(\tau(\zeta)))$ defines a smooth periodic traveling-wave profile of the coupled MoCH system.
\end{proof}

\subsection{Saddle--center bifurcations and singular collisions} \label{tw:bifurcations}

By Theorem~\ref{tw:CH-classification}, the regular equilibria correspond to roots $s$ of the cubic $f(s)=f(s;c,g)$ satisfying $\rho(s)\neq0$. 
As the parameters $(c,g)$ vary, the configuration of these equilibria may change, as two roots of $f$ may coalesce, or an equilibrium $P(s)$ may reach the 
singular line $\Sigma_c$. In the latter case the point ceases to be a regular equilibrium, although it remains an equilibrium of the desingularized Hamiltonian 
system \eqref{tw:ham-ode}. The following theorem characterizes these two scenarios and the intersection of the corresponding parameter curves.

\begin{theorem}
\label{tw:fold}
Fix $\lambda\ne0$ and recall from \eqref{tw:cubic} that $P(s)=\left(s,-\frac{s^2}{2\lambda}\right)$. Then:
\begin{enumerate}
\item The locus in the $(c,g)$-plane for which the MoCH equilibrium cubic $f(s;c,g)$ admits a multiple root is parametrized by
\begin{equation}\label{tw:fold-curve}
 c=\lambda-\frac{3a^2}{2\lambda},  \qquad  g=-\frac{a^3}{\lambda} ,  \qquad a\in\mathbb R .
\end{equation}
For $a\neq 0$ and $a^2\neq\lambda^2$, the equilibrium $P(a)$ corresponding to a double root $s=a$ lies in $\Omega_c$ and undergoes a generic 
Hamiltonian saddle--center bifurcation under transverse variation of $g$ with $c$ held fixed. More precisely, if we set $g=-a^3/\lambda+\eta$, for sufficiently 
small $\eta\neq 0$ there are two regular equilibria near $P(a)$, one hyperbolic saddle and one nondegenerate center, if $a\lambda\eta>0$, and no equilibria 
near $P(a)$ if $a\lambda\eta<0$. The remaining (simple) root corresponds to a hyperbolic saddle.

At $a=0$, the cubic has a triple root and $(c,g)=(\lambda,0)$. The associated equilibrium has a nilpotent linearization and is Lyapunov unstable.
Moreover, the multiple-root curve has a semicubical cusp at $(\lambda,0)$.

\item The parameter values for which an equilibrium $P(b)$, with $f(b;c,g)=0$, lies on the excluded line $\Sigma_c$, are exactly those on the curve 
\begin{equation}\label{tw:collision-curve}
 c=-\frac{b^2}{2\lambda},  \qquad g=- \lambda b,  \qquad b \in\mathbb R .
\end{equation}
We refer to \eqref{tw:collision-curve} as the \emph{collision curve}. The multiple-root curve \eqref{tw:fold-curve} and the collision curve intersect only at
\begin{equation} \label{tw:curve-intersection}
c=-\frac{\lambda}{2},
\qquad
g=\mp\lambda^2,
\qquad
a=b=\pm\lambda,
\end{equation}
and they are tangent at these two points.

At a collision for which the corresponding root $b$ of $f$ is simple, the algebraic equilibrium persists under small parameter variations. When the collision curve is crossed transversely along a path in the $(c,g)$-plane, this equilibrium changes its type between a hyperbolic saddle and a nondegenerate center, without creation or annihilation of algebraic equilibria.

At either intersection point, the collision root is a double root and it lies on $\Sigma_c$. If $c=-\lambda/2$ is held fixed, a transverse variation of 
$g$ that splits this double root into two nearby real roots produces two hyperbolic saddles.  In addition, the Jacobian matrix of the desingularized Hamiltonian 
vector field at the collision equilibrium is the zero matrix. 
\end{enumerate}
\end{theorem}

\begin{proof}
We establish part~{\em 1}. Recall that the polynomial $f$ is defined in \eqref{tw:cubic}. A multiple root $a$ of the equilibrium cubic is characterized by the 
system $f(a)=0$ and $f'(a)=0$. Solving these equations for $c$ and $g$ gives \eqref{tw:fold-curve}. For these parameter values, 
\begin{equation}\label{tw:cubic-factor}
f(s)=s^3-3a^2s+2a^3=(s-a)^2(s+2a) ,
\end{equation}
and moreover 
\[
\rho(a)=a^2+2\lambda c=2(\lambda^2-a^2) .
\]
Thus, if $a \neq 0$, $a$ is a double root and $-2a$ is a simple root. In addition, the expression for $\rho(a)$ (or a calculation using \eqref{tw:fold-curve}) 
implies that the equilibrium $P(a)$ belongs to $\Omega_c$ if and only if $a^2 \neq \lambda^2$.

Fix $a\neq0$ with $a^2\neq\lambda^2$, and let $(c_0,g_0)$ denote the associated point on the multiple-root curve, namely $c_0=\lambda-3a^2/(2\lambda)$ 
and $g_0=-a^3/\lambda$. The variation of $g$ with $c$ held fixed is transverse to the multiple-root curve, since \eqref{tw:fold-curve} implies
\[
\frac{dc}{da}=-\frac{3a}{\lambda}\neq0,
\]
so that the tangent to the multiple-root curve is not parallel to the $g$-axis.

Next, we consider the one-parameter perturbation
\[
c=c_0=\lambda-\frac{3a^2}{2\lambda},
\qquad
g=g_0+\eta=-\frac{a^3}{\lambda}+\eta,
\]
and seek roots near $a$ by writing $s=a+\xi$. Substitution into the equation $f(s)=0$ yields
\begin{equation}\label{tw:fold-root-equation}
\xi^2(3a+\xi)=2\lambda\eta .
\end{equation}
The left-hand side of  \eqref{tw:fold-root-equation} has a nondegenerate local minimum at $\xi=0$ if $a>0$, and a
nondegenerate local maximum if $a<0$. Consequently, for sufficiently small $\eta\neq0$, equation \eqref{tw:fold-root-equation} admits exactly two simple roots near $a$ when $a\lambda\eta>0$, and admits no root near $a$ when $a\lambda\eta<0$. At these two roots, the corresponding values of $f'$ have opposite signs. Since $\rho(a)\neq0$, the sign of $\rho$ is constant in a neighborhood of $a$. By Theorem~\ref{tw:CH-classification}, one of the two nearby equilibria is a hyperbolic saddle and the other is a nondegenerate center. To verify that the Hamiltonian saddle--center bifurcation is generic, we fix $c=c_0$ and write the Hamiltonian \eqref{tw:H} with 
$\varepsilon=1$, as
\[
\mathcal H(\gamma,v;g)= \frac{\lambda}{2}v^2 -\frac{v-c_0}{\lambda} \left(g\gamma+\frac{\lambda-c_0+v}{2}\gamma^2\right) .
\]
Introduce the canonical coordinates
\[
q=\gamma,\qquad p=v+\frac{\gamma^2}{2\lambda},
\]
and write
\[
\widetilde {\mathcal H}(q,p;g) =\mathcal H\left(q,p-\frac{q^2}{2\lambda};g\right).
\]
In these coordinates, $P(a)$ corresponds to $(a,0)$. A direct computation gives
\[
\widetilde {\mathcal H}_q(q,0;g) =-\frac{3q^2+2\lambda c_0}{4\lambda^3} f(q;c_0,g),
\qquad
\widetilde {\mathcal H}_p(q,0;g) =\frac{q}{2\lambda^2}f(q;c_0,g).
\]
Since $a$ is a double root, $f(a;c_0,g_0)=f_s(a;c_0,g_0)=0$ and it follows that $3a^2+2\lambda c_0=2\lambda^2$. Hence, at $(a,0;g_0)$,
\[
\widetilde {\mathcal H}_{qq}=\widetilde {\mathcal H}_{qp}=0,
\qquad
\widetilde {\mathcal H}_{pp} =\frac{\lambda^2-a^2}{\lambda}\neq 0,
\]
since we are assuming $a^2\neq\lambda^2$. Furthermore, using $f_{ss}(a;c_0,g_0)=6a$ and $f_g=-2\lambda$, we find
\[
\widetilde {\mathcal H}_{qqq}=-\frac{3a}{\lambda}\neq 0,
\qquad
\widetilde {\mathcal H}_{qg}=1\neq 0.
\]
Thus, the Hessian has rank one, the third derivative along its kernel is nonzero, and $\widetilde {\mathcal H}_{qg}(a,0;g_0)\neq 0$.
These are the standard nondegeneracy and transversality conditions for a generic Hamiltonian saddle--center bifurcation. 

The remaining root of \eqref{tw:cubic-factor} is $s=-2a$. At this root,
\[
f'(-2a)=9a^2 > 0 ,
\qquad
\rho(-2a)=4a^2+2\lambda\left(\lambda-\frac{3a^2}{2\lambda}\right)=a^2+2\lambda^2 > 0 .
\]
Thus, $P(-2a)\in\Omega_c$, and by Theorem~\ref{tw:CH-classification} it is a hyperbolic saddle.

We see from \eqref{tw:cubic-factor} that $f(s)$ has a triple root if and only if $a=0$, and in this case the root is $s=0$.
By \eqref{tw:fold-curve}, $(c,g)=(\lambda,0)$ and the Hamiltonian reduces to
\begin{equation}\label{tw:triple-H}
\mathcal H(\gamma,v)=\frac{v}{2\lambda}\bigl((\lambda^2-\gamma^2)v+\lambda\gamma^2\bigr).
\end{equation}
Near the origin, the zero level set consists of the two branches
\[
v=0,
\qquad
v=-\frac{\lambda\gamma^2}{\lambda^2-\gamma^2}.
\]
The line $v=0$ is invariant under the Hamiltonian flow: restricting the Hamilton equations to this line yields
\[
\dot v=0,
\qquad
\dot\gamma=\frac{\gamma^2}{2},
\]
so for $\gamma(0)=\gamma_0>0$ we obtain
\[
\gamma(\tau)=\frac{\gamma_0}{1-\gamma_0(\tau/2)}.
\]
In particular, initial data with arbitrarily small $\gamma_0>0$ leave a fixed neighborhood of the origin in finite positive $\tau$-time, and therefore the equilibrium 
is Lyapunov unstable. At $(0,0)$ the Jacobian is
\[
J(0,0)=
\begin{pmatrix}
0&\lambda\\
0&0
\end{pmatrix},
\]
which is nonzero and nilpotent. Finally, we note that the parametrization \eqref{tw:fold-curve} has a semicubical cusp at $a=0$, since
\[
(c-\lambda,g)=\left(-\frac{3}{2\lambda}a^2,-\frac{1}{\lambda}a^3\right).
\]

\smallskip

We now prove part {\it 2}. By Theorem~\ref{tw:CH-classification}, a real root $s$ of $f$ corresponds to a regular equilibrium
if and only if $\rho(s)\neq 0$. Hence an algebraic equilibrium $P(b)$ lies on the excluded line $\Sigma_c$ exactly when
$f(b;c,g)=0$ and $\rho(b)=0$.  Solving these equations for $c$ and $g$ gives \eqref{tw:collision-curve}.   

Along the collision curve,
\[
f_s(b;c,g)=3b^2+2\lambda(c-\lambda) =2(b^2-\lambda^2) ,
\]
and substituting \eqref{tw:collision-curve} into $f(s;c,g)$ we find 
\[
f(s;c,g)=s^3-(b^2+2\lambda^2)s+2\lambda^2b =(s-b)(s^2+bs-2\lambda^2) .
\]
The quadratic factor has discriminant $b^2+8\lambda^2>0$ and hence has two distinct real roots. Therefore, $f$ has a multiple root if and
only if $b$ is also a root of the quadratic factor, i.e., $2b^2-2\lambda^2=0$. Consequently,
\[
a=b=\pm\lambda,\qquad
c=-\frac{\lambda}{2},\qquad
g=-\lambda b=\mp\lambda^2 ,
\]
which proves \eqref{tw:curve-intersection}. 
The multiple-root and collision curves are tangent at their intersection points, since the parametrizations \eqref{tw:fold-curve} and \eqref{tw:collision-curve}  
satisfy
\[
\left(\frac{dc}{da},\frac{dg}{da}\right) =3\left(\frac{dc}{db},\frac{dg}{db}\right) \qquad\text{at } a=b=\pm\lambda,
\]
and both tangent vectors are nonzero.

Next, let us consider a point $(c_0,g_0)$ on the collision curve corresponding to a simple root $b_0$ of $f$. Since
\[
f_s(b_0;c_0,g_0)=2(b_0^2-\lambda^2)\neq 0,
\]
the implicit function theorem yields a smooth function $r=r(c,g)$ defined on a neighborhood $U$ of $(c_0,g_0)$ such that
\[
r(c_0,g_0)=b_0,\qquad f(r(c,g);c,g)=0,\quad (c,g)\in U.
\]
Thus, the corresponding algebraic equilibrium $P(r(c,g))$ persists under small parameter variations. We define
\[
R(c,g)=r(c,g)^2+2\lambda c.
\]
Then, the equilibrium $P(r(c,g))$ belongs to $\Omega_c$ if and only if $R(c,g)\neq 0$. Moreover, by the characterization of the collision curve established
above and the local uniqueness of $r$, this curve coincides locally with the zero set of $R$. 
Differentiating $f(r(c,g);c,g)=0$ with respect to $c$ gives
\[
\frac{\partial r}{\partial c}(c_0,g_0) =-\frac{\lambda b_0}{b_0^2-\lambda^2},
\]
and hence
\[
\frac{\partial R}{\partial c}(c_0,g_0) =2b_0\frac{\partial r}{\partial c}(c_0,g_0)+2\lambda = -\frac{2\lambda^3}{b_0^2-\lambda^2}\neq 0.
\]
Consequently, $R$ changes sign under a transverse crossing of the collision curve. Since $f_s(r(c,g);c,g)$ remains nonzero and has constant
sign near $(c_0,g_0)$, Theorem~\ref{tw:CH-classification} implies that the equilibrium changes its type between a hyperbolic saddle and a nondegenerate 
center, without creation or annihilation of algebraic equilibria.

Finally, we consider either intersection point, at which $a=b=\pm\lambda$, $c=-\lambda/2$, and $g_0=-\lambda b$. Holding $c$ fixed and writing
$g=g_0+\eta$, the analysis of \eqref{tw:fold-root-equation} shows that  for sufficiently small $\eta\neq 0$, there are
two distinct roots near $b$ if $b\lambda\eta>0$, and no such roots if $b\lambda\eta<0$.

Assume that $b\lambda\eta>0$. At $c=-\lambda/2$ we have
\[
\rho(s)=s^2-\lambda^2,\qquad f_s(s;c,g)=3(s^2-\lambda^2).
\]
Since the two nearby roots $s$ satisfy $s\neq b$ and we can also assume $s\neq-b$, we have 
\[
\rho(s)f_s(s;c,g)=3(s^2-\lambda^2)^2>0 ,
\]
and hence, by Theorem~\ref{tw:CH-classification}, both corresponding equilibria are hyperbolic saddles.  
Moreover, the Jacobian matrix of the vector field defined by \eqref{tw:ham-ode} at the collision equilibrium $P(b)=(b,c)$ is
\[
\left( \begin{array}{cc}
0&(\lambda^2-b^2)/ \lambda \\
0&0
\end{array}
\right) .
\]
Thus, at either intersection point the Jacobian vanishes, and the corresponding degeneracy is not a generic Hamiltonian saddle--center bifurcation.
\end{proof}

\begin{figure}[tbp]
\centering
\begin{tikzpicture}
\begin{axis}[
 width=0.88\linewidth,height=0.58\linewidth,
 xmin=-4.0,xmax=1.35,ymin=-5.3,ymax=5.3,
 xlabel={$c$},ylabel={$g$},
 axis lines=left,grid=major,grid style={gray!15},
 tick label style={font=\small},label style={font=\small},
 legend style={font=\small,at={(0.98,0.97)},anchor=north east,
               draw=none,fill=white},
 clip=false]
 \addplot[blue!75!black,thick,domain=-1.7:1.7,samples=251]
                ({1-1.5*x^2},{-x^3});
 \addlegendentry{Double-root curve}
 \addplot[red!75!black,thick,dashed,domain=-2.8:2.8,samples=251]
                ({-0.5*x^2},{-x});
 \addlegendentry{Singular-collision curve}
 \addplot[black,only marks,mark=*,mark size=2pt]
                coordinates {(-0.5,1) (-0.5,-1) (1,0)};
 \node[anchor=south west,font=\small] at (axis cs:-0.5,1)
                {$(-\tfrac12,1)$};
 \node[anchor=north west,font=\small] at (axis cs:-0.5,-1)
                {$(-\tfrac12,-1)$};
 \node[anchor=north east,font=\small] at (axis cs:1,0)
                {$\ (1,0)$};
\end{axis}
\end{tikzpicture}
\caption{The two parameter curves for $\lambda=1$ (Theorem~2.5). The multiple-root curve $(c,g)=(1-3a^2/2,-a^3)$ has a semicubical cusp
at $(1,0)$, whereas the collision curve is $(c,g)=(-b^2/2,-b)$. The two curves are tangent at their intersection points $(-1/2,\pm1)$, where the double equilibrium
lies on $\Sigma_c$. Away from these intersections and the cusp, the multiple-root curve corresponds to generic Hamiltonian saddle--center bifurcations.}
\label{fig:tw:geometry}
\end{figure}
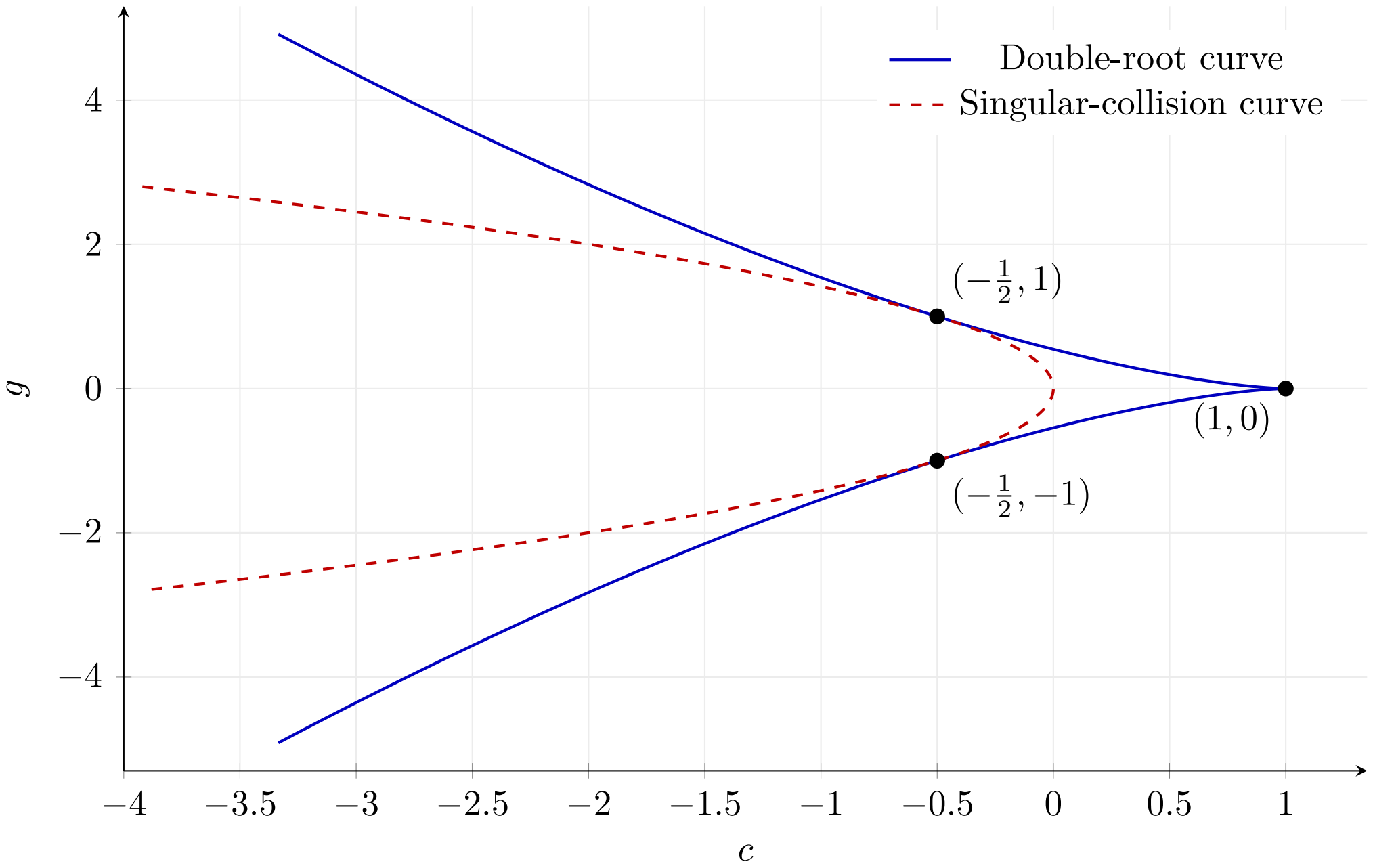

Figure~\ref{fig:tw:geometry} shows the two parameter curves for $\lambda=1$.

\begin{remark}
At every point of the collision curve \eqref{tw:collision-curve}, the constant profile $\gamma\equiv b$, $v\equiv c$ satisfies the original traveling-wave equations 
\eqref{tw:profiles}. Thus, the exclusion of the corresponding equilibrium from the regular region $\Omega_c$ does not imply the loss of a solution to the
original equations.

When $b^2\neq\lambda^2$, there is also a nonconstant classical local profile passing through the point $P(b)=(b,c)$, namely,
\[
\gamma(\zeta) =\lambda
\frac{b\cosh u+\lambda\sinh u}
{\lambda\cosh u+b\sinh u} ,
\qquad 
v(\zeta) =-\frac{b^2}{2\lambda} +\frac{\lambda^2-b^2}{\lambda}\sinh^2u ,
\]
in which $u=(\zeta-\zeta_0)/2$. At $\zeta=\zeta_0$,
\[
\gamma(\zeta_0)=b,\qquad
v(\zeta_0)=c,\qquad
v'(\zeta_0)=0,
\]
whereas
\[
\gamma'(\zeta_0)=v''(\zeta_0)
=\frac{\lambda^2-b^2}{2\lambda}\neq0.
\]
Consequently, this nonconstant profile has quadratic contact with $\Sigma_c$. The constant and nonconstant profiles have the same values of
$\gamma$, $v$, and $v'$ at $\zeta_0$, but different values of $\gamma'$.

When $|b|<|\lambda|$, the nonconstant profile is globally smooth, but $|v(\zeta)|\to\infty$ as $\zeta\to\pm\infty$. When $|b|>|\lambda|$, the denominator of 
$\gamma$ vanishes at a finite value of $\zeta$, where $\gamma$ has a simple pole. Thus, these nonconstant profiles do not provide
a global connection between finite asymptotic states.
\end{remark}

\subsection{MoHS equilibria and their instability}
\label{tw:HS-equilibria}

The MoHS case $\varepsilon=0$ exhibits a different equilibrium structure. For a regular equilibrium
$P_* \in \Omega_c$, the conditions \eqref{tw:equilibrium-conditions} force $\gamma_*=0$ and $g=0$. Consequently, no regular
equilibria exist when $g\neq0$, while for $g=0$ the set of regular equilibria is
\begin{equation}
E=\{(0,v):v\neq c\}\subset\Omega_c .
\end{equation}

For $g=0$, the Hamiltonian and the associated desingularized MoHS system take the form
\begin{equation} 
H(\gamma,v) =-\frac{\gamma^2}{2\lambda}(v-c)(v-c+\lambda)
\end{equation}
and 
\begin{equation} \label{tw:hs-hamiltonian}
\dot\gamma =-\frac{\gamma^2}{\lambda} \left(v-c+\frac{\lambda}{2}\right) , 
\qquad 
\dot v =\frac{\gamma}{\lambda}(v-c)(v-c+\lambda)
\end{equation}
respectively. For $(0,v)\in E$, the Jacobian matrix of the vector field defined by \eqref{tw:hs-hamiltonian} is
\begin{equation}
J(0,v)=
\left( 
\begin{array}{cc}
0&0\\
(v-c)(v-c+\lambda)/\lambda&0
\end{array}
\right) ,
\end{equation}
which is nonzero except at the distinguished point $P^\dagger=(0,c-\lambda)$. Since $J(0,v)$ is nilpotent, every regular MoHS equilibrium is nonhyperbolic.

\begin{proposition}
\label{prop2.7}
For $\varepsilon=0$, there are no regular equilibria when $g\neq0$. For $g=0$, each point of $E$, viewed as an equilibrium of the desingularized
system, is Lyapunov unstable. Moreover, for any $g\in\mathbb R$, the desingularized MoHS system admits no non-constant periodic orbits in $\Omega_c$.
\end{proposition}

\begin{proof}
The first statement has already been established. To prove the absence of nonconstant periodic orbits, we note that for $\varepsilon=0$ system 
\eqref{tw:ham-ode} gives
\[
\frac{d}{d\tau}\big[\gamma(v-c)\big]
=\frac12(v-c)\gamma^2.
\]
If $(\gamma,v)$ is a periodic solution of period $T$ contained in $\Omega_c$, then
\[
\int_0^T (v(\tau)-c)\gamma(\tau)^2\,d\tau=0.
\]
Since $v-c$ has constant sign and never vanishes, we have $\gamma\equiv0$. The second equation in (2.6) then reduces to
\[
\dot v=\frac{g}{\lambda}(v-c),
\]
which admits no non-constant periodic solutions.

We next establish pointwise Lyapunov instability for $g=0$ using Chetaev's criterion, see \cite[Theorem 4.3]{Khalil2002}. Fix $P_0=(0,v_0)\in E$ with
$v_0\neq c-\lambda$. Define
\[
a_0=\frac{(v_0-c)(v_0-c+\lambda)}{\lambda}\neq0,
\qquad
\sigma=\operatorname{sgn}(a_0),
\]
and set $V(\gamma,v)=\sigma\gamma(v-v_0)$. Along solutions of \eqref{tw:hs-hamiltonian},
\[
\dot V
=\sigma\gamma^2
\left[
\frac{(v-c)(v-c+\lambda)}{\lambda}
-\frac{v-c+\lambda/2}{\lambda}(v-v_0)
\right].
\]
The bracketed term equals $a_0$ at $v=v_0$. Hence, $\sigma$ times this term is strictly positive in a sufficiently small neighborhood $U$ of $P_0$.
Consequently, on
\[
D=\{(\gamma,v)\in U:V(\gamma,v)>0\},
\]
we have $V>0$ and $\dot V>0$, while $V=0$ on $\partial D\cap U$. Since $P_0\in\partial D$, Chetaev's criterion implies that $P_0$ is Lyapunov unstable.

It remains to consider the distinguished equilibrium $P^\dagger=(0,c-\lambda)$. Choose $V(\gamma,v)=\gamma$, so that
\[
\dot V=-\frac{\gamma^2}{\lambda}
\left(v-c+\frac{\lambda}{2}\right).
\]
At $v=c-\lambda$ the coefficient of $\gamma^2$ equals $1/2$. Hence, in a sufficiently small neighborhood $U$ of $P^\dagger$ one has $\dot V>0$
whenever $\gamma>0$. Thus, on
\[
D=\{(\gamma,v)\in U:\gamma>0\},
\]
we have $V>0$ and $\dot V>0$, while $V=0$ on $\partial D\cap U$. Since $P^\dagger\in\partial D$,
Chetaev's criterion again yields Lyapunov instability.
\end{proof}

Since the regular MoHS equilibria form the nonisolated family $E$ when $g=0$ and disappear entirely when $g\neq0$, there is no isolated saddle--center
bifurcation of the type observed in the MoCH case.

\subsection{Distributional traveling-wave framework}
\label{tw:weak-framework}
Before constructing MoCH and MoHS traveling-wave profiles in Sections~\ref{tw:CH-profiles-section} and~\ref{tw:HS-profiles-section}, we introduce a weak formulation that accommodates jump discontinuities
and cusp singularities. Throughout this subsection, $D$ denotes differentiation in the sense of distributions, and $\gamma$ and $v$ are functions of the 
physical traveling-wave coordinate $\zeta=x-ct$. We recall that on an open interval $I\subset\mathbb R$ we have  the Sobolev inclusions
\begin{equation} \label{inclusions}
W^{1,2}_{\mathrm{loc}}(I)
\hookrightarrow W^{1,1}_{\mathrm{loc}}(I)
\hookrightarrow AC_{\mathrm{loc}}(I)
\hookrightarrow C^0(I)
\hookrightarrow L^\infty_{\mathrm{loc}}(I) ,
\end{equation}
in which $AC_{\mathrm{loc}}(I)$ denotes the space of locally absolutely continuous functions.
Here and throughout the paper, whenever a function admits a continuous representative, we identify it with that representative. 

\begin{definition}
\label{tw:weak-definition}
Let $I\subset\mathbb R$ be an open interval. A pair $(\gamma,v)$ is called a distributional traveling-wave profile on $I$ if $v$ and 
$\gamma (v-c)$ belong to $L^1_{\mathrm{loc}}(I)$, $\gamma\in L^2_{\mathrm{loc}}(I)$, and
\begin{equation}\label{tw:weak-profiles}
 D[\gamma(v-c)]=\frac{\gamma^2}{2}+\lambda\varepsilon v,
 \qquad
 D^2v-\varepsilon v=D\gamma+\frac{\gamma^2}{2\lambda}
 \quad\hbox{in }\mathcal D'(I).
\end{equation}
\end{definition}

\begin{lemma}
\label{tw:weak-constant}
Every profile in Definition~$\ref{tw:weak-definition}$ satisfies
\[
v\in W^{1,2}_{\mathrm{loc}}(I),
\qquad
D v -\gamma \in W^{1,1}_{\mathrm{loc}}(I),
\qquad
\gamma (v-c) \in W^{1,1}_{\mathrm{loc}}(I).
\]
In particular, $v$ is locally absolutely continuous. Moreover, there exists a unique constant $g\in\mathbb R$, common to the entire interval $I$, such that
\begin{equation}
\gamma(v-c+\lambda)=\lambda v'-g. \qquad \text{a.e. on }I.
\label{eq:global-traveling-first-integral}
\end{equation}
Equivalently,  $g$ is characterized by the equation $\lambda Dv=g+(\lambda-c+v)\gamma$ in $\mathcal D'(I)$. 
\end{lemma}

\begin{proof}
From the second equation in \eqref{tw:weak-profiles} we obtain
\[
D(Dv-\gamma)= f, \qquad \mbox{ in which } \qquad  f=\varepsilon v+\frac{\gamma^2}{2\lambda}\in L^1_{\mathrm{loc}}(I).
\]
Fix $\zeta_0\in I$ and define
\[
F(\zeta)=\int_{\zeta_0}^\zeta f(s)\,ds .
\]
Then, $F\in W^{1,1}_{\mathrm{loc}}(I)$ and $DF=f$ in $\mathcal D'(I)$. 
Since $Dv-\gamma$ and $F$ are distributional primitives of $f$,  
there exists $C\in\mathbb R$ such that (see \cite[Section~2.4, Theorem~2.4.1]{FriedlanderJoshi}) 
\[
Dv-\gamma=F+C \qquad\text{in } \quad \mathcal D'(I) .
\]
Setting $\chi=F+C$, we conclude that $\chi=Dv-\gamma\in W^{1,1}_{\mathrm{loc}}(I)$. By \eqref{inclusions},
$\chi\in L^\infty_{\mathrm{loc}}(I) \subset L^2_{\mathrm{loc}}(I)$. 
Since $\gamma\in L^2_{\mathrm{loc}}(I)$, we have $Dv=\gamma+\chi\in L^2_{\mathrm{loc}}(I)$. 

Applying the same fact to $v$ and a primitive of $\gamma + \chi$ we obtain $v\in W^{1,2}_{\mathrm{loc}}(I)$, so that \eqref{inclusions}
implies that $v$ is locally absolutely continuous.  We denote by $v'$ its weak derivative, so that $v'=\gamma+\chi$ a.e. on $I$.

We now use the first equation in \eqref{tw:weak-profiles}; we obtain
\[
D[\gamma(v-c)] =\frac{\gamma^2}{2}+\lambda\varepsilon v \in L^1_{\mathrm{loc}}(I) ,
\]
and therefore $\gamma(v-c)\in W^{1,1}_{\mathrm{loc}}(I)$. Combining the two equations in \eqref{tw:weak-profiles} and using $\chi=Dv-\gamma$, we obtain
\[
D[\gamma(v-c)-\lambda\chi]=0 \quad\text{in }\mathcal D'(I) .
\]
Since $I$ is connected, there exists a unique $g\in\mathbb R$ such that $\gamma(v-c)-\lambda\chi=-g$ a.e. on $I$.
Substituting $\chi=v'-\gamma$, we obtain \eqref{eq:global-traveling-first-integral}.
\end{proof}

\begin{corollary}
Let $(\gamma,v)$ be a distributional traveling-wave profile on an open interval $I\subseteq\mathbb{R}$. Then, the set
\[
J=\{\zeta\in I:v(\zeta)\neq c\}
\]
is open, and both $\gamma$ and $v$ are smooth on $J$ and satisfy the classical traveling-wave system \eqref{tw:physical-ode}.
In particular, any loss of regularity of the profile can occur only on the subset $\{\zeta\in I:v(\zeta)=c\}$. 
\end{corollary}

\begin{proof}
By Lemma \eqref{tw:weak-constant} and the inclusions \eqref{inclusions}, we know that  $v$ and  $\gamma (v-c)$ are continuous,  
and therefore $J$ is open. The identity $\gamma=\gamma (v-c)/(v-c)$ implies that $\gamma$ is continuous on $J$. 

Lemma \eqref{tw:weak-constant} also tells us that there exists a constant $g\in\mathbb{R}$ such that
\[
\lambda v' = g+(\lambda-c+v)\gamma \qquad\text{a.e. on }J .
\]
Since the right-hand side is continuous, it follows that $v\in C^1(J)$ and the identity holds pointwise on $J$. 
Similarly, the first equation in \eqref{tw:weak-profiles} gives
\[
D[\gamma(v-c)] =\frac{\gamma^2}{2}+\lambda \varepsilon v .
\]
Since the right-hand side is continuous and $\gamma (v-c)$ is locally absolutely continuous, $\gamma (v-c)\in C^1(J)$.
Dividing by the nowhere-vanishing $C^1$ function $v-c$, we obtain $\gamma\in C^1(J)$.

Consequently, the pair $(\gamma,v)$ satisfies the classical traveling-wave system \eqref{tw:physical-ode}.
Since the right-hand side of this system defines a smooth vector field on $\Omega_c$, standard ODE regularity implies that $\gamma,v\in C^\infty(J)$. 
\end{proof}

We next verify that the weak profile formulation is consistent with the original PDE system.

\begin{lemma} \label{tw:weak-lift}
Let $I\subseteq\mathbb{R}$ be an open interval, let $c\in\mathbb{R}$, and set $\mathcal{O}_I = \{(x,t)\in\mathbb{R}^2:x-ct\in I\}$. 
Let $\gamma,v:I\to\mathbb{R}$ be measurable functions, and define
\[
\Gamma(x,t)=\gamma(x-ct), \qquad V(x,t)=v(x-ct) .
\]
The pair $(\gamma,v)$ is a distributional traveling-wave profile in the sense of Definition~$2.8$ if and only if $(\Gamma,V)$
is a distributional solution of \eqref{eq:coupled-system} on $\mathcal{O}_I$ in the sense of Subsection~$1.1$.
Moreover, whenever these equivalent conditions hold, we have
\[
\Gamma,V_x\in L^2_{\mathrm{loc}}(\mathcal{O}_I) , \qquad \mbox{ and } \qquad 
V_x(x,t)=v'(x-ct)
\quad\text{for a.e. }(x,t)\in\mathcal{O}_I ,
\]
where $v'$ denotes the weak derivative of $v$. In particular, if $I=\mathbb{R}$, the associated traveling wave defines a global distributional solution of
\eqref{eq:coupled-system} on $\mathbb{R}^2$.
\end{lemma}

\begin{proof}
We consider the diffeomorphism
\[
\Psi:I\times\mathbb{R}\longrightarrow\mathcal{O}_I,
\qquad
\Psi(\zeta,t)=(\zeta+ct,t) .
\]
We first observe that for any measurable function $f:I\to\mathbb{R}$ and any $1\leq p<\infty$, Fubini's theorem and the change of variables $\Psi$
imply that the function $F(x,t)=f(x-ct)$ satisfies
\[
F\in L^p_{\mathrm{loc}}(\mathcal{O}_I) \quad\Longleftrightarrow\quad f\in L^p_{\mathrm{loc}}(I) .
\]

Suppose now that $(\gamma,v)$ satisfies Definition~2.8. Then, the preceding observation implies that
\[
\Gamma,\ V,\ \Gamma^2,\ \Gamma V \in L^1_{\mathrm{loc}}(\mathcal{O}_I)  , 
\]
in which we have used the identity $\gamma v=\gamma(v-c)+c\gamma$. 

We will need some identities involving test functions. Given $\varphi\in C_c^\infty(\mathcal{O}_I)$, we define
\[
\phi(\zeta)
=
\int_{\mathbb{R}}
\varphi(\zeta+ct,t)\,dt ,
\]
so that $\phi\in C_c^\infty(I)$. Differentiating under the integral sign, we obtain
\[
\phi'(\zeta)
=
\int_{\mathbb{R}}
\varphi_x(\zeta+ct,t)\,dt,
\qquad
\phi''(\zeta)
=
\int_{\mathbb{R}}
\varphi_{xx}(\zeta+ct,t)\,dt ,
\]
and integrating the identity $\displaystyle \frac{d}{dt} \varphi(\zeta+ct,t) = c\varphi_x(\zeta+ct,t) + \varphi_t(\zeta+ct,t)$ 
we find
\[
\int_{\mathbb{R}}
\varphi_t(\zeta+ct,t)\,dt
=
-c\phi'(\zeta).
\] 
The change of variables $\Psi$, Fubini's theorem, and the definition of the weak derivative, imply 
\[
\begin{aligned}
\langle V_x,\varphi\rangle &=
-\int_{\mathcal{O}_I} V(x,t)\varphi_x(x,t)\,dx\,dt =
-\int_I v(\zeta)\phi'(\zeta)\,d\zeta = \int_I v'(\zeta)\phi(\zeta)\,d\zeta \\
&= \int_{\mathcal{O}_I} v'(x-ct)\varphi(x,t)\,dx\,dt .
\end{aligned}
\]
Since $v'\in L^2_{\mathrm{loc}}(I)$ by Lemma 2.9, we conclude
\[
V_x(x,t)=v'(x-ct) \quad\text{a.e. on }\mathcal{O}_I, \qquad V_x\in L^2_{\mathrm{loc}}(\mathcal{O}_I).
\]

Using the preceding identities, we obtain
\begin{eqnarray}
\left\langle
\Gamma_t+(\Gamma V)_x
-\frac{\Gamma^2}{2}-\lambda\varepsilon V,
\varphi
\right\rangle  & = &
-\int_{\mathcal{O}_I}
\left[
\Gamma\varphi_t+\Gamma V\varphi_x
+\left(\frac{\Gamma^2}{2}
+\lambda\varepsilon V\right)\varphi
\right]\,dx\,dt \nonumber \\
 & = &
-\int_I
\left[
\gamma(v-c)\phi'
+\left(\frac{\gamma^2}{2}
+\lambda\varepsilon v\right)\phi
\right]\,d\zeta \nonumber \\
&= &
\left\langle
D[\gamma(v-c)]
-\frac{\gamma^2}{2}
-\lambda\varepsilon v,\phi
\right\rangle , \label{1eq} 
\end{eqnarray} 
and similarly,
\begin{equation}  \label{2eq}
\left\langle
V_{xx}-\varepsilon V-\Gamma_x -\frac{\Gamma^2}{2\lambda},\varphi \right\rangle
=
\left\langle
D^2v-\varepsilon v-D\gamma
-\frac{\gamma^2}{2\lambda},\phi
\right\rangle .
\end{equation}
Thus, since $\varphi\in C_c^\infty(\mathcal{O}_I)$ is arbitrary and the right-hand sides of (\ref{1eq}) and (\ref{2eq}) vanish by (\ref{tw:weak-profiles}),  
both equations in \eqref{eq:coupled-system} hold in $\mathcal D'(\mathcal O_I)$. 

Conversely, suppose that $(\Gamma,V)$ is a distributional solution of  \eqref{eq:coupled-system} on $\mathcal{O}_I$ in the sense of Subsection~\ref{sec:weak-notation}.
By the local integrability assumptions in that subsection and our previous arguments, the corresponding functions $v,\gamma$ satisfy
\[
\gamma\in L^2_{\mathrm{loc}}(I),\qquad v,\gamma(v-c)\in L^1_{\mathrm{loc}}(I).
\]
Now, given an arbitrary $\phi\in C_c^\infty(I)$, we choose $\eta\in C_c^\infty(\mathbb{R})$ satisfying $\int_{\mathbb{R}}\eta(t)\,dt=1$, 
and define $\varphi(x,t)=\phi(x-ct)\eta(t)$. Then, $\varphi\in C_c^\infty(\mathcal{O}_I)$ and
\[
\int_{\mathbb{R}}\varphi(\zeta+ct,t)\,dt
=
\phi(\zeta).
\]
Equations \eqref{1eq} and \eqref{2eq} then imply that \eqref{tw:weak-profiles} holds in
$\mathcal D'(I)$. Hence $(\gamma,v)$ is a distributional traveling-wave profile in the sense of Definition~2.8. The remaining regularity assertions
follow from the first part of the proof.
\end{proof}

\begin{lemma}\label{lemma 2.12}
Let $(\gamma,v)$ be a distributional traveling-wave profile on an open interval $I$, in the sense of Definition~2.8.

Suppose that, at some point $\zeta_0\in I$, $\gamma$ has finite essential one-sided limits. Then the weak derivative $v'$ also has finite
essential one-sided limits at $\zeta_0$.

For any function $a$ possessing finite essential one-sided limits at $\zeta_0$, denote its jump by
\[
[a]_{\zeta_0}:=a(\zeta_0^+)-a(\zeta_0^-).
\]
The following transmission conditions hold:
\begin{equation}
[v]_{\zeta_0}=0,\qquad
[v']_{\zeta_0}=[\gamma]_{\zeta_0},\qquad
[\gamma(v-c)]_{\zeta_0}=0.
\end{equation}
In particular, if $[\gamma]_{\zeta_0}\neq0$, then $v(\zeta_0)=c$.
\end{lemma}
\begin{proof}
By Lemma~\ref{tw:weak-constant} and the inclusions \eqref{inclusions}, the functions $v$, $\chi=v'-\gamma$, and $\gamma(v-c)$ are locally absolutely 
continuous. Continuity of $v$ yields
\[
[v]_{\zeta_0}=0.
\]
Moreover, since
\[
v'=\gamma+\chi\qquad\text{a.e. on }I ,
\]
the existence of finite essential one-sided limits of $\gamma$, together with continuity of $\chi$, implies that $v'$ has finite essential one-sided
limits and
\[
[v']_{\zeta_0}=[\gamma]_{\zeta_0}.
\]
Finally, continuity of $\gamma(v-c)$ implies
\[
0=[\gamma(v-c)]_{\zeta_0} =(v(\zeta_0)-c)[\gamma]_{\zeta_0}.
\]
Consequently, if $[\gamma]_{\zeta_0}\neq0$, then $v(\zeta_0)=c$. 
\end{proof}

\begin{remark}
\label{tw:interface-calculus}
Let $f$ be smooth on $I\setminus\{\zeta_0\}$ with finite one-sided limits at $\zeta_0$.
Write $f'_{\mathrm{cl}}$ and $f''_{\mathrm{cl}}$ for the classical derivatives on $I\setminus\{\zeta_0\}$, viewed as locally integrable functions on $I$.
Then distributional differentiation adds Dirac terms: 

If $f'_{\mathrm{cl}}\in L^1_{\mathrm{loc}}(I)$, then
\[
Df = f'_{\mathrm{cl}} + [f]_{\zeta_0}\,\delta_{\zeta_0}.
\]
If, in addition, $f'$ has finite one-sided limits at $\zeta_0$ and $f''_{\mathrm{cl}}\in L^1_{\mathrm{loc}}(I)$, then
\[
D^2 f = f''_{\mathrm{cl}} + [f']_{\zeta_0}\,\delta_{\zeta_0} + [f]_{\zeta_0}\,\delta'_{\zeta_0}.
\]
In particular, if $f$ is continuous at $\zeta_0$ (so $[f]_{\zeta_0}=0$), then
\[
D^2 f = f''_{\mathrm{cl}} + [f']_{\zeta_0}\,\delta_{\zeta_0}.
\]
\end{remark}

\begin{example}
\label{ex:tw-glued-contact}
We construct a weak MoCH traveling wave by \emph{gluing} the constant profile and the nonconstant profile from Remark 2.6, at a simple collision. 
Let $\lambda\neq 0$ and $s^2\neq\lambda^2$, and define
\[
  c=-\frac{s^2}{2\lambda},
  \qquad
  g=-\lambda s.
\]
Fix an interface location $\zeta_0\in\mathbb R$ and set $\xi=\zeta-\zeta_0$.
On any interval where the denominator does not vanish, a non-constant classical profile is given by
\[
  \gamma_+(\zeta)=\lambda
  \frac{s\cosh(\xi/2)+\lambda\sinh(\xi/2)}
       {\lambda\cosh(\xi/2)+s\sinh(\xi/2)},
  \qquad
  v_+(\zeta)=c+\frac{\lambda^2-s^2}{\lambda}\sinh^2(\xi/2),
\]
whereas the constant profile is simply $\gamma_-\equiv s$ and $v_-\equiv c$.
Both pairs solve the classical traveling-wave equations \eqref{tw:profiles} with $\varepsilon=1$.

We define the glued profile by
\begin{equation}\label{eq:tw-glued-contact}
(\gamma(\zeta),v(\zeta))=
\begin{cases}
(s,c), & \zeta\leq\zeta_0,\\[1mm]
(\gamma_+(\zeta),v_+(\zeta)), & \zeta>\zeta_0.
\end{cases}
\end{equation}
This definition is valid on a neighborhood $I$ of $\zeta_0$, because the denominator in $\gamma_+$ equals $\lambda\neq0$ at $\zeta=\zeta_0$.
Now, since
\[
\lambda\cosh(\xi/2)+s\sinh(\xi/2)
=\lambda\cosh(\xi/2)
\left(1+\frac{s}{\lambda}\tanh(\xi/2)\right),
\]
the denominator does not vanish for $\xi>0$ if and only if $s/ \lambda> -1$, under our assumption $s^2\neq\lambda^2$.
Thus, the glued profile is defined on all of $\mathbb R$ precisely under this condition. 
We check that it satisfies Definition~\ref{tw:weak-definition}. At the interface we have
\[
  \gamma(\zeta_0^-)=\gamma(\zeta_0^+)=s,
  \qquad
  v(\zeta_0^-)=v(\zeta_0^+)=c,
  \qquad
  v'(\zeta_0^-)=v'(\zeta_0^+)=0,
\]
so in particular
\[
[\gamma]_{\zeta_0}=[v]_{\zeta_0}=[v']_{\zeta_0}=[\gamma(v-c)]_{\zeta_0}=0.
\]
Moreover, since both branches are smooth up to the interface, the integrability conditions in Definition~2.8 are satisfied.
By the interface formulas in Remark~2.13, the vanishing of the jumps implies that no Dirac terms appear in $D\gamma$, $D^2v$, or $D[\gamma(v-c)]$.
Thus, the distributional derivatives coincide with the corresponding classical derivatives almost everywhere on $I$. 
As the traveling-wave equations hold classically on $I\setminus\{\zeta_0\}$, they hold almost everywhere on $I$ and hence in $\mathcal D'(I)$.
Therefore $(\gamma,v)$ is a distributional traveling-wave profile in the sense of Definition~\ref{tw:weak-definition}; 
by Lemma~\ref{tw:weak-lift} it yields a distributional solution of the original MoCH system.
\end{example}

\begin{figure}[htbp]
\centering
\includegraphics[width=0.75\textwidth]{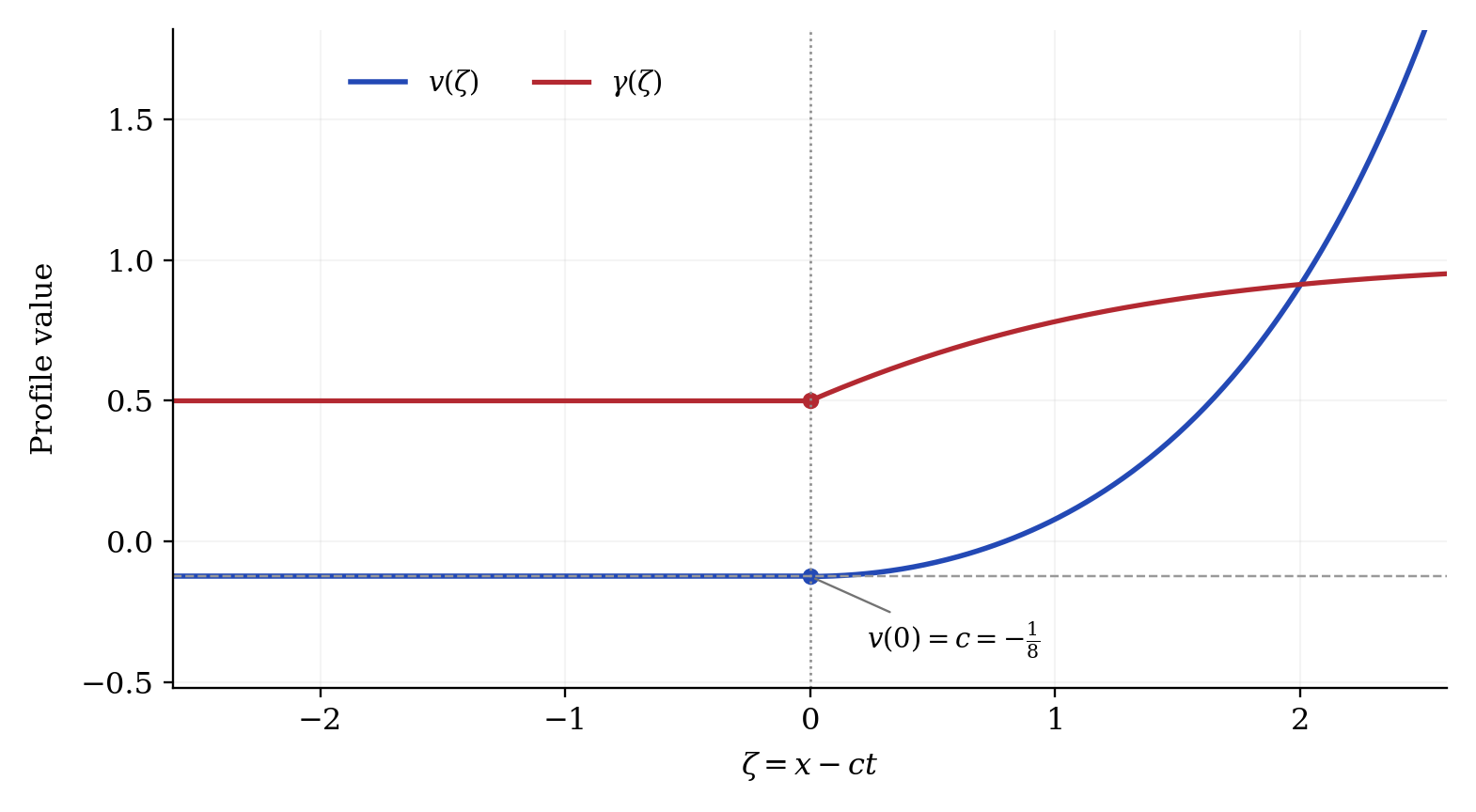}
\caption{The glued MoCH traveling-wave profile from Example~\ref{ex:tw-glued-contact} with $\lambda=1$, $s=1/2$, $\zeta_0=0$, and $c=-1/8$.
The red curve shows $\gamma$ and the blue curve shows $v$. Both components are continuous at the interface $\zeta=0$, where $v(0)=c$, but only 
$v$ is differentiable there. For $\zeta\leq 0$ the profile is constant.}
\label{fig:tw-glued-contact}
\end{figure}

\begin{remark}
Example~\ref{ex:tw-glued-contact} illustrates that gluing may preserve continuity of $\gamma$ and $v$ while creating a loss
of smoothness. Indeed, direct differentiation yields
\[
\gamma'(\zeta_0^-)=v''(\zeta_0^-)=0,\qquad
\gamma'(\zeta_0^+)=v''(\zeta_0^+)
=\frac{\lambda^2-s^2}{2\lambda}\neq0.
\]
Thus $\gamma$ is continuous but not differentiable at $\zeta_0$, while $v$ is $C^1$ but not $C^2$ at $\zeta_0$. In particular,
\[
[v'']_{\zeta_0}=[\gamma']_{\zeta_0}
=\frac{\lambda^2-s^2}{2\lambda}\neq0.
\]
For the parameters used in Figure~\ref{fig:tw-glued-contact} (namely $\lambda=1$, $s=1/2$, $\zeta_0=0$), the classical second derivative is
\[
v''(\zeta)=
\begin{cases}
0, & \zeta<0,\\[1mm]
\dfrac{3}{8}\cosh\zeta, & \zeta>0.
\end{cases}
\]
Unlike an ordinary peakon, $v$ is continuously differentiable at the interface: 
the first loss of regularity occurs at the level of $v''$.
\end{remark}

\begin{figure}[htbp]
\centering
\includegraphics[width=0.88\textwidth]{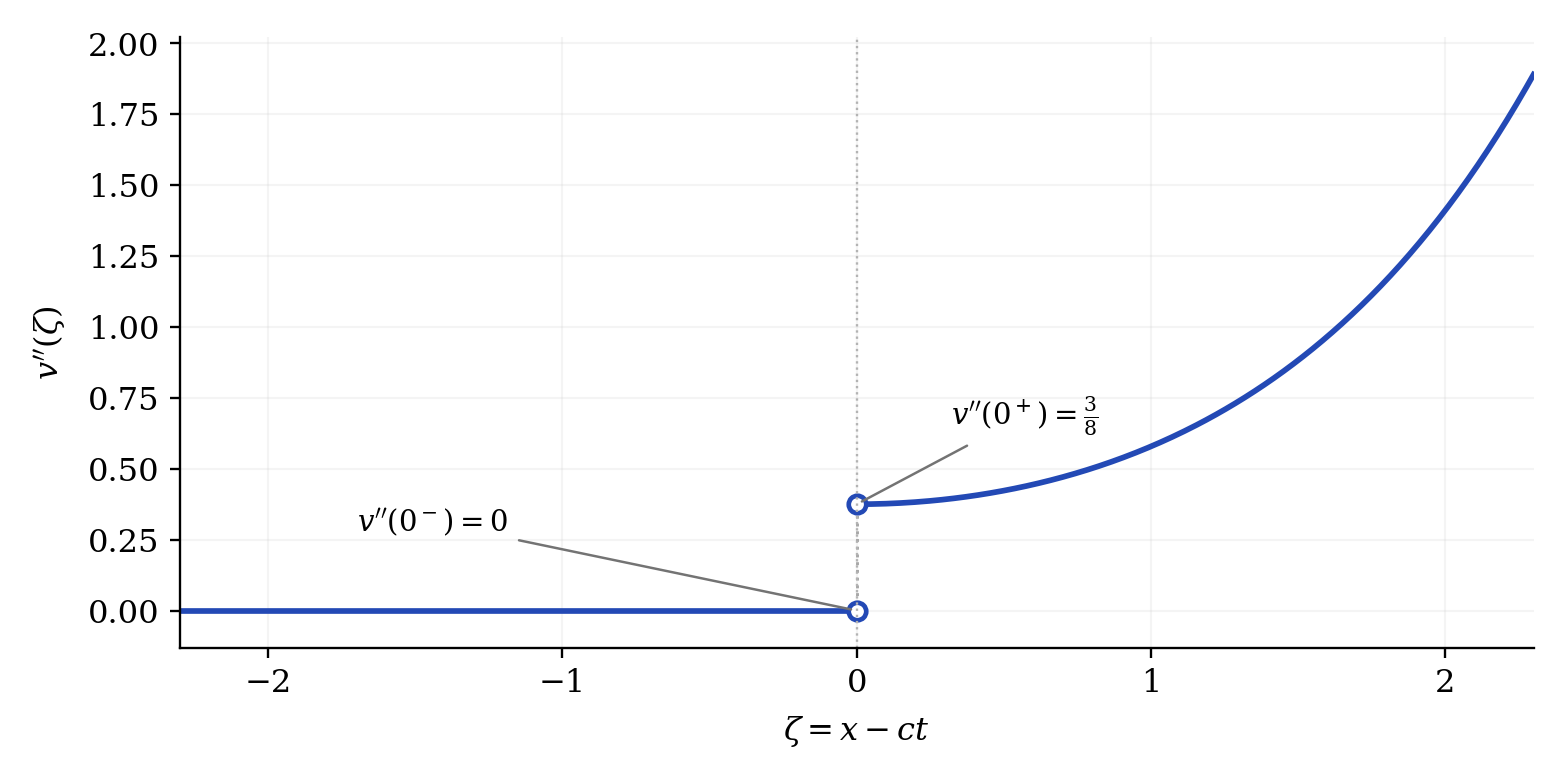}
\caption{Classical second derivative $v''$ of the glued profile in Figure~\ref{fig:tw-glued-contact}.
The open circles mark the traces $v''(0^-)=0$ and $v''(0^+)=3/8$. No value is assigned to $v''$ at the gluing point $\zeta=0$.}
\label{fig:tw-glued-vpp}
\end{figure}

\FloatBarrier

\section{Solitary waves and shock--peakons for MoCH}
\label{tw:CH-profiles-section}
\label{tw:profiles-section}

We now specialize to $\varepsilon=1$. We begin with smooth solitary waves associated with homoclinic orbits of the desingularized Hamiltonian
system \eqref{tw:ham-ode}, then construct the  global shock--peakon, and finally establish its uniqueness up to translation within a precise class of 
one-interface profiles. We use the notation introduced in \eqref{tw:cubic}.

\subsection{A smooth homoclinic family for MoCH}
\label{tw:solitary-section}

We let $P_s=(\gamma_s,v_s)$ be a regular hyperbolic saddle. By Theorem \ref{tw:CH-classification} we have 
\begin{equation}\label{tw:saddle-conditions}
 f(\gamma_s)=0,\qquad
 \rho(\gamma_s)\ne0,\qquad
 \rho(\gamma_s)f'(\gamma_s)>0,\qquad
 v_s=-\frac{\gamma_s^2}{2\lambda}.
\end{equation}
Let $h_s=\mathcal H(P_s)$. We use the discriminant $P_{4,h_s}$ defined in \eqref{tw:P4} and write the Hamiltonian in the form 
$\mathcal H = A v^2 + B v + C$, as in \eqref{tw:ABC}.

\begin{theorem}
\label{tw:solitary}
Assume that the conditions in \eqref{tw:saddle-conditions} hold, that $P_{4,h_s}$ has two real roots satisfying 
$\gamma_s<\gamma_1<\gamma_2$, and that
\begin{equation}\label{tw:A-condition}
 A \ne0 \mbox{ on } [\gamma_s,\gamma_1].
\end{equation}
Set $\alpha=\gamma_1-\gamma_s$ and $\beta=\gamma_2-\gamma_s$. Then, $\gamma_s$ is a double root of $P_{4,h_s}$ and the formulas
\begin{equation}\label{tw:solitary-gamma}
 \gamma(\tau)
=
\gamma_s+ \frac{2\alpha\beta} {\alpha+\beta+(\beta-\alpha) \cosh\!\left( \frac{\sqrt{\alpha\beta}}{2}(\tau-\tau_*) \right)} 
\end{equation}
\begin{equation}\label{tw:solitary-v}
 v(\tau)=\frac{\dot\gamma(\tau)-B(\gamma(\tau))}{2A(\gamma(\tau))},
 \qquad
 \zeta(\tau)=\zeta_0+\int_{\tau_*}^{\tau}(v(\sigma)-c)\,d\sigma ,
\end{equation}
where $\tau_* , \zeta_0 \in \mathbb R$, define a homoclinic orbit to $P_s$ and a smooth solitary-wave profile
of the coupled MoCH system. The map $\tau\mapsto\zeta$ is a monotone
diffeomorphism of $\mathbb R$ onto $\mathbb R$, and
\begin{equation}\label{tw:solitary-limits}
 (\gamma(\zeta),v(\zeta))\longrightarrow(\gamma_s,v_s)
 \qquad\hbox{as }\zeta\longrightarrow\pm\infty.
\end{equation}
\end{theorem}

\begin{proof}
We verify that $\gamma_s$ is a double root of $P_{4,h_s}$. Since $A(\gamma_s)\ne0$, the equations 
$\mathcal H_v(P_s)=0$ and $\mathcal H(P_s)=h_s$ give
\begin{equation}\label{tw:critical-ABC}
 B(\gamma_s)=-2A(\gamma_s)v_s,
 \qquad C(\gamma_s)-h_s=A(\gamma_s)v_s^2.
\end{equation}
Therefore $P_{4,h_s}(\gamma_s)=0$. We differentiate
$P_{4,h_s}=B^2-4A(C-h_s)$ and use
\eqref{tw:critical-ABC} to obtain 
\[
 P_{4,h_s}'(\gamma_s)
    =-4A(\gamma_s)\bigl(A'(\gamma_s)v_s^2
                      +B'(\gamma_s)v_s+C'(\gamma_s)\bigr)
    =-4A(\gamma_s)\mathcal H_\gamma(P_s)=0.
\]
Differentiating once more and using $\mathcal H_\gamma(P_s)=0$ gives
\begin{equation}\label{tw:quartic-double}
 P_{4,h_s}''(\gamma_s) =-2\bigl(\mathcal H_{\gamma\gamma}(P_s) \mathcal H_{vv}(P_s) -\mathcal H_{\gamma v}(P_s)^2\bigr)
  =-2\det D^2\mathcal H(P_s)=2\mu_s^2>0 .
\end{equation}
Thus $\gamma_s$ is a root of $P_{4,h_s}$ with multiplicity two.  Since the leading coefficient of $P_{4,h_s}$ is $1/4$, the assumed root configuration 
gives the equation 
\begin{equation}\label{tw:homoclinic-factor}
P_{4,h_s}(\gamma) = \frac14(\gamma-\gamma_s)^2 (\gamma-\gamma_1)(\gamma-\gamma_2).
\end{equation}
We seek a solution $\gamma(\tau)$ of \eqref{tw:quartic-ode} satisfying 
\begin{equation}\label{tw:homoclinic-ode}
\dot\gamma^{\,2} = \frac14(\gamma-\gamma_s)^2 (\gamma_1-\gamma)(\gamma_2-\gamma)\; , \qquad \gamma_s<\gamma(\tau) \leq\gamma_1.
\end{equation}
We prescribe $\gamma(\tau_*)=\gamma_1$ and $\dot\gamma(\tau_*)=0$. We take $\dot\gamma>0$ for 
$\tau<\tau_*$ and $\dot\gamma<0$ for $\tau>\tau_*$. Equation \eqref{tw:homoclinic-ode} becomes a pair of separable equations and the quadrature formula 
following equation \eqref{tw:quartic-ode} gives 
\[
|\tau-\tau_*|
=
2\int_{\gamma(\tau)}^{\gamma_1}
\frac{ds}
{(s-\gamma_s)
 \sqrt{(\gamma_1-s)(\gamma_2-s)}}.
\]
In terms of  $\alpha=\gamma_1-\gamma_s$ and $\beta=\gamma_2-\gamma_s$, the integral evaluates to
\[
|\tau-\tau_*|
=
\frac{2}{\sqrt{\alpha\beta}}
\operatorname{arcosh}
\left(
\frac{
\dfrac{2\alpha\beta}{\gamma-\gamma_s}
-(\alpha+\beta)}
{\beta-\alpha}
\right) ,
\]
and solving for $\gamma$ yields \eqref{tw:solitary-gamma}.
In particular, $\gamma(\tau_*)=\gamma_1$, $\gamma_s<\gamma(\tau)\leq\gamma_1$, and
\begin{equation} \label{estimacion}
\gamma(\tau)-\gamma_s
=
O\left(e^{-\frac{\sqrt{\alpha\beta}}2|\tau-\tau_*|}\right) ,
\qquad
\dot\gamma(\tau)
=
O\!\left(
e^{-\frac{\sqrt{\alpha\beta}}{2}|\tau - \tau_*|}
\right)\; ,
\qquad  |\tau|\to\infty .
\end{equation}
Thus $\gamma(\tau)\to\gamma_s$ as $\tau\to\pm\infty$, while $\gamma_1$ is its unique turning value.

We note that \eqref{tw:solitary-gamma} implies that $\gamma_s<\gamma(\tau)\leq\gamma_1$ for all $\tau\in\mathbb R$. Thus, \eqref{tw:A-condition} implies 
that $A(\gamma(\tau))\neq0$ for every $\tau$, and we obtain Equation \eqref{tw:solitary-v} for $v(\tau)$ from the reconstruction formula 
\eqref{tw:v-reconstruction} of Proposition~\ref{tw:quartic}. 

Since $\gamma$ was obtained using the projected equation  \eqref{tw:homoclinic-ode}, we must verify that these two functions solve the original 
Hamiltonian system. Equation \eqref{tw:solitary-v} for $v$ is equivalent to $\dot\gamma = 2A(\gamma)v+B(\gamma) = \mathcal H_v(\gamma,v)$. Moreover,  
using the definition of $P_{4,h_s}$ and \eqref{tw:quartic-ode}, we obtain
\[
4A(\gamma)\bigl(\mathcal H(\gamma,v)-h_s\bigr)
=
\bigl(2A(\gamma)v+B(\gamma)\bigr)^2
-P_{4,h_s}(\gamma) 
=
\dot\gamma^{\,2}-P_{4,h_s}(\gamma)
=0,
\]
and since $A(\gamma(\tau))\neq0$, we find that $\mathcal H(\gamma(\tau),v(\tau))=h_s$ for all $\tau$.
For $\tau\neq\tau_*$, $\dot\gamma(\tau)\neq0$. Differentiating the equation
$\mathcal H(\gamma(\tau),v(\tau))=h_s$ gives
\[
0 = \mathcal H_\gamma\dot\gamma +\mathcal H_v\dot v
=
\dot\gamma\bigl(\mathcal H_\gamma+\dot v\bigr) ,
\]
so that $\dot v=-\mathcal H_\gamma$ for $\tau\neq\tau_*$. Since $\gamma$ and $v$ are smooth, this identity
also holds at $\tau=\tau_*$ by continuity, and therefore $(\gamma(\tau),v(\tau))$ is a solution of the full Hamiltonian system on $\mathbb R$.

Finally, using \eqref{tw:critical-ABC}, the equation for $v$ in \eqref{tw:solitary-v}, and the asymptotic estimates (\ref{estimacion}), 
we obtain 
\begin{equation} \label{tw:v-decay}
v(\tau)-v_s
=
O\!\left(
e^{-\frac{\sqrt{\alpha \beta }}{2}\,|\tau-\tau_*|}
\right)
\qquad |\tau|\to\infty ,
\end{equation}
as $A$ and $B$ are smooth and $A$ is bounded away from zero on $[\gamma_s,\gamma_1]$. Hence
\[
(\gamma(\tau),v(\tau))
\longrightarrow
(\gamma_s,v_s)
\qquad\text{as }\tau\to\pm\infty,
\]
so the reconstructed Hamiltonian orbit is homoclinic to $P_s$. It remains to show that $\tau\mapsto\zeta(\tau)$
is a diffeomorphism of $\mathbb R$ onto $\mathbb R$. Since \eqref{tw:v-decay} holds and $v_s-c\neq0$, the orbit lies in the same half-plane 
$\Omega_c^\pm$ as $P_s$ for $|\tau|$ sufficiently large. Proposition~\ref{tw:desing} then implies that it cannot reach $\Sigma_c$ at any finite $\tau$. 
Hence, $v(\tau)-c$ has constant sign on $\mathbb R$. Moreover \eqref{tw:v-decay} implies that
\[
\zeta(\tau)
=
\zeta_0+\int_{\tau_*}^{\tau}(v(s)-c)\,ds
=
(v_s-c)\tau+O(1)
\qquad (\tau\to\pm\infty).
\]
Thus $\tau\mapsto\zeta$ is a smooth monotone diffeomorphism of $\mathbb R$ onto $\mathbb R$. By Proposition~\ref{tw:desing}, the
reparametrized orbit gives the corresponding physical traveling-wave profile, and \eqref{tw:solitary-limits} follows.
\end{proof}

For an explicit example satisfying the hypotheses of the preceding theorem, take
\begin{equation}\label{tw:solitary-example}
 \lambda=1,\qquad c=\frac12,\qquad g=\frac{21}{128},
 \qquad \gamma_s=-\frac34,\qquad v_s=-\frac9{32}.
\end{equation}
Here $f(s)=s^3-s-21/64$, $\rho(\gamma_s)=25/16$, and
$f'(\gamma_s)=11/16$. The energy of the saddle is $h_s=-279/32768$, and
\begin{equation}\label{tw:example-factor}
 P_{4,h_s}(s)=\frac14\left(s+\frac34\right)^2
                        \left(s+\frac18\right)
                        \left(s-\frac{31}{32}\right).
\end{equation}
Thus $\gamma_1=-1/8$, $\gamma_2=31/32$, and
$A(s)=(1-s^2)/2>0$ on $[-3/4,-1/8]$. All hypotheses hold, and
\begin{equation}\label{tw:example-profile}
 \gamma(\tau)=-\frac34+
 \frac{55}{4\left(15+7\cosh\left(
               \frac{5\sqrt{11}}{32}(\tau-\tau_*)\right)\right)}.
\end{equation}
The corresponding $v$ and $\zeta$ are given by
\eqref{tw:solitary-v}. The profile has the pedestal $(-3/4,-9/32)$ and
stays in the half-plane $v<c$. 

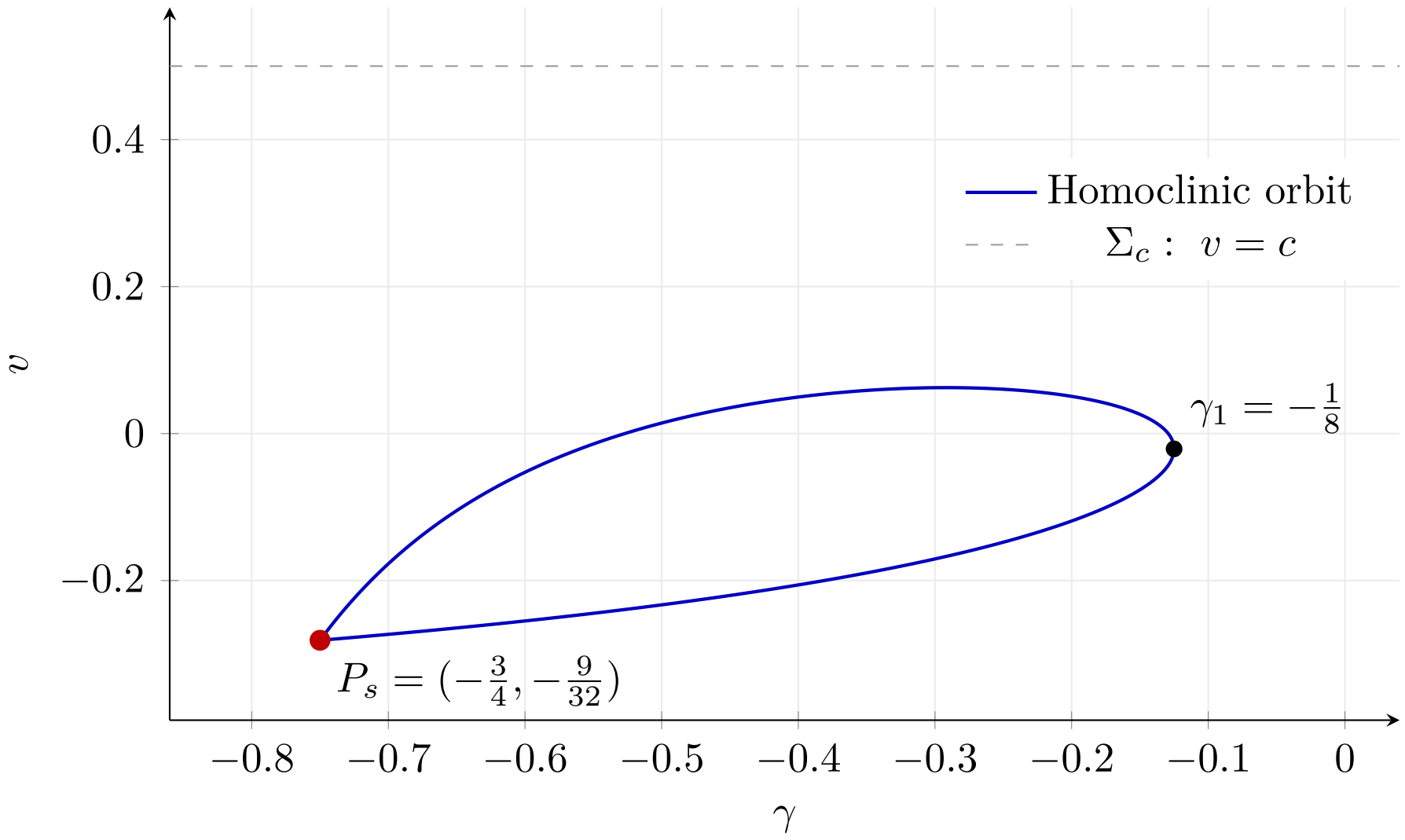
\begin{figure}[tbp]
\centering
\begin{tikzpicture}
\begin{axis}[
 width=0.765\linewidth,height=0.486\linewidth,
 xmin=-0.86,xmax=0.04,ymin=-0.39,ymax=0.58,
 xlabel={$\gamma$},ylabel={$v$},
 axis lines=left,grid=major,grid style={gray!15},
 tick label style={font=\small},label style={font=\small},
 legend style={font=\small,at={(0.98,0.79)},anchor=north east,
               draw=none,fill=white},
 clip=false]
 \addplot[blue!75!black,thick]
   table[x=gamma,y=v]{figures/tw_homoclinic_plus.dat};
 \addlegendentry{Homoclinic orbit}
 \addplot[blue!75!black,thick,forget plot]
   table[x=gamma,y=v]{figures/tw_homoclinic_minus.dat};
 \addplot[gray!75,dashed,domain=-0.86:0.04,samples=2]{0.5};
 \addlegendentry{$\Sigma_c:\ v=c$}
 \addplot[red!75!black,only marks,mark=*,mark size=2.3pt]
   coordinates {(-0.75,-0.28125)};
 \addplot[black,only marks,mark=*,mark size=1.8pt,forget plot]
   coordinates {(-0.125,-0.0208333333333333)};
 \node[anchor=north west,font=\small]
   at (axis cs:-0.75,-0.28125) {$P_s=(-\tfrac34,-\tfrac9{32})$};
 \node[anchor=south west,font=\small]
   at (axis cs:-0.125,-0.0208333333333333) {$\gamma_1=-\tfrac18$};
\end{axis}
\end{tikzpicture}
\caption{The two branches of the exact critical energy level in the
MoCH example $(\lambda,c,g)=(1,1/2,21/128)$, with
$h_s=-279/32768$. Together, they form the regular homoclinic orbit described in
Theorem~\ref{tw:solitary}. The projected turning point is
$\gamma_1=-1/8$, with $v=-1/48$, and both branches remain below the
singular line $v=c$.}
\label{fig:tw:homoclinic}
\end{figure}

\begin{figure}[htbp]
    \centering
    \includegraphics[width=0.85\textwidth]{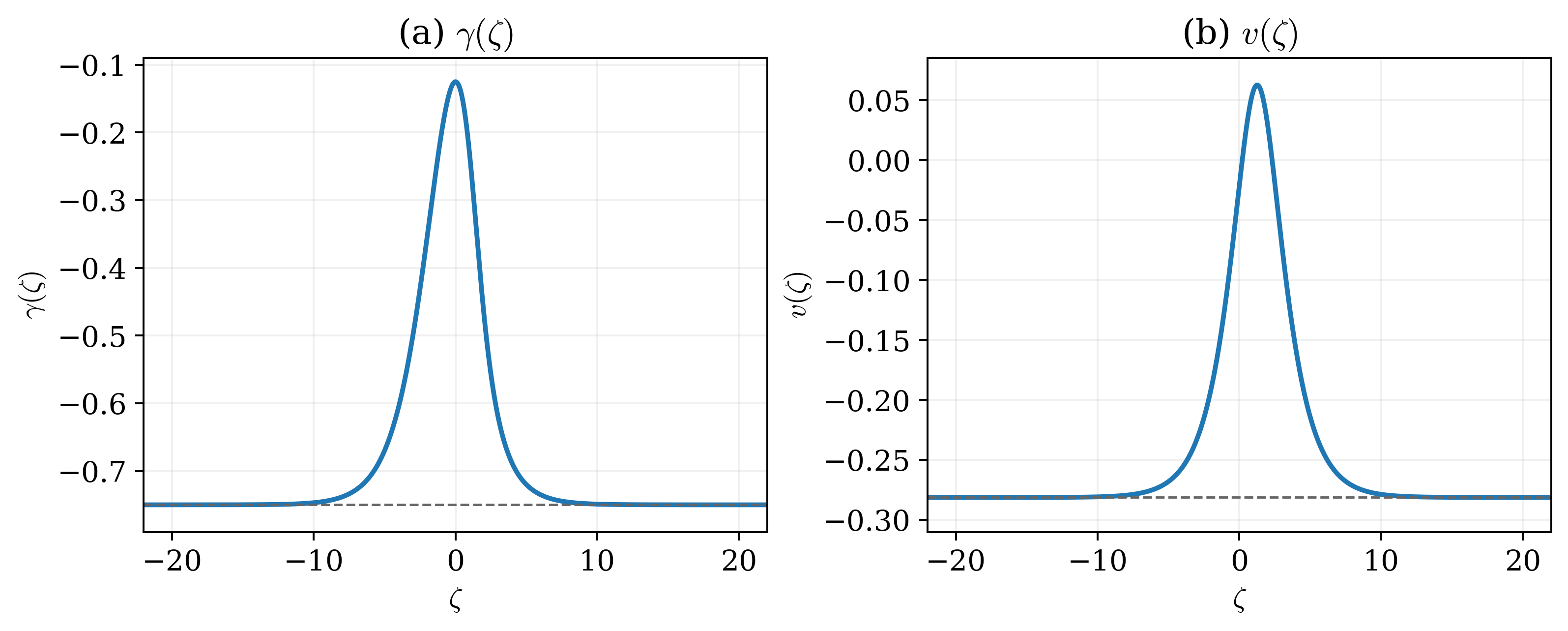}
    \caption{Smooth coupled MoCH solitary-wave profiles corresponding
    to the homoclinic orbit shown in Figure~\ref{fig:tw:homoclinic}. 
    The profiles are reconstructed from \eqref{tw:example-profile} using \eqref{tw:solitary-v}.
    The horizontal dashed lines indicate the respective asymptotic
    background states $\gamma_s=-3/4$ and $v_s=-9/32$.
    The two components attain their maxima at different
    spatial locations, $v$ is symmetric about its maximum and $\gamma$ is asymmetric.}
    \label{fig:moch-homoclinic-profiles}
\end{figure}

The reconstructed solitary-wave profiles $\gamma(\zeta)$ and $v(\zeta)$ are shown in
Figure~\ref{fig:moch-homoclinic-profiles}.

\FloatBarrier

\subsection{The global coupled MoCH shock--peakon} \label{tw:shock-section}

The next theorem presents a global distributional MoCH traveling-wave profile $(\gamma , v)$ with a jump in $\gamma$ and a single corner
in $v$ at the singular line $v=c$.

%
%

For $\lambda=2c>0$, the exponential profile $v$ in
Theorem~\ref{tw:shock} appears in Zhou, Chen and Li
\cite[Eq.~(22), p.~2250076-8]{ZhouChenLi2022}. Their equation~(3)
recovers the same $\gamma$ away from the crest. We verify both weak
identities across the interface for either sign of $\lambda$.


\begin{theorem}
\label{tw:shock}
Let $\lambda\ne0$, set $\varepsilon=1$ and $c=\lambda/2$, and 
define
\begin{equation}\label{tw:shock-profile}
 \gamma(\zeta)=-\lambda\operatorname{sgn}(\zeta),
 \qquad v(\zeta)=\lambda e^{-|\zeta|}-\frac{\lambda}{2}.
\end{equation}
Then $(\gamma,v)$ is a global distributional MoCH traveling-wave profile with integration constant $g=0$.
It connects the equilibria
\begin{equation}\label{tw:shock-endstates}
 P_+=\left(\lambda,-\frac\lambda2\right),\qquad
 P_-=\left(-\lambda,-\frac\lambda2\right),
\end{equation}
with $\lim_{\zeta\to-\infty}(\gamma,v)=P_+$ and $\lim_{\zeta\to+\infty}(\gamma,v)=P_-$. These two points are regular hyperbolic saddles.
Moreover, the interface value $\zeta_0=0$ satisfies $v(0)=c$; in particular, $\zeta=0$ is a maximum of $v$ when $\lambda>0$ and a minimum when 
$\lambda<0$.
\end{theorem}

\begin{proof}
The integrability conditions in Definition~\ref{tw:weak-definition} are clearly satisfied by the functions in \eqref{tw:shock-profile}. 
It is also immediate that the jumps at the interface are $[\gamma]_0=-2\lambda$ and $[v]_0=0$. On the other hand, for $\zeta\neq0$,
\[
v'(\zeta)=-\lambda\,\operatorname{sgn}(\zeta)e^{-|\zeta|},
\qquad
v''(\zeta)=\lambda e^{-|\zeta|},
\]
so $[v']_0=v'(0+)-v'(0-)=-2\lambda$. Using the interface calculus in Remark~\ref{tw:interface-calculus}, we obtain the distributional derivatives
\[
D\gamma=-2\lambda\delta_0,
\qquad
D^2v=\lambda e^{-|\zeta|}-2\lambda\delta_0.
\]
Since $\gamma^2/(2\lambda)=\lambda/2$ almost everywhere, it follows that
\begin{equation}\label{tw:shock-Miura}
D^2v-v=\frac\lambda2-2\lambda\delta_0
      =D\gamma+\frac{\gamma^2}{2\lambda},
\end{equation}
which is the second identity in \eqref{tw:weak-profiles}.

For the first identity, we observe that
\[
\gamma(v-c)=-\lambda^2\operatorname{sgn}(\zeta)\bigl(e^{-|\zeta|}-1\bigr)
\]
is continuous at $\zeta=0$ and locally absolutely continuous on $\mathbb{R}$. By Remark~\ref{tw:interface-calculus} we get
$D[\gamma(v-c)]=\lambda^2 e^{-|\zeta|}$. Therefore,
\[
D[\gamma(v-c)]=\lambda^2e^{-|\zeta|}
=\frac{\lambda^2}{2}+\lambda\left(\lambda e^{-|\zeta|}-\frac\lambda2\right)
=\frac{\gamma^2}{2}+\lambda v,
\]
which is the first identity in \eqref{tw:weak-profiles}. 
Lemma~\ref{tw:weak-lift} then assures us that we have a global weak solution of the PDE.

We also note that a direct computation using \eqref{tw:shock-profile} gives
\[
\lambda v'=\left(v+\frac{\lambda}{2}\right)\gamma
\quad\text{a.e. on }\mathbb R.
\]
Since $c=\lambda/2$, Lemma~\ref{tw:weak-constant} implies that the integration constant is $g=0$.

Finally, for $c=\lambda/2$ and $g=0$ the cubic is $f(s)=s(s-\lambda)(s+\lambda)$. At $s=\pm\lambda$ we have $\rho(s)=2\lambda^2$ and 
$f'(s)=2\lambda^2$, so Theorem~\ref{tw:CH-classification} implies that $P_\pm$ are regular hyperbolic saddles. The limits and the interface value 
$v(0)=c$ follow directly from \eqref{tw:shock-profile}.
\end{proof}

\begin{remark}
We mentioned in Section~\ref{sec:introduction} that our shock--peakons should not be confused with Lundmark's scalar Degasperis--Procesi ``shockpeakons'', see 
\cite{Lundmark2007}. 
Now we can make a precise comparison. For the present coupled profile 
$(\gamma , v)$ we have $[v]=0$ and $[\gamma]=[v']=-2\lambda$, and the scalar momentum reads
\[
 v- D^2 v = - \lambda/2 + 2\lambda \delta_0 .
\]
Thus, unlike the momentum of a Degasperis--Procesi shockpeakon, it contains no $\delta'$ term.
\end{remark}

\begin{remark}
In the desingularized Hamiltonian system \eqref{tw:ham-ode}, the two
smooth branches of the shock--peakon are heteroclinic orbits. As the
physical coordinate approaches the interface, the branches approach
distinct equilibria $(\lambda,c)$ and $(-\lambda,c)$ on $\Sigma_c$
at infinite desingularized time. The Hamiltonian flow therefore cannot
join them. The distributional identities of
Section~\ref{tw:weak-framework} justify joining the two branches at
$\zeta=0$ to obtain a global traveling wave.
\end{remark}

For $\lambda>0$, the same shock--peakon will arise in Section~\ref{br:sec}
as the unique global pole-free, time-compatible lift of a single positive
CH peakon at the threshold $p=\lambda$.


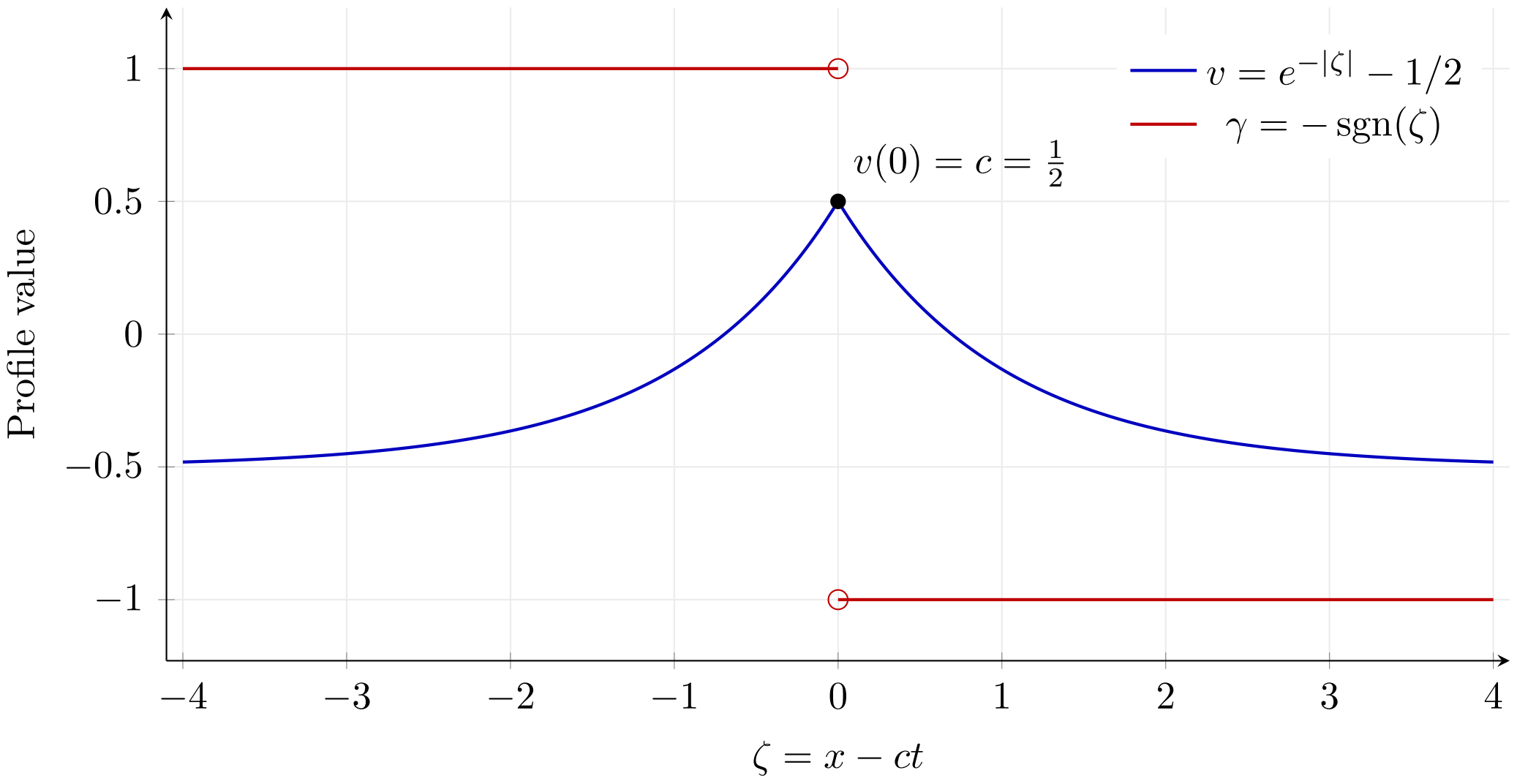
\begin{figure}[tbp]
\centering
\begin{tikzpicture}
\begin{axis}[
 width=0.88\linewidth,height=0.48\linewidth,
 xmin=-4.1,xmax=4.1,ymin=-1.23,ymax=1.23,
 xlabel={$\zeta=x-ct$},ylabel={Profile value},
 axis lines=left,grid=major,grid style={gray!15},
 tick label style={font=\small},label style={font=\small},
 legend style={font=\small,at={(0.98,0.96)},anchor=north east,
               draw=none,fill=white},
 clip=false]
 \addplot[blue!75!black,thick]
   table[x=zeta,y=v]{figures/tw_shock_v.dat};
 \addlegendentry{$v=e^{-|\zeta|}-1/2$}
 \addplot[red!75!black,thick]
   table[x=zeta,y=gamma]{figures/tw_shock_gamma_left.dat};
 \addlegendentry{$\gamma=-\operatorname{sgn}(\zeta)$}
 \addplot[red!75!black,thick,forget plot]
   table[x=zeta,y=gamma]{figures/tw_shock_gamma_right.dat};
 \addplot[red!75!black,only marks,mark=o,mark size=2.5pt,
          mark options={fill=white},forget plot]
   coordinates {(0,1) (0,-1)};
 \addplot[black,only marks,mark=*,mark size=1.8pt,forget plot]
   coordinates {(0,0.5)};
 \node[anchor=south west,font=\small] at (axis cs:0,0.5)
   {$v(0)=c=\tfrac12$};
\end{axis}
\end{tikzpicture}
\caption{The global MoCH shock--peakon for $\lambda=1$ and $c=1/2$ of Theorem~\ref{tw:shock}.
The red segments represent the two branches of $\gamma$, with open circles indicating its
one-sided limits at $\zeta=0$. The continuous blue profile reaches $v=c$ at its peak. 
}
\label{fig:tw:shock}
\end{figure}


\subsection{Rigidity of global one-interface MoCH profiles}
\label{tw:shock-rigidity-section}

We now show that, under natural regularity and asymptotic assumptions, the shock--peakon of Theorem~\ref{tw:shock} 
is unique up to translation: there are no other global traveling-wave profiles with exactly one genuine interface connecting two distinct regular end states.

\begin{theorem}
\label{thm:shock-peakon-classification}
Let $\lambda\neq 0$ and $\varepsilon=1$. Let $(\gamma,v)$ be a global distributional traveling-wave profile with speed $c\in\mathbb R$ in the sense of 
Definition~$\ref{tw:weak-definition}$.
Assume that there exists an interface location $\zeta_0\in\mathbb R$ such that:
\begin{enumerate}
    \item
    $\displaystyle  \gamma\in C^1(\mathbb R\setminus\{\zeta_0\})$ and $v\in C^2(\mathbb R\setminus\{\zeta_0\})$;   
    \item $\gamma$ has finite one-sided traces at $\zeta_0$ and the interface is genuine, that is,  $[\gamma]_{\zeta_0} \neq 0$;
    \item there exist finite asymptotic states
    \[
    P_L=(a_L,b_L)=\lim_{\zeta\to-\infty}(\gamma(\zeta),v(\zeta)),\qquad
    P_R=(a_R,b_R)=\lim_{\zeta\to+\infty}(\gamma(\zeta),v(\zeta)) 
    \]
    that satisfy $b_L\neq c$, $b_R\neq c$, and $P_L\neq P_R$.
\end{enumerate}
Then, necessarily, $c=\lambda/2$ and $g=0$, where $g$ is the global integration constant in Lemma~$\ref{tw:weak-constant}$, and 
moreover, 
\begin{equation}
\gamma(\zeta)=-\lambda\,\operatorname{sgn}(\zeta-\zeta_0), \quad \zeta\neq\zeta_0;\qquad
v(\zeta)=\lambda e^{-|\zeta-\zeta_0|}-\frac{\lambda}{2}, \quad \zeta\in\mathbb R.
\label{eq:shock-peakon-classification}
\end{equation}
Thus, up to translation in $\zeta$, the profile coincides with the global shock--peakon of Theorem~$\ref{tw:shock}$.

Conversely, every translate of \eqref{eq:shock-peakon-classification} is a global distributional traveling-wave profile with speed $c=\lambda/2$.
\end{theorem}
\begin{proof}
Assumptions {\it 1} and {\it 2} imply that we can apply Lemma \ref{lemma 2.12}. Thus, 
\begin{equation} \label{tw:v-zeta-zero}
v(\zeta_0) = c , \qquad \mbox{ and } \qquad [v']_{\zeta_0}=[\gamma]_{\zeta_0} .
\end{equation}
Moreover, Lemma~\ref{tw:weak-constant} yields a single constant $g\in\mathbb R$ satisfying Equation \eqref{eq:global-traveling-first-integral}.

\smallskip
\noindent
\emph{Asymptotic states and the Hamiltonian level.} 
On each classical branch $(-\infty,\zeta_0)$ and $(\zeta_0,\infty)$ Equation \eqref{tw:integrated} holds pointwise, and 
so does the first traveling-wave equation in \eqref{tw:profiles}, which we write as 
\begin{equation}
(v-c)\gamma'+\gamma v'=\frac{\gamma^2}{2}+\lambda v .
\label{eq:shock-classification-regular-first}
\end{equation}
Thus, at points where $v\neq c$, the profile satisfies the regular system \eqref{tw:physical-ode}. In particular, 
since $b_L\neq c$ and $b_R\neq c$, the profile satisfies \eqref{tw:physical-ode} for sufficiently large $|\zeta|$.

Both limits $P_L$ and $P_R$ must be equilibria of the regular system \eqref{tw:physical-ode}. To see this, write $(\gamma',v')=F(\gamma,v)$ with $F=(F_1,F_2)$. If, say, $F_1(P_R)\neq0$, continuity of $F_1$ implies that $\gamma'$ has a fixed nonzero sign and is bounded away from zero for $\zeta$ large enough, which would force $\gamma(\zeta)$ to diverge as $\zeta\to+\infty$, a contradiction. The same argument applied
to $F_2$ and to the left asymptotic state yields $F(P_R)=F(P_L)=0$. Consequently, setting $v'=\gamma'=0$ in
\eqref{tw:physical-ode}, we obtain
\begin{equation}
Q(a_{L,R},b_{L,R})=0, \qquad b_{L,R}=-\frac{a_{L,R}^2}{2\lambda} .
\label{eq:shock-classification-asymptotic-b}
\end{equation}

For $\varepsilon=1$ the traveling-wave Hamiltonian is
\begin{equation}
\mathcal H(\gamma,v)=\frac{\lambda}{2}v^2 - \frac{v-c}{\lambda} \left( g\gamma+\frac{\lambda-c+v}{2}\gamma^2 \right).
\label{eq:shock-classification-H}
\end{equation}
Although $\mathcal H$ is conserved along Hamiltonian trajectories, a classical solution of \eqref{tw:profiles} may reach the line $v=c$, at which the 
Hamiltonian time reparametrization degenerates. We therefore show directly that $H$ is conserved along classical solutions of \eqref{tw:profiles}.
Using \eqref{tw:integrated} and \eqref{eq:shock-classification-regular-first}, we obtain
\[
\mathcal H_\gamma=-(v-c)v' ,
\qquad
\mathcal H_v=(v-c)\gamma' ,
\]
and hence
\[
\frac{d}{d\zeta}\mathcal H(\gamma(\zeta),v(\zeta))=0 .
\]
This computation does not divide by $v-c$, so it remains valid even at classical points where $v=c$.
By continuity of $v$, the finiteness of the one-sided traces of $\gamma$, and \eqref{tw:v-zeta-zero}, we have
\[
\lim_{\zeta\to\zeta_0^\pm}\mathcal H(\gamma(\zeta),v(\zeta))
=\mathcal H(\gamma(\zeta_0^\pm),c)=\frac{\lambda c^2}{2}.
\]
Since $\mathcal H$ is constant on each classical branch, we conclude that
\begin{equation}
\mathcal H(\gamma(\zeta),v(\zeta))=h_* = \frac{\lambda c^2}{2}
\qquad \zeta\in(-\infty,\zeta_0)\cup(\zeta_0,\infty).
\label{eq:shock-classification-critical-level}
\end{equation}

\smallskip
\noindent
\emph{Determination of $c$ and $g$.}
Let $P=(a,b)$ denote either one of the asymptotic states. Equation \eqref{eq:shock-classification-critical-level} implies that 
$\mathcal H(a,b)=h_*= \lambda c^2/2$. Moreover, by \eqref{tw:equilibrium-conditions},
\[
b=-\frac{a^2}{2\lambda}, \qquad 
g=-(\lambda-c+b)a , 
\]
so that \eqref{eq:shock-classification-H} gives
\begin{equation}
\mathcal H(a,b)-\frac{\lambda c^2}{2} = \frac{(a^2-\lambda^2)(a^2+2\lambda c)^2}{8\lambda^3}.
\label{eq:shock-classification-energy-identity}
\end{equation}
Since $b\neq c$, we have $a^2+2\lambda c\neq0$. Thus, replacing the value of $\mathcal H(a,b)$ we obtain 
\begin{equation}
a^2=\lambda^2,
\qquad
b= -\frac{\lambda}{2} .
\label{eq:shock-classification-forced-states}
\end{equation}

Hence there exist $\sigma_-,\sigma_+\in\{-1,1\}$ such that $a_L=\sigma_-\lambda$ and $a_R=\sigma_+\lambda$. 
Since $P_L\neq P_R$, Equation \eqref{eq:shock-classification-forced-states} implies $\sigma_+=-\sigma_-$. 
Evaluating the equation $Q=0$ at $(\sigma_\pm \lambda,-\lambda/2)$ gives
\begin{equation}
g
=
\sigma_\pm \lambda
\left(
c-\frac{\lambda}{2}
\right) .
\label{eq:shock-classification-g-sign}
\end{equation}
Because the same global constant $g$ must satisfy \eqref{eq:shock-classification-g-sign} for both choices of sign $\sigma_-$ and $\sigma_+$, and since 
$\lambda\neq0$, we conclude that
\begin{equation}
c=\frac{\lambda}{2}, \qquad g=0.
\label{eq:shock-classification-cg}
\end{equation}

\medskip
\noindent
\textit{Local determination and global continuation of the profile.}
Combining \eqref{eq:shock-classification-critical-level} with \eqref{eq:shock-classification-cg} gives
$h_*=\lambda c^2/2=\lambda^3/8$. Thus, we can write the Hamiltonian \eqref{eq:shock-classification-H} as 
\begin{equation}
\mathcal H(\gamma,v)-\frac{\lambda^3}{8}
=\frac{(\lambda^2-\gamma^2)(4v^2-\lambda^2)}{8\lambda} ,
\label{eq:shock-classification-factorization}
\end{equation}
and \eqref{eq:shock-classification-critical-level} implies that 
\begin{equation} \label{3.29}
(\lambda^2-\gamma(\zeta)^2)
(4v(\zeta)^2-\lambda^2)=0,
\qquad \zeta\in\mathbb R\setminus\{\zeta_0\}.
\end{equation}

Now we use that $v(\zeta_0)=\lambda/2$. Since $v$ is continuous and $\lambda\neq0$, we may choose $\delta>0$ such that
\[
v(\zeta)\neq-\frac{\lambda}{2} \qquad\text{ for }|\zeta-\zeta_0|<\delta .
\]
Fix $\zeta$ with $0<|\zeta-\zeta_0|<\delta$. If $v(\zeta)\neq\lambda/2$, then
$4v(\zeta)^2-\lambda^2\neq0$, and \eqref{3.29} forces $\gamma(\zeta)^2=\lambda^2$.
If instead $v(\zeta)=\lambda/2$, we use \eqref{tw:integrated} with $c=\lambda/2$ and $g=0$ and find
\begin{equation} \label{3.30}
\gamma\left(v+\frac{\lambda}{2}\right) =\lambda v'.
\end{equation}
Thus, at such a point $v'(\zeta)=\gamma(\zeta)$, and substituting into \eqref{eq:shock-classification-regular-first} yields
\[
\gamma(\zeta)^2 =\frac{\gamma(\zeta)^2}{2} +\frac{\lambda^2}{2} ,
\]
which again implies $\gamma(\zeta)^2=\lambda^2$. We have therefore shown that
\begin{equation} \label{eq:shock-classification-local-square}
\gamma(\zeta)^2=\lambda^2 \qquad\text{ for } \qquad 0<|\zeta-\zeta_0|<\delta .
\end{equation}

On each side of the interface, $\gamma$ is continuous and takes values only in the two-point set $\{-\lambda,\lambda\}$ by 
\eqref{eq:shock-classification-local-square}. Hence, there exist $\tau_-,\tau_+\in\{-1,1\}$ such that
\begin{equation} \label{eq:shock-classification-local-signs}
\gamma(\zeta)=
\begin{cases}
\tau_-\lambda,
& \zeta_0-\delta<\zeta<\zeta_0,\\
\tau_+\lambda,
& \zeta_0<\zeta<\zeta_0+\delta.
\end{cases}
\end{equation}

Substituting \eqref{eq:shock-classification-local-signs} into \eqref{3.30}, we find that
\[
v'=\tau_\pm\left(v+\frac{\lambda}{2}\right)
\]
on the corresponding sides of the interface. Integrating and using continuity of $v$ and $v(\zeta_0)=\lambda/2$, we obtain
\begin{equation} \label{eq:shock-classification-local-exponentials}
v(\zeta)=
\begin{cases}
\lambda e^{\tau_-(\zeta-\zeta_0)}
-\dfrac{\lambda}{2},
& \zeta_0-\delta<\zeta<\zeta_0,\\[2mm]
\lambda e^{\tau_+(\zeta-\zeta_0)}
-\dfrac{\lambda}{2},
& \zeta_0<\zeta<\zeta_0+\delta.
\end{cases}
\end{equation}

Next, we need to check that these local formulas for $\gamma$ and $v$ extend to the whole corresponding half-lines. A direct computation shows that
the explicit profiles \eqref{eq:shock-classification-local-signs} and \eqref{eq:shock-classification-local-exponentials} solve the regular system 
\eqref{tw:physical-ode} on their respective half-lines. Moreover, they satisfy $v(\zeta)\neq c$
at every finite point other than $\zeta_0$. Hence, by uniqueness for \eqref{tw:physical-ode} and continuity of the original profile, the local identities extend 
to the entire half-lines.

Finally, \eqref{eq:shock-classification-forced-states} implies that $v(\zeta)\to-\lambda/2$ as $\zeta\to\pm\infty$. 
This forces $\tau_-=1$ and $\tau_+=-1$, and hence
\[
\gamma(\zeta)=\lambda,\qquad
v(\zeta)=\lambda e^{\zeta-\zeta_0}
-\frac{\lambda}{2},\qquad \zeta<\zeta_0,
\]
while
\[
\gamma(\zeta)=-\lambda,\qquad
v(\zeta)=\lambda e^{-(\zeta-\zeta_0)}
-\frac{\lambda}{2},\qquad \zeta>\zeta_0.
\]
This is exactly \eqref{eq:shock-peakon-classification}. 

The converse follows from Theorem~\ref{tw:shock} after translating the traveling coordinate by $\zeta_0$.
\end{proof}

\begin{remark}
\label{rem:kink-shock-comparison}
The rigidity statement above concerns global profiles with a \emph{genuine interface}, i.e., with a nonzero jump in $\gamma$. It does not preclude the 
existence of \emph{smooth} heteroclinic connections between the same regular equilibria.

For example, when $c=\lambda/2$ and $g=0$, the MoCH traveling-wave equations admit the global classical solution
\[
\gamma(\zeta)=\lambda\tanh\left(\frac{\zeta-\zeta_0}{2}\right),
\qquad
v(\zeta)=-\frac{\lambda}{2}.
\]
This smooth kink satisfies the scalar ODE
\[
\gamma'=\frac{\lambda^2-\gamma^2}{2\lambda}
\]
and connects the distinct equilibria
\[
P_- =\left(-\lambda,-\frac{\lambda}{2}\right), \qquad P_+ =\left(\lambda,-\frac{\lambda}{2}\right)
\]
as $\zeta$ increases from $-\infty$ to $+\infty$.
Both equilibria are regular hyperbolic saddles by Theorem~\ref{tw:CH-classification}, since
\[
\rho(\pm\lambda)=2\lambda^2,\qquad
f'(\pm\lambda)=2\lambda^2,\qquad
\mu^2=\lambda^2>0.
\]
Since $v-c=-\lambda \neq 0$ along this solution, the smooth kink defines a heteroclinic orbit of the traveling-wave system \eqref{tw:physical-ode} connecting
$P_-$ and $P_+$.\end{remark}

\FloatBarrier

\section{Inverse Miura reconstruction for MoCH}
\label{sec:inverse-moch}

Theorem~\ref{thm:shock-peakon-classification} fixes the coupled traveling
profile under a one-interface hypothesis. We now prescribe only the scalar
component $v$ and ask which modified fields $\gamma$ can accompany it.
We allow the peaks to move with different velocities and impose both
equations of \eqref{eq:coupled-system} in the weak sense of
Section~\ref{sec:weak-notation}. Even when $v$ is a single traveling peak,
the corresponding $\gamma$ need not be a traveling wave.

\subsection{Scalar peakons and spectral preliminaries}
\label{pk:scalar}

We consider the system
\begin{equation}
\begin{aligned}
 \gamma_t&=\frac{\gamma^2}{2}+\lambda v-(\gamma v)_x\; ,\\
 v_{xx}- v&=\gamma_x+\frac{\gamma^2}{2\lambda}\; ,
\end{aligned}\label{eq:coupled-system1}
\end{equation}
with $\lambda\ne0$. For smooth solutions, the Miura relation in the
second equation of \eqref{eq:coupled-system1}, followed by a jet
prolongation, gives the scalar Camassa--Holm equation
\cite[Eqs.~(5.7), (5.11)--(5.12)]{GorkaReyes2011}
\[
 m_t+vm_x+2v_xm+\lambda v_x=0,
 \qquad m=v-v_{xx}.
\]

Let $J$ be an interval and assume $a,p_i,q_i\in C^1(J)$ for $i=1,\dots,N$.
For a nontrivial $N$-peakon ansatz with distinct ordered positions,
\begin{equation}
 v(x,t)=a(t)+\sum_{j=1}^N p_j(t)e^{-|x-q_j(t)|}
 \label{pk:ansatz-general}
\end{equation}
we have $m=a(t)$ away from the peaks. There the scalar equation gives
$\dot a+(2a+\lambda)v_x=0$. Letting $x\to+\infty$ gives $\dot a=0$,
and a nonconstant profile then forces $a=-\lambda/2$.

In the coordinates $y=x+\lambda t/2$ and
$w(y,t)=v(y-\lambda t/2,t)+\lambda/2$, we use the classical nonlocal
weak formulation of CH \cite{BressanConstantin2007a,HoldenRaynaud2007},
\[
 w_t+\partial_y\!\left(\tfrac12 w^2+
 G*\bigl(w^2+\tfrac12 w_y^2\bigr)\right)=0,
 \qquad G(y)=\tfrac12 e^{-|y|}.
\]
The identity holds in distributions, with convolution in $y$.
Returning from the peak positions $Q_i=q_i+\lambda t/2$ to $q_i$
adds a common drift to the classical peakon equations
\cite{CamassaHolm1993,BealsSattingerSzmigielski2000},
\begin{align}
 \dot q_i
 &=-\frac{\lambda}{2}
   +\sum_{j=1}^N p_j e^{-|q_i-q_j|}, 
 \label{pk:ode-q}\\
 \dot p_i
 &=p_i\sum_{j=1}^N p_j\operatorname{sgn}(q_i-q_j)
   e^{-|q_i-q_j|},
 \qquad \operatorname{sgn}(0)=0.
 \label{pk:ode-p}
\end{align}
For positive amplitudes, we use the symmetric form of the
classical Camassa--Holm peakon spectral matrix
\cite{CamassaHolm1993},
\begin{equation}
 L_{ij}=\sqrt{p_i p_j}\,e^{-|q_i-q_j|/2}.
 \label{pk:Lax}
\end{equation}
Since $Q_i-Q_j=q_i-q_j$, the matrix $L$ is the same in both coordinate systems.
Thus the classical isospectrality result for positive CH multipeakons
\cite{CamassaHolm1993,RagniscoBruschi1996} applies to
\eqref{pk:ode-q}--\eqref{pk:ode-p}. For positive initial amplitudes and
distinct ordered positions, the flow is global and collision-free
\cite{BealsSattingerSzmigielski2000}. In particular, the largest
eigenvalue $\kappa=\lambda_{\max}(L)$ is constant in time.
Theorem~\ref{pk:threshold} shows that $\kappa$ determines both existence
and uniqueness of the lift.

\subsection{Spectral characterization and temporal evolution of Miura fibers}
\label{pk:reconstruction}

We derive the linear system for the inverse Miura map from the coupled
equations. Let $v$ be a real CH multipeakon of the form
\eqref{pk:ansatz-general} with $a=-\lambda/2$ and $\lambda\ne0$.
Suppose first that $v$ admits a locally bounded weak lift $\gamma$.
The conservation law \eqref{eq:coupled-flux} gives the compatibility
condition for a potential $F$ with
\[
 F_x=\frac{\gamma}{2\lambda},\qquad
 F_t=\frac12 v_x-(\lambda+v)\frac{\gamma}{2\lambda}.
\]
Indeed, the right-hand sides are locally bounded and their cross
derivatives agree in distributions, so $F$ exists locally and is
locally Lipschitz. With $\psi=e^F$ we recover the substitution
$\gamma=2\lambda\psi_x/\psi$ used by G\'orka and Reyes
\cite[Eqs.~(4.5), (5.13)]{GorkaReyes2011}.

By the Miura relation in \eqref{eq:coupled-system1}, $\gamma_x$ is a
locally finite measure. The product rule applied to
$2\lambda\psi_x=\gamma\psi$ therefore gives
\[
 2\lambda\psi_{xx}
 =\psi\left(\gamma_x+\frac{\gamma^2}{2\lambda}\right)
 =\psi(v_{xx}-v).
\]
Since $v_{xx}-v=\lambda/2-2\sum_i p_i\delta_{q_i}$, this identity
and $\psi_t=F_t\psi$ yield the reconstruction equations
\begin{align}
 \psi_{xx}
 &=\frac14\psi-\frac1\lambda
   \sum_i p_i\psi(q_i,t)\delta_{q_i},
 \label{pk:spatial-psi}\\
 \psi_t
 &=-(\lambda+v)\psi_x+\frac12v_x\psi.
 \label{pk:time-psi}
\end{align}
In the coordinates of Section~\ref{pk:scalar}, put
$\phi(y,t)=\psi(y-\lambda t/2,t)$. Then
$w-w_{yy}=2\sum_i p_i\delta_{Q_i}$ and
$\phi_t=\psi_t-(\lambda/2)\psi_x$ at $x=y-\lambda t/2$.
Thus \eqref{pk:spatial-psi}--\eqref{pk:time-psi} give the classical
CH Lax pair for $w$ with the spectral parameter fixed at $\lambda$
\cite{CamassaHolm1993,BealsSattingerSzmigielski2000}.
The converse requires checking the jump conditions at the moving peaks.

\begin{proposition}[Linear reconstruction]\label{pk:local-lift}
Let $\lambda\ne0$ and let $v$ be a real CH multipeakon
\eqref{pk:ansatz-general} with $a=-\lambda/2$ and
$q_1(t)<\cdots<q_N(t)$ on a time interval $J$.
Suppose that a real, continuous, piecewise smooth function $\psi$
is nonzero on an open region $\Omega\subset\mathbb R\times J$
and satisfies \eqref{pk:spatial-psi}--\eqref{pk:time-psi} in the
sense of distributions on $\Omega$. Then $\gamma=2\lambda\psi_x/\psi$
is locally bounded and piecewise smooth on $\Omega$, and $(v,\gamma)$
satisfies the coupled MoCH system
\[
 \begin{cases}
 \gamma_t+(\gamma v)_x=\dfrac{\gamma^2}{2}+\lambda v,\\[4pt]
 v_{xx}-v=\gamma_x+\dfrac{\gamma^2}{2\lambda},
 \end{cases}
\]
in the sense of distributions on $\Omega$. At each peak in $\Omega$,
$[\gamma]_i=-2p_i$.
\end{proposition}
\begin{proof}
Since $\psi$ is continuous, the Dirac coefficient in the spatial
equation gives a jump $-p_i\psi(q_i,t)/\lambda$ in $\psi_x$,
and hence a jump $-2p_i$ in $\gamma$. Moreover,
\[
 \gamma_x+\frac{\gamma^2}{2\lambda}
 =2\lambda\frac{\psi_{xx}}{\psi}
 =\frac{\lambda}{2}-2\sum_i p_i\delta_{q_i}
 =v_{xx}-v.
\]
On each smooth subregion, the time equation gives
\[
 \gamma_t=2\lambda\partial_x(\psi_t/\psi)
 =\partial_x\bigl[\lambda v_x-(\lambda+v)\gamma\bigr].
\]
At the peaks, the singular term on the left is
$-\dot q_i[\gamma]_i\delta_{q_i}=2p_i\dot q_i\delta_{q_i}$,
while the flux on the right has jump
$-2\lambda p_i+2p_i(\lambda+v(q_i,t))=2p_i v(q_i,t)$.
Since the peakon velocity is $\dot q_i=v(q_i,t)$, the singular
parts agree. Thus the conservative evolution equation holds
distributionally. Using the spatial identity, it becomes
\[
 \gamma_t+(\gamma v)_x
 =\lambda(v_{xx}-\gamma_x)
 =\frac{\gamma^2}{2}+\lambda v.
\]
\end{proof}

At a fixed time we call the set of real, locally bounded solutions of
the spatial Miura equation on $\mathbb R$ the \emph{Miura fiber} of $v$.
We identify functions that agree almost everywhere. The general
point-or-interval description of a nonempty fiber follows from the
theory of positive Schr\"odinger solutions
\cite[Section~5]{KappelerPerryShubinTopalov2005}.
In their work on inverse scattering for Miura potentials, Frayer
et al.~\cite{FrayerHrynivMykytyukPerry2009} consider a unique Riccati
representative in $L^1(\mathbb R)\cap L^2(\mathbb R)$. Hryniv, Mykytyuk
and Perry~\cite{HrynivMykytyukPerry2011} also allow distinct left and
right Riccati representatives. Here the potential in
\eqref{pk:spatial-psi} has a constant background of $1/4$. For positive
peaks, the matrix $L$ distinguishes the two cases and gives an explicit
parametrization.

\begin{theorem}[Spatial Miura fibers]\label{pk:threshold}
Fix $q_1<\cdots<q_N$, $p_i>0$ and $\lambda>0$. Let $v$ be given by
\eqref{pk:ansatz-general} with $a=-\lambda/2$, and let
$\kappa=\lambda_{\max}(L)$ for the matrix in \eqref{pk:Lax}.
A real, pole-free spatial lift exists if and only if
\begin{equation}
 \lambda\geq\kappa.
 \label{pk:spectral-threshold}
\end{equation}
At equality the lift is unique. For $\lambda>\kappa$ the lifts are in
one-to-one correspondence with a closed interval. Every lift satisfies
$|\gamma|\leq\lambda$ almost everywhere and $[\gamma]_i=-2p_i$.
\end{theorem}

\begin{proof}
Integrating $\gamma/(2\lambda)$ and exponentiating gives a positive
solution of \eqref{pk:spatial-psi}. Conversely, each positive solution
gives $\gamma=2\lambda\psi_x/\psi$, and two solutions give the same
lift exactly when they differ by a positive constant factor.
Since $K(x,q)=e^{-|x-q|/2}$ satisfies
$(-\partial_x^2+1/4)K(\cdot,q)=\delta_q$, every such solution has the form
\begin{equation}
 \psi(x)=\alpha e^{x/2}+\beta e^{-x/2}
    +\frac{1}{\lambda}\sum_{j=1}^N p_j\psi(q_j)K(x,q_j).
 \label{pk:green-representation}
\end{equation}
Indeed, subtracting the sum leaves a solution of the homogeneous
constant-coefficient equation on the whole line. Positivity at the
two ends forces $\alpha,\beta\geq0$. Each term on the right has
absolute derivative equal to half its value away from the peaks.
Thus $2|\psi_x|\leq\psi$, and the jump formula follows from
$[\psi_x]_i=-p_i\psi(q_i)/\lambda$.

Set $u_i=\sqrt{p_i}\,\psi(q_i)$ and $b_i^\pm=\sqrt{p_i}\,e^{\pm q_i/2}$.
Evaluation of \eqref{pk:green-representation} at the peaks gives
\begin{equation}
 (\lambda I-L)u=\lambda(\alpha b^++\beta b^-).
 \label{pk:values}
\end{equation}
Conversely, given $u_i>0$ satisfying \eqref{pk:values}, the formula
\eqref{pk:green-representation} with $p_j\psi(q_j)=\sqrt{p_j}\,u_j$
produces a positive solution with the prescribed values.

Let $r$ be a positive Perron eigenvector of $L$. Taking the scalar
product with $r$ in \eqref{pk:values} yields
\[
 (\lambda-\kappa)r^Tu=\lambda(\alpha r^Tb^++\beta r^Tb^-)\geq0.
\]
Hence $\lambda\geq\kappa$. At equality $\alpha=\beta=0$, and simplicity
of the Perron eigenvalue forces $u$ to be a multiple of $r$. The solution
\begin{equation}
 \psi_\kappa(x)=\frac1\kappa\sum_{j=1}^N\sqrt{p_j}\,r_j K(x,q_j)
 \label{pk:threshold-psi}
\end{equation}
therefore gives the unique lift.

If $\lambda>\kappa$, the inverse
$(\lambda I-L)^{-1}=\lambda^{-1}\sum_{n\geq0}(L/\lambda)^n$
has strictly positive entries. Each nonzero pair
$(\alpha,\beta)\in[0,\infty)^2$ gives exactly one positive vector
$u$, and the zero pair gives none. Scaling $\psi$ scales both
coefficients by the same factor. Consequently
\begin{equation}
 \theta=\frac{\beta}{\alpha+\beta}\in[0,1]
 \label{pk:fiber-parameter}
\end{equation}
parametrizes the lifts without repetition.
\end{proof}

We now follow the fiber along the positive peakon flow. The two
exterior coefficients in \eqref{pk:green-representation} measure the growing
exponential at each end of the line. Their evolution determines the
lift even as the distances between peaks change.

\begin{proposition}[Temporal evolution of the Miura fiber]\label{pk:time-fiber}
Let the initial peak positions be distinct and ordered, with $p_i>0$
and $\lambda\geq\kappa$. Along the flow
\eqref{pk:ode-q}--\eqref{pk:ode-p}, each spatial lift prescribed at a
time $t_*$ extends uniquely to a locally bounded weak lift on
$\mathbb R\times\mathbb R$, continuous in time with values in $L^1_{\mathrm{loc}}(\mathbb R)$.
For $\lambda>\kappa$, the parameter in \eqref{pk:fiber-parameter} obeys
\begin{equation}
 \dot\theta=\frac{\lambda}{2}\theta(1-\theta),\qquad
 \theta(t)=\frac{\theta_* e^{\lambda(t-t_*)/2}}
 {1-\theta_*+\theta_* e^{\lambda(t-t_*)/2}},\qquad \theta_*=\theta(t_*).
 \label{pk:parameter-flow}
\end{equation}
At $\lambda=\kappa$ the unique lift is
$2\lambda\,\partial_x\log\psi_\kappa$ at each time.
\end{proposition}

\begin{proof}
The flow is global and $\kappa$ is constant by Section~\ref{pk:scalar}.
For $\lambda>\kappa$, choose initial coefficients representing the
prescribed lift and evolve them by
\begin{equation}
 \dot\alpha=-\frac{\lambda}{4}\alpha,\qquad
 \dot\beta=\frac{\lambda}{4}\beta.
 \label{pk:coefficient-flow}
\end{equation}
These equations preserve nonnegativity and give
\eqref{pk:parameter-flow}. Construct $\psi$ at each time from
\eqref{pk:values} and \eqref{pk:green-representation}.
At equality use \eqref{pk:threshold-psi} with the positive unit Perron
eigenvector, which varies smoothly because the eigenvalue is simple.
In both cases $\psi$ is positive, continuous and smooth up to either
side of each peak.

To check time compatibility in our coordinates, set
\[
 R=\psi_t+(\lambda+v)\psi_x-\tfrac12v_x\psi.
\]
We verify directly that $R$ satisfies the same spatial equation as
$\psi$ (cf.~\cite[Section~2]{BealsSattingerSzmigielski2000}). Between
peaks, $\psi_{xx}=\psi/4$ and $v_{xxx}=v_x$, so
$R_{xx}-R/4=2v_x\psi_{xx}-v_{xxx}\psi/2=0$.
At $q_i$ write $\psi_i=\psi(q_i(t),t)$ and let $\langle f\rangle_i$
denote the mean of the two traces. The peak equations give
$\dot q_i=v(q_i,t)$ and $\dot p_i=-p_i\langle v_x\rangle_i$.
Differentiating continuity of $\psi$ along the peak gives
$[\psi_t]_i=-\dot q_i[\psi_x]_i$. Thus
\[
 [R]_i=\lambda[\psi_x]_i-\tfrac12[v_x]_i\psi_i=0,\qquad
 R_i:=R(q_i,t)=\dot\psi_i+\lambda\langle\psi_x\rangle_i
                    -\tfrac12\langle v_x\rangle_i\psi_i.
\]
The one-sided regular values of $\psi_{xx}$ and $v_{xx}=v+\lambda/2$
agree across the peak. Using $[v_x]_i=-2p_i$, we obtain
\begin{align*}
 [R_x]_i
 &=\frac{d}{dt}[\psi_x]_i+\tfrac12[v_x\psi_x]_i\\
 &=-\frac{\dot p_i\psi_i+p_i\dot\psi_i}{\lambda}
   -\frac{p_i}{2\lambda}\langle v_x\rangle_i\psi_i
   -p_i\langle\psi_x\rangle_i
 =-\frac{p_i}{\lambda}R_i.
\end{align*}
This proves \eqref{pk:spatial-psi} for $R$ in distributions.

At $+\infty$ and $-\infty$ the growing coefficients of $R$ are
$\dot\alpha+\lambda\alpha/4$ and $\dot\beta-\lambda\beta/4$,
respectively, since $v\to-\lambda/2$ and $v_x\to0$.
Both vanish by \eqref{pk:coefficient-flow} or, at equality, because
$\alpha=\beta=0$. Hence the vector $(\sqrt{p_i}R_i)_i$ lies in
$\ker(\lambda I-L)$ by the linear identities
\eqref{pk:green-representation}--\eqref{pk:values}.
These identities hold for signed solutions as well.
For $\lambda>\kappa$ this gives $R=0$. At equality the kernel is
one-dimensional, so $R=\rho(t)\psi$. Multiplication of $\psi$ by
$\exp(-\int_{t_*}^t \rho(s)\,ds)$ makes the residual zero and leaves
$\gamma$ unchanged. Proposition~\ref{pk:local-lift} now gives the weak
lift. Its continuity in $L^1_{\mathrm{loc}}$ follows from the moving
piecewise smooth profiles and the bound $|\gamma|\leq\lambda$.

Conversely, for any locally bounded weak lift the potential $F$ above
exists on the entire simply connected space--time plane. Thus
$\psi=e^F$ satisfies both reconstruction equations. The spatial
identity holds at every time by continuity after testing in $x$.
Locally in time, the two coefficients of $e^{x/2}$ and $e^{-x/2}$ on
each exterior interval are locally Lipschitz, as one sees by evaluating
$\psi$ at two fixed points in that interval. Comparing the growing
terms in \eqref{pk:time-psi} gives \eqref{pk:coefficient-flow} almost
everywhere. For $\lambda>\kappa$ this fixes $\theta$ from its initial
value. At equality uniqueness already holds on each time slice.
\end{proof}

On each exterior half-line $\psi$ is a sum of two exponentials, so
$\gamma$ tends to either $\lambda$ or $-\lambda$ at each end. Thus the
lifts lie outside $H^1(\mathbb R)$ and are understood in the local
weak sense of Section~\ref{sec:weak-notation}.

\subsection{Single-peak lifts and the shock--peakon}
\label{br:sec}

For one positive peak, $L=(p)$ and $\kappa=p$. The left trace of
$\gamma$ at the peak gives a convenient coordinate on the fiber.
In this coordinate we can distinguish the traveling lifts from those
whose shapes change in the moving frame.

\begin{corollary}[Single positive peak]\label{br:single-fibre}
Let $\lambda>0$, $p>0$ and
\begin{equation}
 v(x,t)=-\frac{\lambda}{2}+p e^{-|x-q(t)|},\qquad
 q(t)=q_0+ct,\qquad c=p-\frac{\lambda}{2}.
 \label{br:scalar-peak}
\end{equation}
A global real, pole-free lift exists exactly when $p\leq\lambda$.
At each time the left and right traces satisfy
\begin{equation}
 2p-\lambda\leq A:=\gamma(q(t)-,t)\leq\lambda,\qquad
 B:=\gamma(q(t)+,t)=A-2p.
 \label{br:trace-interval}
\end{equation}
Each admissible $A$ determines one spatial lift. With $z=x-q(t)$ it is
\begin{equation}
 \gamma(x,t)=\begin{cases}
  \mathcal R(z,A),&z<0,\\
  \mathcal R(z,B),&z>0,
 \end{cases}
 \qquad
 \mathcal R(z,r)=\lambda
 \frac{(\lambda+r)e^z-(\lambda-r)}{(\lambda+r)e^z+(\lambda-r)}.
 \label{br:profile}
\end{equation}
The compatible time evolution is determined by
\begin{equation}
 \dot A=\tfrac12(A-\lambda)(A-2p+\lambda).
 \label{br:trace-evolution}
\end{equation}
For $0<p<\lambda$ the two endpoints give the only traveling lifts.
Every interior trajectory has the form
\begin{equation}
 A(t)=p-(\lambda-p)\tanh\!\left(\frac{\lambda-p}{2}(t-t_0)\right),
 \qquad t_0\in\mathbb R.
 \label{br:time-heteroclinic}
\end{equation}
At $p=\lambda$ the unique lift gives the shock--peakon
\begin{equation}
 \gamma(x,t)=-\lambda\operatorname{sgn}(x-q(t)),\qquad
 v(x,t)=\lambda e^{-|x-q(t)|}-\frac{\lambda}{2},\qquad c=\frac{\lambda}{2}.
 \label{br:threshold-shock}
\end{equation}
\end{corollary}

\begin{proof}
Theorem~\ref{pk:threshold} gives the existence criterion and the jump
$B-A=-2p$. At equality \eqref{pk:threshold-psi} is proportional to
$e^{-|x-q|/2}$, which gives \eqref{br:threshold-shock} and $A=\lambda$.
For $p<\lambda$, evaluating \eqref{pk:green-representation} and its
left derivative at $q$ yields
\[
 (1-p/\lambda)\psi(q)=\alpha e^{q/2}+\beta e^{-q/2},\qquad
 A=\lambda-2(\lambda-p)s,\qquad
 s=\frac{\beta e^{-q/2}}{\alpha e^{q/2}+\beta e^{-q/2}}.
\]
At fixed $q$ the parameter $s$ increases bijectively from $0$ to $1$
as $\theta$ runs from $0$ to $1$. This proves \eqref{br:trace-interval}.
On each side of the peak, solving
$\gamma_x=(\lambda^2-\gamma^2)/(2\lambda)$ with the corresponding
trace gives \eqref{br:profile}.

By \eqref{pk:coefficient-flow} and $\dot q=p-\lambda/2$,
\[
 \dot s=(\lambda/2-\dot q)s(1-s)=(\lambda-p)s(1-s).
\]
The affine relation between $A$ and $s$ gives \eqref{br:trace-evolution}.
Conversely, uniqueness for this scalar equation and
Proposition~\ref{pk:time-fiber} give a compatible lift for every such
trajectory. Separation of variables gives \eqref{br:time-heteroclinic}
for $0<s<1$.

The nonzero jump travels at speed $c$, so a traveling lift must be
stationary in $z$. By \eqref{br:profile} this is equivalent to $A$
being constant. For $A=\lambda$ both far-field limits are $+\lambda$,
whereas for $A=2p-\lambda$ both are $-\lambda$. Evaluating
\eqref{tw:integrated} at infinity gives $g=-\lambda(\lambda-p)$ and
$g=\lambda(\lambda-p)$, respectively. Interior profiles tend to
$-\lambda$ on the left and $+\lambda$ on the right. In the moving frame
they converge locally to the two endpoint profiles as $t\to-\infty$
and $t\to+\infty$, respectively. The different far-field limits
preclude uniform convergence on the line.
\end{proof}

Theorem~\ref{thm:shock-peakon-classification} identifies the traveling
profile with one genuine jump and two distinct regular end states.
Corollary~\ref{br:single-fibre} fixes only the scalar peak. At
$p=\lambda$ it recovers the same shock--peakon without assuming that
$\gamma$ travels.

\FloatBarrier

\section{Cusped waves and global rigidity for MoHS}
\label{tw:HS-profiles-section}

We return to the traveling-wave equations \eqref{tw:profiles} and set $\varepsilon=0$.
For the modified Hunter--Saxton system \cite{GorkaReyes2012}, we study how a
profile can reach the singular line $v=c$ and continue through a cusp.
Cusped waves in integrable systems go back to the work of Wadati, Ichikawa
and Shimizu \cite{WadatiIchikawaShimizu1980}.
The local constructions in Sections~\ref{tw:HS-local-section}
and~\ref{tw:HS-explicit-cusp-section} lead to a global question.
Can a nonconstant weak traveling wave have finite limits at both spatial
infinities? Theorem~\ref{thm:mhs-no-global-jump} rules out this possibility.

\subsection{Scalar reduction and first integral}
\label{tw:HS-scalar-section}

\label{tw:cusp-section}

The MoHS traveling-wave equations are
\begin{equation}\label{tw:cusp-profiles}
 [\gamma(v-c)]'=\frac{\gamma^2}{2},
 \qquad v''=\gamma'+\frac{\gamma^2}{2\lambda},
 \qquad
 \gamma(v-c+\lambda)=\lambda v'-g.
\end{equation}
On any smooth interval where $v-c+\lambda\ne0$, the third identity (which is a consequence of the first two) allows us to express $\gamma$ in terms of $v$ 
as
\begin{equation}\label{tw:cusp-elimination}
 \gamma=\frac{\lambda v'-g}{v-c+\lambda}.
\end{equation}
Substituting \eqref{tw:cusp-elimination} into the second equation yields the scalar second-order equation
\begin{equation}\label{tw:cusp-scalar}
 2\lambda(v-c)(v-c+\lambda)v''+\lambda^2(v')^2-g^2=0.
\end{equation}
Conversely, on any interval where $v-c+\lambda\ne0$, a function $v$ solving \eqref{tw:cusp-scalar} together with $\gamma$ defined by \eqref{tw:cusp-elimination} satisfies the two smooth traveling-wave equations. We introduce the shifted variable $r=v-c$.

\begin{proposition}
\label{prop:mhs-scalar-first-integral}
Let $I\subset\mathbb R$ be an open interval. Assume that $\gamma\in C^1(I)$ and $v\in C^2(I)$ satisfy the MoHS traveling-wave equations pointwise on $I$,
 that $r(\zeta)\neq0$ and that $r(\zeta)+\lambda\neq0$ for all $\zeta\in I$. Then, there exists a constant $h\in\mathbb R$ such that
\begin{equation}
(r')^2
=
\frac{g^2-2\lambda h}{\lambda^2}-\frac{2h}{r}.
\label{eq:mhs-scalar-first-integral}
\end{equation}
The constant $h$ is precisely the value on $I$ of the Hamiltonian $\mathcal H_{0,\lambda,c,g}$ given by \eqref{tw:H} with $\varepsilon=0$.
\end{proposition}

\begin{proof}
Arguing as in the proof of Theorem~\ref{thm:shock-peakon-classification}, we conclude that $\mathcal H(\gamma(\zeta),v(\zeta))=h$ for some constant $h$ on $I$. 
Substituting \eqref{tw:cusp-elimination} into the MoHS Hamiltonian yields
\begin{equation}
h = \frac{r\bigl(g^2-\lambda^2(r')^2\bigr)}{2\lambda(r+\lambda)}.
\label{eq:mhs-hamiltonian-reduced}
\end{equation}
Since $r\neq0$ and $r+\lambda\neq0$ on $I$, we can solve \eqref{eq:mhs-hamiltonian-reduced} for $(r')^2$; we obtain
precisely \eqref{eq:mhs-scalar-first-integral}.
\end{proof}

We remark that \eqref{eq:mhs-scalar-first-integral} is not equivalent to \eqref{tw:cusp-scalar}: 
if the right-hand side of  \eqref{eq:mhs-scalar-first-integral} vanishes at $r=r_0$, then $r\equiv r_0$ is a solution
of \eqref{eq:mhs-scalar-first-integral}, but not necessarily of \eqref{tw:cusp-scalar}.

\subsection{Local classification at the singular line \texorpdfstring{$v=c$}{v = c}}
\label{tw:HS-local-section}

Unlike in the MoCH case, here we can give a local classification of classical MoHS traveling-wave solutions approaching the singular line $v=c$.

\begin{theorem}
\label{thm:mhs-local-classification}
Let $\delta>0$, $\zeta_0 \in \mathbb{R}$, and let $I=(\zeta_0-\delta,\zeta_0)$ or $I=(\zeta_0,\zeta_0+\delta)$.  Let $\gamma\in C^1(I)$ and $v\in C^2(I)$ satisfy the MoHS traveling-wave equations \eqref{tw:cusp-profiles} on $I$. Assume that
\[
r(\zeta)=v(\zeta)-c\longrightarrow0
\qquad
\text{as }\zeta\to\zeta_0,\quad \zeta\in I,
\]
and that $r(\zeta)\neq0$ for $\zeta\in I$.  After shrinking $\delta$ if necessary, we can also assume $r(\zeta)+\lambda\neq0$ on $I$.  
Let $h\in\mathbb R$ be the Hamiltonian level given by Proposition~$\ref{prop:mhs-scalar-first-integral}$.
\begin{enumerate}
\item
\textbf{Cusp regime ($h\neq0$).}
If $h\neq0$, then for $\zeta$ sufficiently close to $\zeta_0$ we necessarily have $h\,r(\zeta)<0$, and
\begin{equation}
 r(\zeta)
 =
 a_h|\zeta-\zeta_0|^{2/3}\bigl(1+o(1)\bigr),
 \qquad
 a_h^3=-\frac{9h}{2}.
\label{eq:mhs-universal-cusp}
\end{equation}
Thus, $r$ reaches $0$ with a \emph{universal $2/3$-power cusp}. The one-sided asymptotics are as follows.

If $I=(\zeta_0,\zeta_0+\delta)$, then
\begin{equation}
 r'(\zeta)
 =
 \frac{2a_h}{3}(\zeta-\zeta_0)^{-1/3}\bigl(1+o(1)\bigr),
 \qquad
 \gamma(\zeta)
 =
 \frac{2a_h}{3}(\zeta-\zeta_0)^{-1/3}\bigl(1+o(1)\bigr).
\label{eq:mhs-cusp-right-asymptotics}
\end{equation}
If $I=(\zeta_0-\delta,\zeta_0)$, then
\begin{equation}
 r'(\zeta)
 =
 -\frac{2a_h}{3}(\zeta_0-\zeta)^{-1/3}\bigl(1+o(1)\bigr),
 \qquad
 \gamma(\zeta)
 =
 -\frac{2a_h}{3}(\zeta_0-\zeta)^{-1/3}\bigl(1+o(1)\bigr).
\label{eq:mhs-cusp-left-asymptotics}
\end{equation}
In both cases,
\begin{equation}
 \gamma(\zeta)-r'(\zeta)
 \longrightarrow
 -\frac{g}{\lambda}
 \qquad
 \text{as }\zeta\to\zeta_0,\quad \zeta\in I.
\label{eq:mhs-cusp-cancellation}
\end{equation}
In particular, for every compact interval $J\subset I\cup\{\zeta_0\}$ we have $\gamma, r'\in L^p(J)$ for $1\le p<3$.

\item
\textbf{Finite-slope regime ($h=0$).}
If $h=0$, then
\begin{equation}
 (r')^2=\frac{g^2}{\lambda^2}.
\label{eq:mhs-zero-level}
\end{equation}
In this case we must have $g\neq0$, and exactly one of the following holds on $I$:
\begin{equation}
 r'=\frac{g}{\lambda},
 \qquad
 \gamma=0,
\label{eq:mhs-zero-branch}
\end{equation}
or
\begin{equation}
 r'=-\frac{g}{\lambda},
 \qquad
 \gamma=-\frac{2g}{\lambda+r}.
\label{eq:mhs-nonzero-branch}
\end{equation}
Thus, when $h=0$ the solution reaches $v=c$ with \emph{finite} slope (no cusp).
\end{enumerate}
\end{theorem}

\begin{proof}
Assume first that $h\neq0$. Proposition~\ref{prop:mhs-scalar-first-integral} yields the first integral \eqref{eq:mhs-scalar-first-integral}, and since 
$r(\zeta) \to 0$ as $\zeta \to \zeta_0$, the singular term $-2h/r$ of \eqref{eq:mhs-scalar-first-integral} dominates; therefore
\begin{equation}
 (r')^2 \sim -\frac{2h}{r} \qquad \text{as }\zeta\to\zeta_0.
\label{eq:mhs-cusp-leading-balance}
\end{equation}
Since $(r')^2\ge 0$, this balance forces $h\,r<0$ sufficiently close to $\zeta_0$.
Moreover, \eqref{eq:mhs-scalar-first-integral} implies $(r')^2\to +\infty$, so $r'$ does not vanish near $\zeta_0$. By continuity, $r'$ has a constant sign near
$\zeta_0$, hence $r$ is monotone.

To derive the cusp law, after shrinking $\delta$ if necessary, we assume first that $I=(\zeta_0,\zeta_0+\delta)$ with $r>0$. 
Since $r$ is monotone and tends to zero as $\zeta\downarrow\zeta_0$, we also have $r' > 0$. Because $h\,r<0$, we write $h=-\widetilde h$ with 
$\widetilde h>0$. Then \eqref{eq:mhs-scalar-first-integral} can be rewritten as
\[
 r(r')^2
 =
 2\widetilde h
 +
 \frac{g^2+2\lambda\widetilde h}{\lambda^2}\,r.
\]
Letting $\zeta\downarrow\zeta_0$ gives $\sqrt r\,r'\to \sqrt{2\widetilde h}$. Define $F(\zeta)=r(\zeta)^{3/2}$ and set $F(\zeta_0)=0$; then
\[
 F'(\zeta)=\frac32\sqrt{r(\zeta)}\,r'(\zeta)\longrightarrow \frac32\sqrt{2\widetilde h}.
\]
By the mean value theorem, for each $\zeta\in(\zeta_0,\zeta_0+\delta)$ there exists $\xi_\zeta\in(\zeta_0,\zeta)$ such that
\[
 \frac{r(\zeta)^{3/2}}{\zeta-\zeta_0}=F'(\xi_\zeta).
\]
Taking $\zeta\downarrow\zeta_0$ this equality yields
$\frac{r(\zeta)^{3/2}}{\zeta-\zeta_0}\to \frac32\sqrt{2\widetilde h}$, and hence
$r(\zeta)=a_h(\zeta-\zeta_0)^{2/3}(1+o(1))$ with $a_h^3=(9/2)\widetilde h=-9h/2$. This proves \eqref{eq:mhs-universal-cusp} for $I$ as above. 
The cases $r<0$ and/or $I=(\zeta_0-\delta,\zeta_0)$ are treated analogously, taking into account the constraint $h\,r<0$.

Next, combining \eqref{eq:mhs-universal-cusp}, \eqref{eq:mhs-cusp-leading-balance}, and the definition of $a_h$, we obtain 
\begin{equation}
 |r'(\zeta)|
 =
 \frac{2|a_h|}{3}|\zeta-\zeta_0|^{-1/3}\bigl(1+o(1)\bigr).
\label{eq:mhs-rprime-absolute-asymptotics}
\end{equation}
The sign of $r'$ on $I=(\zeta_0,\zeta_0+\delta)$ is determined by monotonicity: since $r(\zeta)\to0$ as $\zeta\downarrow\zeta_0$ and $r$ is monotone, 
$\operatorname{sgn}r'=\operatorname{sgn}r$. Using \eqref{eq:mhs-universal-cusp}, this gives $\operatorname{sgn}r'=\operatorname{sgn}a_h$, and we
arrive at the first identity in \eqref{eq:mhs-cusp-right-asymptotics}. The left-sided formula \eqref{eq:mhs-cusp-left-asymptotics} follows analogously.

For $\gamma$, the reconstruction formula \eqref{tw:cusp-elimination} gives
\[
\frac{\gamma}{r'}=\frac{\lambda-g/r'}{\lambda+r}.
\]
Since $|r'(\zeta)|\to\infty$ and $r(\zeta)\to0$ as $\zeta\to\zeta_0$, the right-hand side tends to $1$, so $\gamma(\zeta)\sim r'(\zeta)$. Combining with the asymptotics for $r'$ we obtain \eqref{eq:mhs-cusp-right-asymptotics} and \eqref{eq:mhs-cusp-left-asymptotics}.

Finally, the same reconstruction formula \eqref{tw:cusp-elimination} yields
\[
\gamma-r'=\frac{-g-r r'}{\lambda+r}.
\]
From $r(\zeta)=O(|\zeta-\zeta_0|^{2/3})$ and $r'(\zeta)=O(|\zeta-\zeta_0|^{-1/3})$ we obtain $r(\zeta)r'(\zeta)=O(|\zeta-\zeta_0|^{1/3})\to0$. Since also 
$r(\zeta)\to 0$ and $\lambda\neq0$, we conclude that \eqref{eq:mhs-cusp-cancellation} holds. The integrability statement $r',\gamma\in L^p(J)$ for 
$1\le p<3$ follows by integrating the bound $|\zeta-\zeta_0|^{-1/3}$.

Assume next that $h=0$. Then \eqref{eq:mhs-scalar-first-integral} reduces to \eqref{eq:mhs-zero-level}. If $g=0$, then $r$ is constant and, since
$r(\zeta) \to 0$ as $\zeta\to\zeta_0$, identically zero, a contradiction. Thus, $g\neq0$ and by continuity $r'$ is constant 
on $I$ with value $\pm g/\lambda$. Substituting into \eqref{tw:cusp-elimination} yields \eqref{eq:mhs-zero-branch} and 
\eqref{eq:mhs-nonzero-branch}.
\end{proof}

\begin{remark}
\label{rem:mhs-finite-corners}
Assume $g\neq 0$, and fix $\zeta_0\in\mathbb R$. We show that, in the finite-slope regime ($h=0$), we can glue together the two classical branches 
\eqref{eq:mhs-zero-branch}--\eqref{eq:mhs-nonzero-branch} across the point where $v=c$.
The resulting profile is \emph{not} classical at $\zeta_0$; it is a \emph{distributional} traveling-wave solution.

Define for $\zeta<\zeta_0$
\[
 r_-(\zeta)=\frac{g}{\lambda}(\zeta-\zeta_0),
 \qquad
 v_-(\zeta)=c+r_-(\zeta),
 \qquad
 \gamma_-(\zeta)=0,
\]
and for $\zeta>\zeta_0$
\[
 r_+(\zeta)=-\frac{g}{\lambda}(\zeta-\zeta_0),
 \qquad
 v_+(\zeta)=c+r_+(\zeta),
 \qquad
 \gamma_+(\zeta)=-\frac{2g}{\lambda+r_+(\zeta)}.
\]
Since $r_\pm(\zeta)\to0$ as $\zeta\to\zeta_0^\pm$ and $\lambda\neq0$, by restricting to a sufficiently small neighborhood of $\zeta_0$ we ensure 
$\lambda+r_+(\zeta)\neq0$, so $\gamma_+$ is well defined. A direct check shows that $(\gamma_-,v_-)$ and 
$(\gamma_+,v_+)$ solve the classical traveling-wave equations on their respective half-intervals.

We now glue the two pieces by setting
\[
 v(\zeta)=
 \begin{cases}
  v_-(\zeta),&\zeta<\zeta_0,\\
  c,&\zeta=\zeta_0,\\
  v_+(\zeta),&\zeta>\zeta_0,
 \end{cases}
 \qquad
 \gamma(\zeta)=
 \begin{cases}
  \gamma_-(\zeta),&\zeta<\zeta_0,\\
  \gamma_+(\zeta),&\zeta>\zeta_0.
 \end{cases}
\]
The value of $\gamma$ at $\zeta_0$ is irrelevant; because $v$ and $\gamma$ remain bounded near $\zeta_0$, we have
$\gamma,\ v,\ \gamma^2,\ \gamma(v-c)\in L^1_{\rm loc}$.
The traces satisfy $[v]_{\zeta_0}=0$ and
$[v']_{\zeta_0}=-\frac{2g}{\lambda}=[\gamma]_{\zeta_0}$.
Moreover, $\gamma(v-c)=\gamma r\to0$ as $\zeta\to\zeta_0^\pm$, so $[\gamma(v-c)]_{\zeta_0}=0$.

Using the interface calculus of Remark~\ref{tw:interface-calculus}, we obtain
\[
D[\gamma(v-c)]
=
\bigl(\gamma(v-c)\bigr)'_{\mathrm{cl}}+[\gamma(v-c)]_{\zeta_0}\delta_{\zeta_0}
=
\frac{\gamma^2}{2},
\]
while
\[
D^2v
=
 v''_{\mathrm{cl}}+[v']_{\zeta_0}\delta_{\zeta_0}+[v]_{\zeta_0}\delta'_{\zeta_0}
=
 v''_{\mathrm{cl}}+[v']_{\zeta_0}\delta_{\zeta_0},
\qquad
D\gamma
=
 \gamma'_{\mathrm{cl}}+[\gamma]_{\zeta_0}\delta_{\zeta_0}.
\]
Since $v''_{\mathrm{cl}}=\gamma'_{\mathrm{cl}}+\gamma^2/(2\lambda)$ holds away from $\zeta_0$, and 
$[v']_{\zeta_0}=[\gamma]_{\zeta_0}=-2g/\lambda\neq0$, it follows that
\[
D^2v=D\gamma+\frac{\gamma^2}{2\lambda}.
\]
Therefore $(\gamma,v)$ defines a distributional MoHS traveling-wave profile near $\zeta_0$. The function $v$ has a genuine corner at $\zeta_0$ (a jump in 
slope), and $\gamma$ has a finite jump across the singular line $v=c$.
\end{remark}


\begin{remark}
\label{rem:mhs-cusp-nonuniqueness}
The weak traveling-wave formulation does not require the Hamiltonian levels on the two sides of a cusp to agree. As a result, 
weak continuation through the singular line $v=c$ is not necessarily unique.

Indeed, let two one-sided classical branches satisfying the hypotheses of Theorem~\ref{thm:mhs-local-classification} on the intervals
$(\zeta_0-\delta,\zeta_0)$ and $(\zeta_0,\zeta_0+\delta)$, respectively. Assume that they share the same parameters 
$\lambda,c,g$, and that they have nonzero Hamiltonian levels $h_-$ and $h_+$.  We glue the two branches as in Remark~\ref{rem:mhs-finite-corners},
setting $v(\zeta_0)=c$. Applying \eqref{eq:mhs-cusp-cancellation} to each branch, we obtain
\[
\lim_{\zeta\to\zeta_0^-}(v'_--\gamma_-) =\frac{g}{\lambda} =\lim_{\zeta\to\zeta_0^+}(v'_+-\gamma_+) .
\]
Moreover, Theorem~\ref{thm:mhs-local-classification} implies that $v' \in L^1_{\rm loc}$ and $\gamma\in L^2_{\rm loc}$.
Since, in addition, the two branches of $v$ have the same limit $c$ at $\zeta_0$, the glued function $v$ is locally 
absolutely continuous. Also, the second equation in \eqref{tw:cusp-profiles} implies that on each side of $\zeta_0$ we have
\[
(v'-\gamma)'=\frac{\gamma^2}{2\lambda} .
\]
Set $\chi=v'-\gamma \in L^1_{\rm loc}$. The preceding limits imply
that $\chi$ is continuous at $\zeta_0$ if we define $\chi(\zeta_0)=g/\lambda$. The interface formulas in Remark~\ref{tw:interface-calculus} yield 
\[
D\chi=\frac{\gamma^2}{2\lambda} +[\chi]_{\zeta_0}\delta_{\zeta_0} =\frac{\gamma^2}{2\lambda} \in L^1_{\rm loc} , 
\]
and consequently, $\chi \in W^{1,1}_{\rm loc}$. These computations and the identity $\gamma(v-c)=\lambda\chi-g$ yield 
\[
D^2v-D\gamma=D\chi=\frac{\gamma^2}{2\lambda} ,
\qquad
D[\gamma(v-c)]=\lambda D\chi=\frac{\gamma^2}{2} .
\]
Thus the glued profile satisfies Definition~\ref{tw:weak-definition}. 
\end{remark}

\subsection{Weak gluing of an explicit \texorpdfstring{$2/3$}{2/3}-cusped family across the singular line}
\label{tw:HS-explicit-cusp-section}

Motivated by Theorem~\ref{thm:mhs-local-classification}, we focus on the special Hamiltonian level $h= g^2/(2\lambda)$, 
for which the constant term in the first integral \eqref{eq:mhs-scalar-first-integral} vanishes. This choice allows us to construct an explicit cusped 
\emph{weak} profile.

\begin{theorem}
\label{tw:cusp}
Let $\lambda\neq 0$, $c\in\mathbb R$, and $g\neq 0$. Define $a$ as the real cube root determined by
\begin{equation}
 a^3=-\frac{9g^2}{4\lambda},
\label{tw:cusp-a}
\end{equation}
and set
\begin{equation}
 \zeta_* = \left(-\frac{\lambda}{a}\right)^{3/2} > 0.
\label{tw:cusp-zeta-star}
\end{equation}
Define
\begin{equation}
 v(\zeta) = c+a|\zeta|^{2/3}, \qquad -\zeta_*<\zeta<\zeta_*,
\label{tw:cusp-v}
\end{equation}
and, for $0<|\zeta|<\zeta_*$,
\begin{equation}
 \gamma(\zeta) = \frac{ -g+\dfrac{2\lambda a}{3} |\zeta|^{-1/3}\operatorname{sgn}(\zeta) }{ \lambda+a|\zeta|^{2/3} }.
\label{tw:cusp-pair}
\end{equation}
The value assigned to $\gamma$ at $\zeta=0$ is immaterial. The pair $(\gamma,v)$ is a distributional MoHS traveling-wave profile on $(-\zeta_*,\zeta_*)$. 
Moreover,
\begin{equation}
 v\in C^{0,2/3}_{\mathrm{loc}} \cap W^{1,p}_{\mathrm{loc}},
 \qquad
 \gamma\in L^p_{\mathrm{loc}},
 \qquad
 1\leq p<3,
 \qquad
 \mbox{and}\qquad
 \gamma^2\in L^1_{\mathrm{loc}}.
\label{tw:cusp-regularity-b}
\end{equation}
In addition, for $0<|\zeta|<\zeta_*$, 
\begin{equation}
 v(\zeta)-c=a|\zeta|^{2/3},
 \qquad
 v'(\zeta)=\frac{2a}{3}|\zeta|^{-1/3}\operatorname{sgn}(\zeta) ,
\label{tw:cusp-v-asymptotics}
\end{equation}
and, as $\zeta\to 0$,
\begin{equation}
 \gamma(\zeta)=\frac{2a}{3}|\zeta|^{-1/3}\operatorname{sgn}(\zeta)-\frac{g}{\lambda}+O(|\zeta|^{1/3}).
\label{tw:cusp-asymptotics}
\end{equation}

At the endpoint $\zeta_r=-\operatorname{sgn}(g)\zeta_*$, the apparent singularity of the explicit expression for $\gamma$ is removable, with
\begin{equation}
 \lim_{\zeta\to\zeta_r}v(\zeta) = c-\lambda ,
 \qquad
 \lim_{\zeta\to\zeta_r}\gamma(\zeta) = \frac{\operatorname{sgn}(g)\lambda}{3\zeta_*} .
\label{tw:cusp-removable}
\end{equation}
At the opposite endpoint $\zeta_p=\operatorname{sgn}(g)\zeta_*$, the function $\gamma$ has a genuine pole.
\end{theorem}

\begin{proof}
We work at the Hamiltonian level $h=g^2/(2\lambda)\neq0$. The scalar first integral \eqref{eq:mhs-scalar-first-integral} reduces to
\begin{equation}
(r')^2 = -\frac{g^2}{\lambda r} , \qquad r=v-c ;
\label{eq:mhs-explicit-special-level}
\end{equation}
in particular, any nontrivial solution satisfies $\lambda r<0$.

We seek a profile that reaches $r=0$ at $\zeta=0$ and has the same $v$-shape on both sides of the origin. We therefore set
\[
 r(\zeta)=a|\zeta|^{2/3} .
\]
Then, $r'(\zeta)=(2a/3)|\zeta|^{-1/3}\operatorname{sgn}(\zeta)$ for $\zeta\neq0$, and 
substituting into \eqref{eq:mhs-explicit-special-level} forces $a^3=-9g^2/(4\lambda)$, i.e. \eqref{tw:cusp-a}.  
Also, a direct substitution shows that $v=c+r$ satisfies the reduced equation \eqref{tw:cusp-scalar} away from the cusp.

Now we reconstruct $\gamma$. In \eqref{tw:cusp-elimination} the denominator is
$r+\lambda=\lambda+a|\zeta|^{2/3}$, which vanishes exactly when $|\zeta|^{2/3}=-\lambda/a$, i.e. when $|\zeta|=\zeta_*$. Hence
\[
 r+\lambda\neq0\qquad\text{for }0<|\zeta|<\zeta_* .
\]
The reconstruction formula \eqref{tw:cusp-elimination} then yields \eqref{tw:cusp-pair}. 
Consequently, $(\gamma,v)$ satisfies the MoHS traveling-wave equations on each of the intervals $(-\zeta_*,0)$ and $(0,\zeta_*)$. 

We next study the behavior near $\zeta=0$. Using the expansion
\[
\frac{1}{\lambda+a|\zeta|^{2/3}}
=
\frac{1}{\lambda}
-
\frac{a}{\lambda^2}|\zeta|^{2/3}
+
O(|\zeta|^{4/3}),
\]
we obtain
\[
\gamma(\zeta)
=
\frac{2a}{3}|\zeta|^{-1/3}\operatorname{sgn}(\zeta)
-\frac{g}{\lambda}
+O(|\zeta|^{1/3}),
\]
which proves \eqref{tw:cusp-asymptotics}. In addition, \eqref{eq:mhs-hamiltonian-reduced} and \eqref{eq:mhs-explicit-special-level} imply that both classical 
branches have Hamiltonian level $h=g^2/(2\lambda) \neq 0$. Thus, all the hypotheses of Theorem~\ref{thm:mhs-local-classification} are
satisfied, and we obtain
\[
v',\gamma\in L^p_{\rm loc}((-\zeta_*,\zeta_*)) ,
\qquad 1\leq p < 3 .
\]
In particular, $\gamma^2\in L^1_{\rm loc}$. 

Moreover, for $\zeta\in(-\zeta_*,\zeta_*)$ we have
\[
 v(\zeta)-v(0)
 =
 \int_0^\zeta \frac{2a}{3}|s|^{-1/3}\operatorname{sgn}(s)\,ds,
\]
so $v'$ is the weak derivative of $v$ on $(-\zeta_*,\zeta_*)$, and hence $v\in W^{1,p}_{\mathrm{loc}}$ for $1\le p<3$.
Finally, for all $\zeta,\eta\in(-\zeta_*,\zeta_*)$,
\[
|v(\zeta)-v(\eta)|
=
|a|\,\bigl||\zeta|^{2/3}-|\eta|^{2/3}\bigr|
\le
|a|\,|\zeta-\eta|^{2/3},
\]
which shows $v\in C^{0,2/3}_{\mathrm{loc}}((-\zeta_*,\zeta_*))$. This observation completes the proof of \eqref{tw:cusp-regularity-b}.

It remains to verify that the traveling-wave equations hold in the distributional sense. 
The two classical branches have the same parameters $\lambda,c,g$ and the same nonzero Hamiltonian level, and both reach $v=c$ at $\zeta=0$. 
Hence, by Remark~\ref{rem:mhs-cusp-nonuniqueness}, the glued pair $(\gamma,v)$ is a distributional MoHS traveling-wave profile on $(-\zeta_*,\zeta_*)$.

Finally, we analyze the behavior of the explicit solution as $\zeta$ approaches the endpoints $\pm\zeta_*$. Since $\zeta_*^{2/3}=-\lambda/a$, we have
\[
 \lim_{\zeta\to\pm\zeta_*}v(\zeta) = c+a\zeta_*^{2/3} = c-\lambda .
\]
Moreover, the relation $a^3=-9g^2/(4\lambda)$ implies
\begin{equation}
\frac{2\lambda a}{3}\zeta_*^{-1/3}=-|g|,
\label{eq:mhs-endpoint-identity}
\end{equation}
using that $\lambda a<0$ and $\zeta_*^{-1/3}>0$. If we denote by $N(\zeta)$ the numerator of \eqref{tw:cusp-pair}, then \eqref{eq:mhs-endpoint-identity} 
yields $N(\zeta_*)=-g-|g|$ and $N(-\zeta_*)=-g+|g|$.
We set $\zeta_r=-\operatorname{sgn}(g)\zeta_*$ and $\zeta_p=\operatorname{sgn}(g)\zeta_*$, so that $N(\zeta_r)=0$ and $N(\zeta_p)=-2g$.
Since the denominator of $\gamma$ has a simple zero at each of $\pm\zeta_*$, $\gamma$ has a genuine pole at $\zeta_p$.

At $\zeta_r$, L'H\^opital's rule gives
\[
\lim_{\zeta\to\zeta_r}\gamma(\zeta)=\frac{\operatorname{sgn}(g)\lambda}{3\zeta_*} .
\]
Thus the singularity at $\zeta_r$ is removable, which proves \eqref{tw:cusp-removable}. Since the numerator and denominator of $\gamma$
are analytic near $\zeta_r$ and the denominator has a simple zero there, the quotient extends analytically through $\zeta_r$.
By analyticity, the extended pair $(\gamma,v)$ satisfies the MoHS traveling-wave equations in a neighborhood of $\zeta_r$. 
\end{proof}

We note that by Lemma~\ref{tw:weak-lift}, the cusped pair $(\gamma,v)$ just constructed yields a weak MoHS solution on the open strip $|x-ct|<\zeta_*$. 

\begin{remark}
At $\zeta_p=\sgn(g)\zeta_*$ the endpoint relations yield $r=-\lambda$ and $r'=-g/\lambda$. Hence $\lambda r'-g\to-2g$ as 
$\zeta\to\zeta_p$, while $\lambda+r$ vanishes to first order. It follows that
\[
\gamma(\zeta)=\frac{2\lambda}{\zeta-\zeta_p}+O(1),
\qquad \zeta\to\zeta_p.
\]
In particular, $\gamma^2\notin L^1_{\mathrm{loc}}$ near $\zeta_p$. Therefore, any continuation that agrees with this branch near the pole cannot satisfy 
Definition~\ref{tw:weak-definition} on any interval that contains $\zeta_p$. 
\end{remark}

\begin{figure}[tbp]
\centering
\begin{minipage}[t]{0.48\linewidth}
\centering
\begin{tikzpicture}
\begin{axis}[
 width=\linewidth,height=0.86\linewidth,
 xmin=-0.71,xmax=0.71,ymin=-1.12,ymax=0.15,
 xlabel={$\zeta$},ylabel={$v$},
 xtick={-0.666666666667,0,0.666666666667},
 xticklabels={$-\tfrac23$,$0$,$\tfrac23$},
 axis lines=left,grid=major,grid style={gray!15},
 tick label style={font=\small},label style={font=\small}]
 \addplot[blue!75!black,thick]
   table[x=zeta,y=v]{figures/tw_cusp_v.dat};
 \addplot[black,only marks,mark=*,mark size=1.8pt]
   coordinates {(0,0)};
 \node[anchor=south west,font=\scriptsize] at (axis cs:0,0)
   {$v(0)=c$};
 \addplot[gray!65,dashed,domain=-0.71:0.71,samples=2]{-1};
\end{axis}
\end{tikzpicture}
\end{minipage}\hfill
\begin{minipage}[t]{0.48\linewidth}
\centering
\begin{tikzpicture}
\begin{axis}[
 width=\linewidth,height=0.86\linewidth,
 xmin=-0.71,xmax=0.71,ymin=-6,ymax=6,
 xlabel={$\zeta$},ylabel={$\gamma$},
 xtick={-0.666666666667,0,0.666666666667},
 xticklabels={$-\tfrac23$,$0$,$\tfrac23$},
 axis lines=left,grid=major,grid style={gray!15},
 tick label style={font=\small},label style={font=\small}]
 \addplot[red!75!black,thick]
   table[x=zeta,y=gamma]{figures/tw_cusp_gamma_left.dat};
 \addplot[red!75!black,thick]
   table[x=zeta,y=gamma]{figures/tw_cusp_gamma_right.dat};
 \addplot[black,only marks,mark=o,mark size=2.5pt,
          mark options={fill=white}]
   coordinates {(-0.666666666667,0.5)};
 \addplot[gray!65,dashed]
   coordinates {(0.666666666667,-6) (0.666666666667,6)};
 \node[anchor=south west,font=\scriptsize]
   at (axis cs:-0.65,0.55) {removable};
 \node[anchor=north east,font=\scriptsize]
   at (axis cs:0.64,5.9) {pole};
\end{axis}
\end{tikzpicture}
\end{minipage}
\caption{The local MoHS cusp with $(\lambda,c,g)=(1,0,1)$,
$a=-(9/4)^{1/3}$, and $\zeta_*=2/3$. The coupled profile is defined
weakly on $(-2/3,2/3)$ and reaches the singular line at the central
cusp. The endpoint $-2/3$ is removable, with limiting value
$\gamma=1/2$; the endpoint $2/3$ is a genuine pole of $\gamma$.
The right panel displays $|\gamma| \le 6$.}
\label{fig:tw:cusp}
\end{figure}
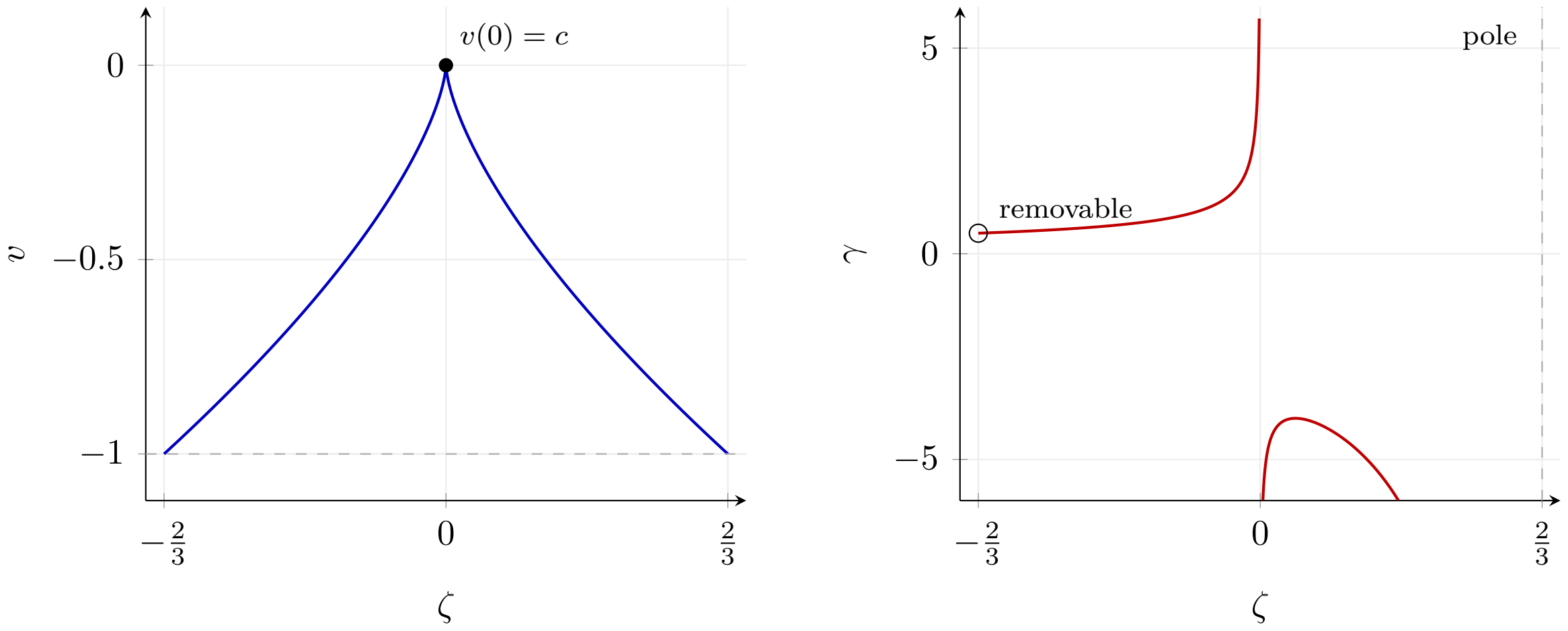

Figure~\ref{fig:tw:cusp} shows the local behavior of the two components at the cusp.

\FloatBarrier

\subsection{Global rigidity for finite asymptotic states}
\label{tw:HS-rigidity-section}

The previous subsections show that the singular line $v=c$ admits nontrivial \emph{local} weak MoHS traveling-wave profiles. We now prove that 
any \emph{global} profile with finite asymptotic states is constant.

\begin{theorem}
\label{thm:mhs-no-global-jump}
Let $(\gamma,v)$ be a global distributional traveling-wave profile for the MoHS system with speed $c\in\mathbb R$, in the sense of 
Definition~$\ref{tw:weak-definition}$. Let $v$ be the locally absolutely continuous representative from Lemma~$\ref{tw:weak-constant}$. 
Assume that there exist $a_\pm,b_\pm\in\mathbb R$ such that
\begin{equation}
\operatorname*{ess\,lim}_{\zeta\to\pm\infty}\gamma(\zeta)=a_\pm,
\qquad
\lim_{\zeta\to\pm\infty}v(\zeta)=b_\pm.
\label{eq:mhs-finite-asymptotic-states}
\end{equation}
Then $a_-=a_+=0$ and $b_-=b_+$. Moreover,
\[
\gamma=0\quad\text{a.e. on }\mathbb R,
\qquad\text{and}\qquad
v\equiv b\ \text{for some } b\in\mathbb R.
\]
\end{theorem}

\begin{proof}
By Lemma~\ref{tw:weak-constant} we have $\gamma(v-c)\in W^{1,1}_{\mathrm{loc}}(\mathbb R)$. Let $\Phi$ be the locally absolutely continuous representative of $\gamma(v-c)$. The first weak traveling-wave identity in Definition~\ref{tw:weak-definition} implies
\begin{equation}
\Phi'(\zeta)=\frac{\gamma(\zeta)^2}{2}\ge 0
\qquad\text{for a.e. }\zeta\in\mathbb R.
\label{eq:mhs-no-global-jump-monotonicity}
\end{equation}
Hence $\Phi$ is nondecreasing.

The asymptotic assumptions yield finite essential limits for $\Phi$: from \eqref{eq:mhs-finite-asymptotic-states},
\begin{equation}
\operatorname*{ess\,lim}_{\zeta\to\pm\infty}\Phi(\zeta)=a_\pm(b_\pm-c).
\label{eq:mhs-Phi-essential-limits}
\end{equation}
Since $\Phi$ is continuous and monotone, the ordinary limits $\lim_{\zeta\to\pm\infty}\Phi(\zeta)$ exist (possibly infinite). 
The finiteness of the essential limits in \eqref{eq:mhs-Phi-essential-limits} forces these ordinary limits to be finite and equal to the same values, i.e.
\begin{equation}
\lim_{\zeta\to\pm\infty}\Phi(\zeta)=a_\pm(b_\pm-c).
\label{eq:mhs-Phi-end-limits}
\end{equation}
We claim that $a_+=0$. If $a_+\neq0$, the definition of essential limit implies that there exists $R>0$ such that $|\gamma(\zeta)|\ge |a_+|/2$ for a.e. 
$\zeta\ge R$. Therefore, for $\zeta\ge R$,
\[
\Phi(\zeta)-\Phi(R)=\frac12\int_R^\zeta\gamma(s)^2\,ds\ge\frac{a_+^2}{8}(\zeta-R),
\]
which implies $\Phi(\zeta)\to+\infty$ as $\zeta\to+\infty$. This contradicts \eqref{eq:mhs-Phi-end-limits}, hence $a_+=0$.

The same argument at $-\infty$ shows that $a_-=0$: if $a_-\neq0$, then for some $R>0$ we have $|\gamma(\zeta)|\ge |a_-|/2$ for a.e. $\zeta\le -R$, and for $\zeta\le -R$,
\[
\Phi(-R)-\Phi(\zeta)=\frac12\int_\zeta^{-R}\gamma(s)^2\,ds\ge\frac{a_-^2}{8}(-R-\zeta),
\]
so $\Phi(\zeta)\to-\infty$ as $\zeta\to-\infty$, again contradicting \eqref{eq:mhs-Phi-end-limits}. Consequently,
\[
\lim_{\zeta\to-\infty}\Phi(\zeta)=\lim_{\zeta\to+\infty}\Phi(\zeta)=0.
\]
It follows that $\Phi$ must be identically zero: indeed, for every $\zeta\in\mathbb R$,
\[
0=\lim_{s\to-\infty}\Phi(s)\le \Phi(\zeta)\le \lim_{s\to+\infty}\Phi(s)=0 , 
\]
and since $\Phi$ is non-decreasing, $\Phi\equiv0$. Using \eqref{eq:mhs-no-global-jump-monotonicity} we obtain $\gamma^2=0$ a.e., 
hence $\gamma=0$ a.e. on $\mathbb R$.

With $\gamma=0$, the second weak traveling-wave equation in Definition~\ref{tw:weak-definition} reduces to
\[
D^2v=0\qquad\text{in }\mathcal D'(\mathbb R).
\]
Therefore the locally absolutely continuous representative of $v$ is affine, $v(\zeta)=a\zeta+b$. Since $v$ has finite limits as $\zeta\to\pm\infty$, necessarily $a=0$, and hence $v\equiv b$.
\end{proof}


\FloatBarrier

\medskip

\phantomsection
\addcontentsline{toc}{section}{Acknowledgments}
\paragraph{Acknowledgments:} L.A.-G. and E.G.R. acknowledge support from ANID-Chile via the FONDECYT grant \#1241719. L.A.-G. also acknowledges 
financial support from the Universidad de Santiago de Chile during his graduate studies.

Y.C.'s work has been supported by the UTRGV CoS Dean's Fellowship and the UTRGV doctoral program in Mathematics and Statistics with Interdisciplinary Applications (MSIA). Y.C. also thanks Professors Zhijun Qiao and Vesselin Vatchev for fruitful discussions and detailed guidance.

\medskip

\phantomsection
\addcontentsline{toc}{section}{References}

\end{document}